\documentclass[%
 preprint,
 amsmath,amssymb, aps, physrev
 ,11pt,notitlepage
]{revtex4-2}

\usepackage{multirow}
\usepackage{setspace}
\usepackage{graphicx}
\usepackage{dcolumn}
\usepackage{hyperref}

\usepackage{adjustbox}
\usepackage{tikz}
\usetikzlibrary{shapes.geometric}
\usepackage{amsmath,amssymb,amsfonts,amsthm,bm,bbm,cancel,wasysym,ulem}
\usepackage{epsfig,graphics,graphicx,epstopdf,caption,subcaption}
\usepackage{array,booktabs,colortbl,colordvi,multirow}
\usepackage{colordvi,color,xcolor}
\usepackage{rotating}
\usepackage{feynmf}
\usepackage{amsmath}
\usepackage{physics}
\usepackage{mathtools}
\usepackage{setspace}
\usepackage{url}
\usepackage[percent]{overpic}
\usepackage{slashed}
\usepackage{xspace}
\usepackage{fullpage}
\usepackage{multirow}
\usepackage{array}
\usepackage{tikz}
\usepackage{pgfplots}
\pgfplotsset{compat=1.17}
\newcolumntype{P}[1]{>{\centering\arraybackslash}p{#1}}

\definecolor{particlepurple}{RGB}{204,204,255}
\definecolor{yukawapink}{RGB}{255,204,204}
\definecolor{doubletblue}{RGB}{202,200,250}
\definecolor{singletgreen}{RGB}{205,250,205}
\definecolor{higgsyellow}{RGB}{255,251,207}
\definecolor{darkred}{RGB}{250,204,204}
\definecolor{darkgray}{RGB}{229,229,229}
\tikzset{
  particle/.style={diamond,aspect=1,draw=black!80,line width=.5pt,
    rounded corners=2pt,fill=particlepurple,minimum size=9mm,
    inner sep=1.3pt,font=\footnotesize},
  yukawa/.style={circle,draw=black!80,line width=.5pt,
    fill=yukawapink,minimum size=14.5mm,inner sep=1.8pt,
    font=\scriptsize},
  e1/.style={draw=black!80,line width=.5pt},
  e2/.style={e1,dashed,dash pattern=on 3pt off 2.5pt},
  crossing gap/.style={preaction={draw=white,solid,line width=2.5pt}}
}

\begin{document}


\title{\textbf{Graph Reinforcement Learning for New Physics Model-Building with Precision Constraints \vspace{0.5cm}} 
}%

\bigskip

\author{Lisa L.~Everett}
\author{Sumit K.~Tripathi}%
\affiliation{%
 Department of Physics, University of Wisconsin-Madison, Madison, WI 53706, USA
}%

\author{Shu Tian Eu}
\affiliation{
 Department of Physics, Xiamen University Malaysia, Malaysia
}%
\author{Ariel Rock}
\affiliation{%
 Department of Physics, Hamilton College, Clinton, NY 13323, USA
 \vspace{1cm}}%


\begin{abstract}\smallskip\smallskip

We investigate graph reinforcement learning methods for exploring model spaces for physics beyond the Standard Model that are subject to precision constraints, using a recently proposed approach that is based on representing new physics theories as graphs, which are used as inputs to graph neural networks. This study examines the efficacy of this method for exploring new physics models in which the primary constraints arise from precision constraints, because there is no statistically significant observable ``anomaly'' that the Standard Model cannot explain. Within this context, the focus of this paper is to explore the role of reward function design and its interplay with the (user-specified) graph grammar that encodes the underlying new physics principles. We explore these questions within a simple theoretical framework in which there are additional vectorlike leptons that may or may not be charged under a dark $U(1)$ gauge group, as motivated within certain classes of simplified dark matter models. We find that the reinforcement learning agent can efficiently find a variety of both minimal and non-minimal scenarios that satisfy precision constraints within this general theoretical framework, in which the details can be highly dependent on specific choices that are made in the training of the reinforcement learning agent.
  
\end{abstract}

\maketitle

\newpage 

\section{\label{sec:level1}Introduction}
In the continuing search for physics beyond the Standard Model (SM), a relatively recent exciting development in theoretical model-building and phenomenology is to harness modern machine learning techniques to explore potentially viable new physics models. Reinforcement learning (RL) is especially well-suited to such studies, as it dispenses with the need for training datasets, and instead the agent accomplishes learning tasks through its interaction with the theorist-specified learning environment through the maximization of some expected reward.  Such methods have been used successfully in theoretical explorations of large beyond Standard Model (BSM) theory spaces, such as landscape studies in string theory \cite{Halverson:2019tkf,Krippendorf:2021uxu,Cole:2021nnt} 
 and quark and lepton flavor model constructions, among other BSM scenarios 
 \cite{Harvey:2021oue,Nishimura:2020nre,Wojcik:2024lfy,Wojcik:2024azu,Baretz:2025zsv,Koay:2025bmu,Jha:2026qhs,Alexander:2026lpw,Menzo:2025cim,Giarnetti:2025mit}. 

We focus in this work on the novel methodology that was recently proposed by Wojcik et al.~\cite{Wojcik:2024lfy,Wojcik:2024azu} that allows for reinforcement learning explorations of model spaces with varying dimensionality, as needed in cases where it may be desirable to have the flexibility to add or delete one or more new physics particles and their associated interactions. This methodology is predicated on Wojcik's proposal that it is of great utility to represent BSM models as graphs, in which new particles and interactions are represented as nodes which can be connected by edges. The reinforcement learning agent then can undertake the construction and modification of graphs of varying sizes that are processed through graph neural networks, allowing for the analysis of models with varying particle content. In this graph reinforcement learning method, the theorist specifies the broader theoretical framework for the study, such as the proposed new gauge interactions and the sets of representations of possible new physics particles.  Within that theoretical framework, the theorist constructs a graph grammar, which encodes gauge invariance with respect to the SM and the new gauge groups, and can include any other rules that might be relevant (such as global symmetries and/or anomaly constraints), and provides the set of phenomenological constraints and parameter range boundaries that are appropriate for the study. The theorist  designs reward functions for the reinforcement learning agent to use in its learning tasks. Within this learning environment as set up by the theorist, the reinforcement learning agent explores this enviroment, seeking to maximize its rewards and ultimately reach a terminal state, which in this case is a viable new physics model. 
 
 In \cite{Wojcik:2024lfy,Wojcik:2024azu}, this method was proposed and applied to a simple theoretical framework that extends the SM lepton sector to include new vectorlike lepton fields that may or may not be charged with respect to a dark $U(1)$ gauge group, which is broken at a sub-GeV scale by a (SM singlet) dark Higgs field. Such theories, which fall within the broader category of so-called portal matter models \cite{Rizzo:2018vlb,Rizzo:2022lpm}, are new physics models that can be motivated within the kinetic mixing/vector portal simplified dark matter model framework (see e.g.~\cite{Pospelov:2007mp,Izaguirre:2015yja,Essig:2013lka,Curtin:2014cca}). The role of the portal matter (dark $U(1)$-charged) fields is to generate an appropriate kinetic mixing parameter between the SM hypercharge and the new $U(1)$ gauge group at the one-loop level, an example of a general mechanism first proposed in \cite{Holdom:1985ag,Holdom:1986eq}. As collider and electroweak precision constraints generically constrain such new leptonic states to be vectorlike, in which one of the states in the vectorlike pair has SM electroweak quantum numbers that are identical to those of the SM leptons, this framework is simple and highly prescriptive, making it well-suited as a testing ground for automated theoretical model-building using graph reinforcement learning.  
 
In addition to being plausible and reasonably well-motivated extensions of the SM lepton sector that can be tested at future lepton colliders, lepton portal matter models have sufficient flexibility to provide a possible resolution (see e.g.~\cite{Wojcik:2022woa}) to what was until recently a long-standing potential discrepancy between the theoretical and experimental values of the anomalous magnetic moment of the muon. The Muon $g-2$ Theory Initiative  value for the SM prediction from their 2020 white paper \cite{Aoyama:2020ynm} (the state-of-the-art compilation of SM theoretical calculations at that time) yielded $\Delta a_\mu =a_\mu^{\rm exp}-a_\mu^{\rm SM}= 251(59) \times 10^{-11}$, a $4.2\sigma$ effect. The $\Delta a_\mu$ anomaly was of critical importance in \cite{Wojcik:2024lfy,Wojcik:2024azu}, as it not only had a crucial role in the definition of a terminal state, but also in the reward function design. The focus on accommodating $\Delta a_\mu$ made this a targeted study in which specific graph features were selected, assuming a minimal new physics particle content, which in this case required two BSM particles. The minimal models that were found in \cite{Wojcik:2024lfy,Wojcik:2024azu} included portal matter models that had been studied previously (as in \cite{Wojcik:2023ggt}) and new models with one portal matter field and one dark $U(1)$-uncharged vectorlike lepton field with the same SM electroweak representations. 

However, the Muon $g-2$ Theory Initiative's 2025 white paper released an updated value for the SM prediction \cite{Aliberti:2025beg}, driven primarily by improved lattice results \cite{Boccaletti:2024guq}, which together with the updated experimental value \cite{collaboration2025measurementpositivemuonanomalous} yields  $\Delta a_\mu = 38(63) \times 10^{-11}$, effectively eliminating the long-standing tension between the SM theory prediction and the data. Within lepton portal matter models, this update is expected to result in a great increase in potentially viable scenarios, as previously, at least two BSM particles with Yukawa self-interactions that involve either the SM Higgs or the dark Higgs fields were required, as simpler scenarios could not provide the necessary enhancement that was needed to reproduce the prior value of $\Delta a_\mu$. 

More importantly, however, for the purposes of graph reinforcement learning for BSM model building, this update has changed the character of the study from focusing on accounting for anomalies to focusing on new physics models that can accommodate charged lepton flavor and electroweak precision constraints, but can predict deviations from the SM that can be tested in forthcoming and next-generation experiments. While a study driven by anomaly resolution is clearly one that is well-suited to reinforcement learning, since the model scores and rewards can be constructed to focus on this singular goal,  optimizing the reinforcement learning agent to perform broader study of exploring new physics models that can compete with the SM provides different challenges and opportunities for this type of automated model-building.  Given the growing interest and recent advances in AI-assisted theoretical model-building \cite{Baretz:2025zsv,Koay:2025bmu,Jha:2026qhs,Alexander:2026lpw,Menzo:2025cim,Giarnetti:2025mit}, understanding the implications of the choices made in constructing the reinforcement learning environment is becoming more relevant to the broader development of automated particle physics model-building methodologies.

The purpose of this paper is to continue to explore the method proposed in \cite{Wojcik:2024lfy,Wojcik:2024azu}, but to focus now on the question of the efficacy of graph reinforcement learning when the primary learning task of the reinforcement learning agent is to construct new physics models that satisfy precision constraints and can are testable in near-future experiments, as opposed to resolving a potential anomaly between an experimental observable and its theoretical prediction in the SM.  Here we will again choose the general framework of lepton portal matter theories to explore this question, as this not only provides an appropriate update for this class of models, but also allows for contrast and comparison with the prior study. Arguably, in our current study there is a more diffuse learning task than the learning task of accommodating a possible anomaly, and therefore there are several options for varying specific inputs accordingly. This includes but is not limited to variations in constructing the graph grammar, the model scores and reward function, and the RL training hyperparameters, which may themselves be correlated. We focus here on reward function design and training hyperparameters, keeping the graph grammar choices as used in \cite{Wojcik:2024lfy,Wojcik:2024azu} fixed for simplicity and for comparative purposes. We defer a comprehensive study of the effects of modifying the graph grammar within the lepton portal matter framework for a future investigation.
 
 This paper is structured as follows. We begin in Section~\ref{sec:level1a} with a brief overview of the theoretical background, including the lepton portal matter framework and the relevant phenomenological constraints, as well as a summary of the graph reinforcement learning methodology used in this study. In Section~\ref{sec:level2}, we discuss the exploration this model space with updated constraints, including model evaluation and reward function design. The results and discussion is presented in Section~\ref{sec:level4}. The summary and conclusions are in Section~\ref{sec:level11}. 

\section{\label{sec:level1a}Theoretical background}
In this section, we provide a brief overview and summary of the lepton portal matter framework and the graph reinforcement learning approach based on representing BSM models as graphs as in the prior study \cite{Wojcik:2024lfy,Wojcik:2024azu}, and refer the reader to \cite{Wojcik:2024lfy} for details.

\subsection{\label{sec:level1b}Lepton portal matter framework and precision constraints}
We begin by discussing the lepton portal matter framework which is of interest for our study. This framework which is the extension of the SM lepton sector to include new vectorlike leptons with masses at or above the TeV scale that can either be charged or neutral with respect to a new dark $U(1)$ gauge group that is broken at a sub-GeV scale. The gauge group $\mathcal{G}$ for our study is then $$\mathcal{G}_{\rm SM} \otimes \mathcal{G}_D =SU(2)_L\otimes U(1)_Y \otimes U(1)_D.$$  The new physics states that we include are states that are vectorlike fermions with respect to $\mathcal{G}_{\rm SM}$, with quantum numbers that allow for nontrivial mixing with the SM leptons. We adopt the standard terminology (see e.g.~\cite{Rizzo:2018vlb}) that portal matter fields are the new hypothetical vectorlike fermions with nonzero dark charges, and to keep the cases separate, we refer to the new fermions that are uncharged with respect to the $U(1)_D$ symmetry as standard vectorlike leptons. The BSM fermion particle content and their representations with respect to $\mathcal{G}$ is shown in Table~\ref{particlecontent}. 
\begin{table}[]
    \centering
        \caption{The representations of the portal matter leptons, the standard vectorlike leptons, and $SU(2)_L \times U(1)_Y\times U(1)_D$. Note that all new fermions are vectorlike under all gauge groups.}
\label{particlecontent}
    \begin{ruledtabular}
    \begin{tabular}{ c c c c }
        Field & $SU(2)_L$ & $Y/2$ & $Q_D$ \\
        \hline
        $L^\pm_{L,R} = ( N^\pm_{L,R}, L^\pm_{L,R})^T$ & $\mathbf{2}$ & $-\frac{1}{2}$ & $\pm 1$\\
        \hline
        $E^\pm_{L,R}$ & $\mathbf{1}$ & $-1$ & $\pm1$\\
        \hline
        $L^0_{L,R} = (N^0_{L,R}, L^-_{L,R})^T$ & $\mathbf{2}$ & $-\frac{1}{2}$ & $0$\\
        \hline
        $E^0_{L,R}$ & $\mathbf{1}$ & $-1$ & $0$\\
      \end{tabular}
    \end{ruledtabular}
\end{table}

 The SM leptons are uncharged with respect to $U(1)_D$ (other than tiny effects induced from loop-induced kinetic mixing), and thus for the purposes of this study (as in \cite{Wojcik:2024lfy}), the SM leptons themselves do not need to be explicitly included as objects that the reinforcement learning agent needs to modify. Similarly, while there is a dark higgs field $h_D$, with $U(1)_D$ charge $+1$ (by convention), which breaks $U(1)_D$ and provides mass to the dark photon,  as well as the SM Higgs field $h$, which is neutral with respect to $U(1)_D$, we can exclude them from the set of particles that the RL agent would modify to address the BSM phenomenological constraints. (Strictly speaking, we could allow the dark photon mass and gauge coupling $g_D$, and the dark Higgs mass, to be promoted to parameters that would be explored in the reinforcement learning environment; however, since the effects of varying these parameters in their small allowed ranges are expected to be extremely small, to leading order we can and will fix their values for the purposes of this study.) Finally, we do not include right-handed neutrinos, other than the new states associated with the BSM lepton doublets, nor do we speculate as to the origin of neutrino mass generation in this study.

These new BSM fermions can couple to the SM leptons either via the SM Higgs or the dark Higgs. More precisely, the portal matter fields $L_\pm$, $E_\pm$ each couple to SM leptons through the dark Higgs, so gauge invariance they each couple to SM leptons with the same electroweak representations. In contrast, the standard vectorlike leptons $L_0$, $E_0$ must couple to the SM leptons through the SM Higgs, and thus they each couple to SM leptons with different electroweak representations. The new particles can also couple to each other either via the SM Higgs or the dark Higgs. For example, two new states with the same $U(1)_D$ charge, whether it be zero or nonzero, but with different electroweak representations, can couple to each other via the SM Higgs, while two new states with the same electroweak representation, but with different $U(1)_D$ charges (where $\Delta Q_D=\pm 1$), can couple to each other through the dark Higgs. These rules are encoded in the following Yukawa Lagrangian terms involving at least one BSM field, which take the following form: 
\begin{eqnarray}
\mathcal{L}_Y^{(\rm BSM)}=\mathcal{L}_Y^{\pm,{\rm SM}}+\mathcal{L}_Y^{0, {\rm SM}}+\mathcal{L}_Y^{LEq}+\mathcal{L}_Y^{\pm 0},
\end{eqnarray}
in which
\begin{align}
-\mathcal{L}_Y^{\pm,{\rm SM}} &= \frac{(h_D + v_D)}{\sqrt{2}} \sum_{q = +, -} \sum_{f = e, \mu, \tau} \bigg[ \sum_{\alpha} \lambda_{E,\alpha f}^q (\overline{E}^\alpha_q)_L e^f_R + \sum_{i} \lambda_{L,i f}^q  \overline{e}^f_L (L^i_q)_R\bigg] + h.c. \nonumber\\  
-\mathcal{L}_Y^{0,{\rm SM}} &=\frac{(h + v)}{\sqrt{2}} \sum_{f = e, \mu, \tau} \bigg[ \sum_{i} y_{L, if}^0 (\overline{L}_0^i)_L e^f_R + \sum_{\alpha} y_{E, \alpha f}^0 \overline{e}^f_L (E_0^\alpha)_R \bigg] + h.c. \nonumber \\
\mathcal{L}_Y^{LEq} &= \frac{(h + v)}{\sqrt{2}} \sum_{q= 0, +, -}
    \sum_{i, \alpha} \bigg[ y_{LE,i \alpha}^q (\overline{L}_q^i)_L (E_q^\alpha)_R + y_{EL,i \alpha}^q (\overline{E}_q^\alpha)_L (L_q^i)_R \bigg] + h.c. \nonumber\\
\mathcal{L}_Y^{\pm 0} &=\frac{(h_D + v_D)}{\sqrt{2}} \sum_{q = +, -} \sum_{i,j} \bigg[ \lambda^{0q}_{L,i j} (\overline{L}_0^i)_L (L_q^j)_R + \lambda^{q0}_{L,ij} (\overline{L}_q^j)_L (L_0^i)_R \bigg] + h.c. \nonumber \\
&+\frac{(h_D + v_D)}{\sqrt{2}} \sum_{q = +, -} \sum_{\alpha, \beta}\bigg[ \lambda^{0q}_{E,\alpha \beta} (\overline{E}_0^\alpha)_L (E_q^\beta)_R + \lambda^{q0}_{E,\alpha \beta} (\overline{E}_q^\beta)_L (E_0^\alpha)_R \bigg] + h.c. 
\label{eq:yukawasfullmodel}
\end{align}
In the above, the vacuum expectation value $v$ is the usual SM Higgs vacuum expectation value, with $v=246$ GeV, and $v_D$ is the dark Higgs vacuum expectation value, which is taken to be at a sub-GeV scale.  In addition to the Yukawa interactions as listed above, the BSM lepton states have  vectorlike mass terms, denoted here by $M_k^{L(E), \pm}$ for the portal matter fields $L^k_{\pm}$, $E^k_{\pm}$, and  $M_k^{L(E), 0}$ for the $U(1)_D$-neutral new fields $L^k_{0}$, $E^k_0$. The interactions of the BSM leptons with the SM and dark gauge sectors have their expected forms given their gauge representations as shown in Table~\ref{particlecontent}.  

Upon electroweak and $U(1)_D$ gauge symmetry breaking, the BSM lepton states mix nontrivially with the SM leptons. The portal matter fields, due to their nonvanishing dark $U(1)$ charges, have suppressed mixing with the SM leptons, with mixing angles that scale as $v_D/M \sim O(10^{-4})$, while the $U(1)_D$-neutral standard vectorlike leptons  mix with the SM fields through the SM Higgs, with an associated mixing angle scaling of $v/M \sim O(10^{-1})$ for TeV BSM particle masses. In practice, this means that the Yukawa couplings $y^0_{L,E}$ in $\mathcal{L}_Y^{0,{\rm SM}}$ are significantly more constrained than their counterparts $\lambda^\pm_{L,E}$ as in $\mathcal{L}_Y^{\pm,{\rm SM}}$.   We further note that the BSM fields can mix with each other with mixing angles that scale with $v/M$, as arising from terms in $\mathcal{L}_Y^{LEq}$, or via terms which scale as  $v_D/M$, as in $\mathcal{L}_Y^{\pm 0}$ as given above.

Due to this mixing of the BSM particles with the SM leptons, this model framework is subject to stringent precision constraints, both from charged lepton flavor violation and precision electroweak observables. As in \cite{Wojcik:2024lfy,Wojcik:2024azu}, we allow the new BSM fermions to couple to all generations of SM leptons {\it a priori}, such that the reinforcement learning agent needs to learn the extent to which interactions that mediate rare processes are experimentally constrained. For purposes of comparison, we include the same set of precision constraints as in \cite{Wojcik:2024lfy,Wojcik:2024azu}, which we repeat in Table~\ref{observablestable}, with appropriate updates to the branching ratio of $\mu \rightarrow e \gamma$ \cite{MEGII:2025gzr}, and the value of $\Delta a_\mu$ \cite{Aliberti:2025beg,collaboration2025measurementpositivemuonanomalous}. As in the prior study, we calculate the log-likelihood from these observables, treating the experimental measurements either as Gaussian or half-Gaussian distributions, and neglecting potential correlations among observables.
\begin{table}[]
    \centering
        \caption{The experimental observables used to estimate the log-likelihood for evaluating models, in which the upper limits are 90\% CL bounds. These are as in \cite{Wojcik:2024lfy}, except for updates to $\Delta a_\mu$ and ${\rm BR}\mu\rightarrow e \gamma$.}
    \label{observablestable}
    \begin{ruledtabular}
    \begin{tabular}{ c c c c}
    Observable & Definition & Value & Source \\
    \hline
    $M_W$ & $W$ boson mass & $80.377 \pm 0.012 \; \textrm{GeV}$ & \cite{Workman:2022ynf,LHCb:2021bjt,CDF:2022hxs,ATLAS:2017rzl,CDF:2012gpf,D0:2012kms,DELPHI:2008avl,OPAL:2005rdt,L3:2005fft,ALEPH:2006cdc,D0:2002fhu,CDF:2000gwd}\\
    \hline
    $BR(W \rightarrow e \nu)$ & \multirow{3}{*}{$W$ partial width} & $0.1071 \pm 0.0016$ & \multirow{3}{*}{\cite{Workman:2022ynf,CMS:2022mhs,OPAL:2007ytu,DELPHI:2003ftu,L3:2004lwm,ALEPH:2004dmh}}\\
    $BR(W \rightarrow \mu \nu)$ & & $0.1063 \pm 0.0015$ & \\
    $BR(W \rightarrow \tau \nu)$ & & $0.1138 \pm 0.0021$ & \\
    \hline
    $R_e$ & \multirow{3}{*}{$Z$ partial width ratio (hadrons to leptons)} & $20.804 \pm 0.050$ & \multirow{3}{*}{\cite{Workman:2022ynf,OPAL:2000ufp,DELPHI:2000wje,L3:2000vgx,ALEPH:1999smx}}\\
    $R_\mu$ & & $20.784 \pm 0.034$ & \\
    $R_\tau$ & & $20.764 \pm 0.045$ & \\
    \hline
    $A_e$ & \multirow{3}{*}{$Z$ pole electron asymmetry parameter} & $0.1515 \pm 0.0019$ & \cite{Workman:2022ynf,OPAL:2001brm,SLD:2000ujp,ALEPH:2001uca,DELPHI:1999yne,L3:1998oan,SLD:1996gjt,SLD:1994kvj}\\
    $A_\mu$ & & $0.142 \pm 0.015$ & \cite{Workman:2022ynf,SLD:2000ujp}\\
    $A_\tau$ & & $0.143 \pm 0.004$ & \cite{Workman:2022ynf,OPAL:2001brm,SLD:2000ujp,ALEPH:2001uca,DELPHI:1999yne,L3:1998oan}\\
    \hline
    $A_{FB}^{(0,e)}$ & \multirow{3}{*}{$Z$ pole forward-backward asymmetry} & $0.0145 \pm 0.0025$ & \multirow{3}{*}{\cite{Workman:2022ynf,OPAL:2000ufp,DELPHI:2000wje,L3:2000vgx,ALEPH:1999smx}}\\
    $A_{FB}^{(0,\mu)}$ & & $0.0169 \pm 0.0013$ & \\
    $A_{FB}^{0,\tau}$ & & $0.0188 \pm 0.0017$ & \\
    \hline
    $\Delta a_\mu$ & & $(3.8 \pm 6.3) \times 10^{-12}$ & \cite{
    Aliberti:2025beg,collaboration2025measurementpositivemuonanomalous}\\
    \hline
    $y_\mu$ & muon Yukawa coupling & $1.12 \pm 0.2$ & \multirow{2}{*}{\cite{Workman:2022ynf,ATLAS:2022vkf,CMS:2022dwd}}\\
    $y_\tau$ & $\tau$ Yukawa coupling & $0.94 \pm 0.07$ & \\
    \hline
    $BR(\mu \rightarrow e \gamma)$ & $\mu \rightarrow e \gamma$ branching fraction & $< 1.5 \times 10^{-13}$ & \cite{MEGII:2025gzr}\\
    $BR(\tau \rightarrow e \gamma)$ & $\tau \rightarrow e \gamma$ branching fraction & $< 3.3 \times 10^{-8}$ & \cite{BaBar:2009hkt}\\
    $BR(\tau \rightarrow \mu \gamma)$ & $\tau \rightarrow \mu \gamma$ branching fraction & $< 4.2 \times 10^{-8}$ & \cite{Belle:2021ysv}\\
    $\Gamma^{\textrm{conv}}_{\textrm{Au}} / \Gamma^{\textrm{capt}}_{\textrm{Au}}$  & $\mu-e$ conversion in gold nuclei & $< 7 \times 10^{-13}$ & \cite{SINDRUMII:2006dvw}\\
    \end{tabular}
  \end{ruledtabular}
\end{table}

\subsection{\label{sec:level1c}Graph grammar construction}
There are multiple options for the construction of a consistent graph grammar to represent the lepton portal matter framework (see \cite{Wojcik:2024lfy} for a pedagogical discussion). A viable heterogeneous graph grammar for this framework consists of particle nodes and coupling nodes, with edges that encode the appropriate field contractions. As previously discussed, we only need to keep particle nodes for the new vectorlike fermion states (the portal matter and the $U(1)_D$-neutral vectorlike leptons). It is noteworthy that with the addition (or deletion) of a particle node, all gauge-allowed couplings of that particle to the existing particles in the model are automatically added (or deleted); when a particle is added, the continuous values of these couplings and the BSM particle mass are selected by the RL agent using a flat prior from the theorist-specified range of these parameters. 

There are several options for how to encode the particle properties (their masses, their couplings to the three generations of SM leptons, their $U(1)_D$ charge, and their electroweak representations) for the BSM states. As in \cite{Wojcik:2024lfy,Wojcik:2024azu}, the possible coupling nodes in a BSM graph consist of the Yukawa couplings of the BSM leptons to each other via the SM Higgs or the dark Higgs, and there are various ways to encode the properties of these coupling nodes in the graph grammar. Finally, there are at least two edge types that connect particle nodes to coupling nodes: $e_1=g_1 \overline{F} P_R \square+g_2 \overline{\square} P_R F$ amd $e_2=g_1\overline{\square}P_R F+g_2 \overline{F} P_R \square$ for a new fermion $F$. This provides a means to distinguish between the couplings of the form $y^q_{LE}$ and $y^q_{EL}$ (with $q=+,-,0$) and $\lambda^{0\pm}_F$ and $\lambda^{\pm 0}_F$ for $F=L,E$, using the notation of Eq.~(\ref{eq:yukawasfullmodel}). Among the possible embeddings, two choices were made in \cite{Wojcik:2024lfy,Wojcik:2024azu}, as follows:

\begin{itemize}
\item {\bf Grammar A}. Within this graph grammar, there is a single particle node type. The individual properties of the different BSM particles are specified in feature vectors: 
\begin{equation}
L_\pm\!: (M^{L\pm},\vec{\lambda}_L, \pm 1,0), \;  E_\pm\!: (M^{E\pm},\vec{\lambda}_E, \pm 1,1),\; L_0\!: (M^{L0},\vec{y}_L, 0,0), \; E_0\!: (M^{E0},\vec{y}_E, 0,1),
\end{equation}
 in which the final entry of each feature vector labels the $SU(2)_L$ representation ($0$ denotes a doublet and $1$ a singlet). There is a single coupling node type, with the following feature vectors that label the Yukawa coupling sets in $\mathcal{L}_Y^{LE,q}$ and $\mathcal{L}_Y^{\pm,0}$: 
\begin{equation}
(y^\pm_{LE},y^\pm_{EL},0),\;\; (y^0_{LE},y^0_{EL},0), \;\; (\lambda^{0 \pm}_{E,L},  \lambda^{\pm 0}_{E,L}, 1).
\end{equation} 
In these feature vectors, a final entry of $0$ denotes Yukawa couplings to the SM Higgs and $1$ indicates Yukawa couplings to the dark Higgs. Grammar A also has the minimal set of two edges $e_1$ and $e_2$ as discussed above.
\item {\bf Grammar B}. This graph grammar distinguishes between BSM vectorlike lepton doublets and singlets at the node level. There are two particle node types: doublets and singlets. The doublet particle node has feature vectors 
\begin{equation}
L_\pm\!: (M^{L\pm},\vec{\lambda}_L^\pm, \pm 1),\;\;  L_0\!: (M^{L0},\vec{y}_L^0, 0),
\end{equation}
while the singlet particle node has feature vectors 
\begin{equation}
E_\pm\!: (M^{E\pm},\vec{\lambda}_E^\pm, \pm 1),\;\; E_0\!: (M^{E0},\vec{y}_E^0, 0).
\end{equation} There are several types of coupling nodes in Grammar B: doublet-doublet (DD), singlet-singet (SS), and doublet-singlet (DS). The feature vectors for the doublet-doublet and singlet-singlet coupling nodes, which represent Yukawa interactions with the dark Higgs, are
\begin{equation}
{\rm DD}\!: (\lambda^{0 \pm}_{L},  \lambda^{\pm 0}_{L},1),\;\; {\rm SS}\:  (\lambda^{0 \pm}_{E},  \lambda^{\pm 0}_{E},1),
\end{equation}
and the doublet-singlet coupling node feature vectors, which represent Yukawa couplings to the SM Higgs, take the form
\begin{equation}
{\rm DS}\!: (y^\pm_{LE},y^\pm_{EL},0),\;\; (y^0_{LE},y^0_{EL},0).
\end{equation}
In Grammar B, there are four edge types. Two represent the needed contractions for the interactions of doublet and singlet BSM fields with the SM Higgs, and the remaining two are for interactions of doublet and singlet fields with the dark Higgs. The edge $e_D$ is for couplings of the form $y^{Q_D}_{LE}\overline{F} P_R \square+y^q_{EL} \overline{\square} P_R F$, while the edge $e_S$ represents couplings of the form $y^q_{LE}\overline{\square}P_R F+y^q_{EL} \overline{F} P_R \square$, in which $q$ labels the $U(1)_D$ charge of the fermion $F$. The edge $e_{DD}$ is for doublet-doublet interactions with the dark Higgs, which takes the form $\lambda^{0\pm}_L\overline{F} P_R \square+\lambda^{\pm 0}_L \overline{\square} P_R F$  for a fermion $F$ with zero dark charge, and  $\lambda^{0\pm}_L\overline{\square}P_R F+\lambda^{\pm 0}_L \overline{F} P_R \square$ for a fermion $F$ with nonzero dark charge. Finally, the edge $e_{SS}$ is for singlet-singlet interactions with the dark Higgs, which are $\lambda^{0\pm}_E\overline{F} P_R \square+\lambda^{\pm 0}_E \overline{\square} P_R F$  for a fermion $F$ with zero dark charge, and  $\lambda^{0\pm}_E\overline{\square}P_R F+\lambda^{\pm 0}_E \overline{F} P_R \square$ for a fermion $F$ with nonzero dark charge.
 \end{itemize}
The primary difference between Grammars A and B is that for Grammar A, doublets and singlets are treated together, so that knowledge is shared for the agent's handling of electroweak doublet and singlet BSM fields, but they are treated independently in Grammar B, with different neural network weights for each type of field. In \cite{Wojcik:2024lfy,Wojcik:2024azu}, accommodating $\Delta a_\mu$ for the minimal number of two BSM particles targeted specific graph topologies, which could involve electroweak doublets or singlets or both. In part for this reason, Grammar A was more efficient in finding models in the previous study. A question of interest for our current study, in which we anticipate that many other graph topologies can also correspond to viable models with small numbers of BSM fields, is the extent to which the specifics of the graph grammar drives the effectiveness of finding theoretically interesting models. First, however, we must turn to the issue of setting up our reinforcement learning model environment, which we turn to in the next section.

\section{\label{sec:level2}Exploring the model space with updated constraints}
Reinforcement learning is modeled as a Markov decision process in which the agent samples states from a specified state space $\mathcal{S}$, then performs an action from the allowed possibilities in the action space $\mathcal{A}$ (the agent can add a new particle multiplet, remove an existing multiplet, or modify the parameters of an existing multiplet), which is associated with a reward evaluated according to a policy $\pi_\theta$. In the prior study \cite{Wojcik:2024lfy,Wojcik:2024azu}, the agent was trained according to the H-PPO (hybrid proximal policy optimization) algorithm, within an actor-critic setup with multiple actors corresponding to the hierarchical discrete or continuous actions of adding/deleting/modifying BSM particles and their associated couplings. For a review of this methodology, see \cite{Wojcik:2024lfy}.

In this study, we follow the same approach as in \cite{Wojcik:2024lfy,Wojcik:2024azu}.  Each episode of the reinforcement learning agent starts with a randomly initialized model graph, as constructed according to either Grammar A or B as described in the previous section. The agent then takes actions to modify the model graph dictated by the policy, which remains the same in this study as in \cite{Wojcik:2024lfy,Wojcik:2024azu}. An episode ends when the agent has either found a state that satisfies our definition of a terminal state or has reached the maximum number of steps allowed in an episode. The agent receives a reward based on the final state of the model graph at the end of each episode. 

\subsection{\label{sec:level3}Model Evaluation and Reward Function}
The log-likelihood difference between the SM and the BSM predictions is a useful metric for evaluating our new physics models. Moreover, because we wish to find simpler models, we use this difference in the log-likelihoods along with a penalty term for the number of new particles introduced in the model defined by a score function $K$ of a state $s$ using a variable that acts like the Akaike Information Criterion (AIC):
\begin{eqnarray}
  K(s) \equiv \log \left(\frac{L(\text{Data|s})}{L(\text{Data|SM})} \right) - kn_{\text{particles}},
\end{eqnarray}
where $L(\text{Data|s})$ is the likelihood of the data given the model graph $s$, $L(\text{Data|SM})$ is the likelihood of the data given the Standard Model, $n_{\text{particles}}$ is the number of new particles introduced in the model graph $s$, and $k$ is a (positive) constant. Clearly, a score of $K=0$ represents the SM.  In the prior study \cite{Wojcik:2024lfy,Wojcik:2024azu}, a log-likelihood difference of $+ 9.05$ addressed the pre-2025 $\Delta a_\mu$ value using just two vectorlike leptons, leading to the definition of a terminal state as $ K(s_{\text{terminal}}) \geq 8.$  Thus, in the previous study, all the models found added only two new vectorlike leptons, and gauge invariance made counting the types of distinct models a relatively easy task. In this study, we will explore a range of values for the complexity penalty $k$ and the score cutoff $\xi$ to determine how these parameters affect the number and types of models found by the agent.

However, as previously stated, the value of $\Delta a_\mu$ has shifted since the 2025 update to the SM theoretical prediction \cite{Aliberti:2025beg}, which when combined with the final experimental world average \cite{collaboration2025measurementpositivemuonanomalous}, yields $\Delta a_\mu = 38(63) \times 10^{-11}$, a value that is consistent with the SM prediction. Adopting this updated prediction removes the need for a sizable new-physics contribution to explain $\Delta a_\mu$. We therefore reformulate the search objective to identify models compatible with current experimental bounds, treating $\Delta a_\mu$ as another constraint rather than letting it drive the search. 

The first step we must undertake is to specify our definition of a terminal state that is appropriate for this analysis. We will define a terminal state in this study using a particular score as a cutoff $K(s)>\xi$, where $\xi \in \mathbb R$. Equivalently, the log-likelihood improvement relative to the SM must exceed $kn_{\text{particles}}+\xi$. The terminal state criterion, therefore, combines fit quality with a preference for simpler models. Although the updated $\Delta a_\mu$ is consistent with the adopted SM prediction, the SM does not exactly maximize this individual likelihood term. For the Gaussian likelihood used here, the maximum improvement to the score function from $\Delta a_\mu$ within $1\sigma$ is approximately $0.18$; such an improvement can compensate for the one-multiplet penalty at $k=0.1$, provided that the remaining observables contribute sufficiently little deterioration. Two-multiplet models may also satisfy if the score cutoff is sufficiently negative, even when the likelihood improvement does not fully compensate for their complexity penalty. Larger penalties require additional likelihood improvements from other observables, which are more difficult to achieve; thus, the number of terminal models is expected to decrease with increasing $k$. 

One of the goals of this study is to explore the trade-off between having a more permissive score cutoff, which we na\"ively expect to allow for a larger number of terminal states, and a more restrictive cutoff. If the score cutoff is too high (for example, $\xi=1.0$), the agent will be forced to find models that improve the fit relative to the SM, and given that we have no significant anomaly to address, these models will not pass the precision constraints within $1\sigma$ of the experimentally observed values, and thus will be disqualified as terminal states. If the score cutoff is too low (for example, $\xi=-5.0$), the agent will be allowed to find models that are significantly worse than the SM, which will not be useful for model building; moreover, an easy threshold can stop a trajectory before the agent improves the parameters or constructs a more elaborate model, potentially limiting the opportunity to explore more complex BSM spaces. The choice is therefore a trade-off between the number of terminal states found and the complexity of the models discovered. Any cutoff $K(s) > 0$ corresponds to an improvement over the SM and will exclude the SM from the set of terminal states, while a cutoff of $K(s)<0$ will allow the SM to be included in the set of terminal states, and because the SM itself now passes all the constraints, the smallest number of particles in a terminal state can be zero. Thus, we have to be careful in the terminal state definition if the score cutoff is chosen to be sub-zero, necessitating the inclusion of a strict BSM particle requirement, while for the SM cutoff, such a requirement is not necessary. In this paper, we explore $\xi \in \{ -0.5, -0.05, 0.0, 0.5 \}$, and for negative cutoffs, we explicitly demand that the state contain at least one new particle. A terminal state, therefore, satisfies all the electroweak precision constraints within $1\sigma$, is strictly below the charged lepton flavor experimental constraints given in Table~\ref{observablestable}, and has a score $K(s)>\xi$ with at least one new particle for $\xi<0$. An objection to this approach may be that by allowing both the complexity penalty and the score cutoff to change, we are traversing the same space of models in different ways, and thus the results may be difficult to interpret in a cohesive way. The reader need not be worried about this, however, for any analysis of the results for the score function cutoff $\xi$ is always done for a fixed complexity penalty $k$.

With our terminal state definition now in place, we turn our attention to reward function definitions, which provide continuous feedback to the agent. In the previous study \cite{Wojcik:2024lfy,Wojcik:2024azu}, the following three reward functions were used: Defining $K_{\max}\equiv \max_{\tau<t} K_\tau$:

\begin{equation}
\begin{aligned}
R_{\mathrm{I}}(K_t,K_{\max})&=
\begin{cases}
0,& K_t \le K_{\max}, \\[6pt]
\dfrac{\log\!\left(K_{\max}/K(s_t)\right)}
{\max\!\left(\log|K_t|,\log|K_{\max}|\right)},& K_{\max} < K_t < 0, \\
K_t + \left(K_t-\theta(K_{\max})\right),& K_t > K_{\max},\ K_t > 0,
\end{cases}
\end{aligned}
\end{equation}
\begin{equation}
\begin{aligned}
R_{\mathrm{IIa}}(K_t,K_{\max})&=
\begin{cases}
0,& K_t \le K_{\max}, \\[6pt]
\displaystyle\sum_j\left[j\theta(K_t-m_i)-j\theta(K_{\max}-m_i)\right],& K_t > K_{\max},
\end{cases}
\\
R_{\mathrm{IIb}}(K_t,K_{\max})&=\begin{cases}
0,& K_t \le K_{\max}, \\[6pt]
\displaystyle\sum_j\left[j\theta(K_t-m_i')-j\theta(K_{\max}-m_i')\right],& K_t > K_{\max},
\end{cases}
\\
\vec{m}&\equiv [-10,-5,-2,1], \quad
\vec{m}\,'\equiv [-10^{15},-10^{10},-10^5,-100,\vec{m}].
\end{aligned}
\end{equation}
All three of these rewards encourage the agent to improve the log-likelihood difference but in different ways: $R_\mathrm{I}$ provides a continuous reward that is sensitive to the magnitude of the improvement, rewarding the agent if it beats its historical best score; $R_{\mathrm{IIa}}$ and $R_{\mathrm{IIb}}$ provide discrete rewards based on whether the improvement crosses certain thresholds, but improvements within those thresholds receive no reward. For a detailed comparative analysis of these reward functions, see \cite{Wojcik:2024lfy}. For the purposes of this study, we choose $R_{\mathrm{I}}$ as the baseline comparison reward function. 

While $R_{\mathrm{I}}$ is a viable reward function, its reliance on the historical best score can result in sparse reward signals. In the absence of an anomaly, where the purpose of the reward function is not simply to find the largest improvement in the log-likelihood difference, we introduce a new reward function that provides dense feedback to the agent and which includes an observable-dependent reward component to encourage the discovery of experimentally testable BSM scenarios, thus shifting the emphasis from exclusively maximizing statistical agreement with existing measurements towards identifying phenomenologically viable and experimentally accessible extensions of the Standard Model, which we choose here to be $BR(\mu\to e\gamma)$ given the MEG II experiment's recent updated limit \cite{MEGII:2025gzr} and future expected design sensitivity for demonstrative purposes and hope the illustrative method can be extended to other observables. We call this new reward function $R_{\mathrm{IIIa}}$:
\begin{align}
    R_{\mathrm{IIIa}} = R_{\text{physics}} + R_{\text{constraints}} + R_{\text{observable}} + R_{\text{terminal}},
\end{align}
where each component is defined as follows:
\begin{itemize}
    \item \textbf{$\bm{R}_{\text{physics}}$:} We retain the improvement in the particle-penalized score $K(s)$ as a reward component, which encourages the agent to find models that improve the fit quality while minimizing the number of new particles. This is given by:
    \begin{equation}
        R_{\text{physics}} = 20\tanh\!\left(\frac{\Delta p_t}{10}\right),
    \end{equation}
    where $\Delta p_t$ is the signed logarithmic change in the score function, defined as:
    \begin{equation}
        \Delta p_t = \operatorname{sgn}(K_t)\log(1+|K_t|) - \operatorname{sgn}(K_{t-1})\log( 1+|K_{t-1}|).
    \end{equation}
    Unlike the previous reward functions, this component provides a continuous reward signal that is sensitive to the magnitude of the improvement in the score function. This contribution is positive for an improvement, negative for a deterioration, and zero for an unchanged score. We note here that the signed logarithmic transformation can assign disproportionately large rewards to transitions across the zero-score threshold, which is desirable in the context of our study, as it encourages the agent to find models that improve the fit.
    \item \textbf{$\bm{R}_{\text{constraints}}$:} While the score function encodes some information about the constraints violated, it may not fully capture the severity of one violation if another partly balances it. Thus, we include additional penalties for constraint violations to ensure that the agent is aware of the severity of the violation and can adjust its actions accordingly, though we do not want this part of the reward to dominate the overall reward, and thus we normalize the constraint violations penalty such that its relative importance is controlled. We can concisely express the constraint penalties as
    \begin{align}
        R_{\text{constraints}} = -0.1N_{\mathrm{EWPO},t} - 0.5N_{g-2,t} - 0.5I_{\mathrm{obs},t}
    \end{align}
    i.e., constraint penalties subtract $0.1$ for each failed electroweak constraint and $0.5$ for each failed anomalous-magnetic-moment constraint, and an additional penalty of $0.5$ applies when the LFV experimental-limit checks fail. It should be noted that this is not a hard restriction; the actual restriction comes from the terminal state definition, which requires that the model satisfy all constraints within the specified tolerance to be considered terminal.
    \item \textbf{$\bm{R}_{\text{observable}}$:} The third term rewards the agent for staying close to the experimentally observed limit for a specific observable. We define a function $F(d_t)$ to measure the distance from the experimental limit,
    \begin{equation}
        F(d_t) = 0.5\exp\!\left[-\left(\dfrac{d_t}{0.4}\right)^2\right] - 2\operatorname{max}(0, d_t),
    \end{equation}
    where $d_t$ is defined as:
    \begin{equation}
        d_t = \log\!\left[ \frac{\operatorname{BR}_t(\mu\to e\gamma)}{1.5\times10^{-13}} \right],
    \end{equation}
    and the second term in $F(d_t)$ is a penalty for exceeding the experimental limit. This function rewards values that are close to the experimental limit and penalizes values that exceed it; the penalty depends on the severity of the exceedance. The best way to understand the behavior of this function is to visualize it, as shown in Figure~\ref{fig:observable_reward}. The dashed curve represents the Gaussian contribution, while the solid curve includes the additional penalty for exceeding the experimental upper limit. We reward the agent for staying close to the experimental limit, while penalizing it for exceeding that limit. The LFV reward is a shaping term that favors branching ratios in a selected range below the experimental upper bound. The step reward \(F(m)\) peaks at \(\operatorname{BR}(\mu\to e\gamma)=1.5\times10^{-13}\) and becomes negative above approximately \(2.36\times10^{-13}\). We need not worry that this will incentivize the agent to exceed the experimental limit because the terminal state definition requires that the BR remain strictly below it. Moreover, as with $R_{\text{constraints}}$, we choose a small normalization for this term so it does not dominate the overall reward but still provides a continuous signal to the agent to gently guide it toward models that are close to the experimental limit. The preference for terminal states that saturate the experimental limit from below is reinforced by the terminal reward, which we discuss next.
    \begin{figure}[htbp]
        \centering
        \includegraphics[width=0.9\linewidth]{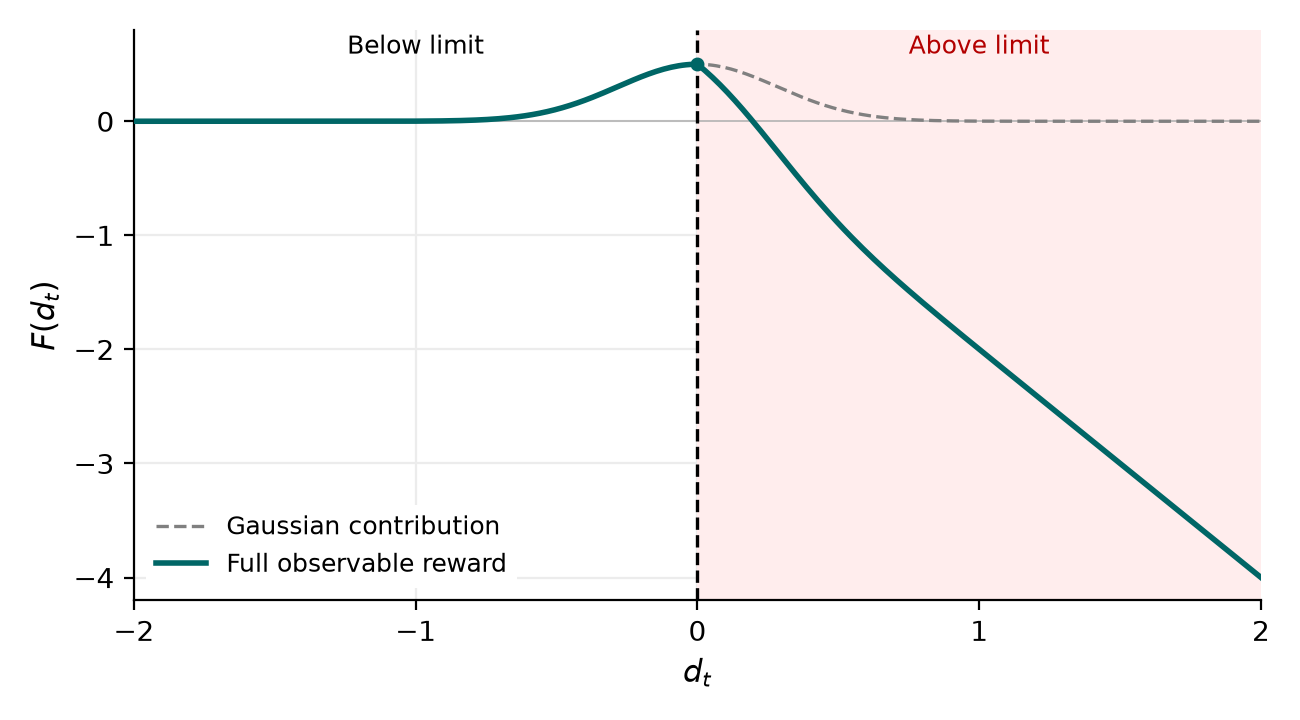}
        \caption{The observable-dependent reward as a function of the logarithmic distance $d_t$ from the experimental upper limit on $\operatorname{BR}(\mu\to e\gamma)$. The dashed curve represents the Gaussian contribution, while the solid curve includes the additional penalty for exceeding the experimental upper limit.}
        \label{fig:observable_reward}
    \end{figure}
    \item \textbf{$\bm{R}_{\text{terminal}}$:} This term is activated only when the current state is terminal. A terminal state containing particles receives an observable-dependent bonus when its branching ratio does not exceed the adopted LFV upper limit. A terminal state containing no particles receives a penalty of $-20$, while nonterminal states receive no contribution from this term. Defining $B_t \equiv \operatorname{BR}_t(\mu\to e\gamma)$, we write
    \begin{align}
    R_{\mathrm{terminal}}(s_t) =
    \begin{cases}
    5\exp\!\left[-\left(\dfrac{\log_{10}(B_t/B_{\mathrm{lim}})}{0.4}\right)^2\right], & T_t=1,\ N_t>0,\ 0<B_t\leq B_{\mathrm{lim}},\\
    -20, & T_t=1,\ N_t=0,\\
    0, & \text{otherwise}.
    \end{cases}
    \end{align}
    The terminal bonus uses the same Gaussian center and width as $R_{\mathrm{observable}}$ but provides no reward for finishing above the experimental limit (we could include a penalty for such cases but because the state is a terminal state, the BR will not exceed the experimental limit anyway). Throughout the allowed region, it increases with the branching ratio and approaches $5$ as $B_t\to B_{\mathrm{lim}}^{-}$. Its relatively larger normalization provides an additional incentive to reach a terminal state containing particles with a branching ratio close to the LFV upper limit. We note again that although the terminal LFV bonus provides an additional incentive to terminate within the specified branching-ratio interval, it does not impose this interval as a strict termination condition.
\end{itemize}

In essence, $R_{\mathrm{IIIa}}$ favors improved fits, smaller particle content, and branching ratios near the chosen LFV targets, while penalizing constraint violations. The complexity coefficient \(k\) enters directly through the score function, whose signed logarithmic change determines the score-improvement reward. Because score-based termination is enabled, \(k\) also enters the terminal criterion. The reward function, while quite complex, is designed to provide the agent with a rich set of feedback signals that $R_{\mathrm{I}}$ lacks and guide the agent toward models that are both consistent with experimental constraints and exhibit interesting phenomenology. Because of its complexity, however, the reward is not optimal, but we employ it here to illustrate the flexibility of our framework in incorporating different phenomenological objectives. One of the disadvantages, for instance, is that the physics reward produces weak feedback for small relative improvements, whereas sufficiently large transformed improvements become difficult to distinguish as the reward approaches saturation. Thus, while the direction of improvement is retained, information about its absolute magnitude is somewhat lost. The other potential concern is reward hacking: because the reward has so much flexibility, the agent may learn to exploit the reward function in unexpected ways, dodging the penalties while still achieving a high reward without necessarily learning how to explore the parameter space efficiently. Such a reward hacking strategy may also cause the agent to accumulate small rewards by remaining in non-terminal states (say, by repeatedly collecting the observable reward even if the state isn't terminal). This is largely mitigated by a separate reward of $+100$ for terminating in a terminal state, which is considerably larger than the maximum per-step observable reward of $0.5$. We emphasize again that the main components of the reward function are the physics and the terminal rewards. The observable-dependent reward and the constraint violation penalties are additional shaping terms that provide continuous guidance toward models with interesting phenomenology, but they do not dominate the overall reward. 

We also consider an alternative reward function, $R_{\mathrm{IIIb}}$, which closely resembles $R_{\mathrm{IIIa}}$ for comparison purposes:
\begin{equation} 
  R_{\mathrm{IIIb}} = R_{\text{physics}} + R_{\text{constraints}} -20(1-T_t), 
\end{equation}
where
\(T_t\) is the terminal state indicator, which is 1 if the current state is terminal and 0 otherwise. Thus, $R_{\mathrm{IIIb}}$ retains the dense reward structure of $R_{\mathrm{IIIa}}$ but removes the observable-dependent reward component. Moreover, because $R_{\mathrm{IIIb}}<0$ for every non-terminal contribution, the agent cannot accumulate positive rewards by remaining in non-terminal states, and because of the redefined terminal reward, we cannot consider this a controlled LFV study, though it can still be used to investigate whether the additional phenomenological guidance in $R_{\mathrm{IIIa}}$ is actually beneficial or unnecessarily restricts exploration. The new terminal reward, however, introduces a trade-off between exploration and construction efficiency. The penalty may discourage the exploration of intermediate model configurations that initially exhibit poor phenomenological properties but subsequently lead to favorable solutions. The inclusion of $R_{\mathrm{IIIb}}$ therefore enables us to investigate the effect of a stronger termination incentive on the agent's ability to navigate the BSM model space.

Having detailed the changes to the terminal state and reward function definitions, we now proceed to describe the changes made to the state space, $\mathcal{S}$, and action space, $\mathcal{A}$ of the reinforcement learning environment. As before, an element of the state space can be written as
\begin{equation}
  s_t = \{ \mathcal{G}, \vec{n}_{\text{particles}}, K_{\text{max}}, n_{\text{steps}}\},
\end{equation}
where \(\mathcal{G}\) is the BSM model graph, \(\vec{n}_{\text{particles}}\) is a $6-$dimensional vector of particle counts, \(K_{\text{max}}\) is the maximum score function value achieved in the episode up to step \(t\), and \(n_{\text{steps}}\) is the number of steps that have been taken in the episode so far. 

\begin{table}
\caption{\label{tab:parameter_bounds}
The parameter ranges used for the RL scan. $n_{\text{particles}}$ denotes the total number of BSM particles in the model; $n_{\text{doublets}}$ and $n_{\text{singlets}}$ denote the number of BSM doublets and singlets, respectively. }
\begin{ruledtabular}
\begin{tabular}{lcc}
\textrm{Parameter} &
\textrm{Lower Limit} &
\textrm{Upper Limit} \\
\colrule
$M^{L,0},\,M^{L,\pm}$ & $1.0$ TeV & $7$ TeV \\
$M^{E,0},\,M^{E,\pm}$ & $0.35$ TeV & $7$ TeV \\
$|y_L^0,\,y_E^0|$ & $10^{-12}$ & $0.03$ \\
$|\lambda_E^\pm,\,\lambda_L^\pm|$ & $10^{-10}$ & $3$ \\
$|y_{LE}^0,\,y_{LE}^\pm,\,y_{EL}^0,\,y_{EL}^\pm|$& $10^{-10}$ & $3$ \\
$|\lambda_L^{0\pm},\,\lambda_L^{\pm0},\,\lambda_E^{0\pm},\,\lambda_E^{\pm0}|$& $10^{-10}$ & $3$ \\
n$_{\text{doublets}}$ & $0$ & $6$ \\
n$_{\text{singlets}}$ & $0$ & $6$ \\
\end{tabular}
\end{ruledtabular}
\end{table}

As before, to provide a controlled numerical domain for training and likelihood evaluation, we restrict the latter to the intervals listed in Table~\ref{tab:parameter_bounds}. The vectorlike doublet masses range from $1$ to $7\;\mathrm{TeV}$, while the singlet masses are allowed to range from $0.35$ to $7\;\mathrm{TeV}$~\footnote{The direct limits on the masses of the $U(1)_D$-neutral electroweak singlets and the PM electroweak singlets from high energy colliders differ due to the distinct decay modes available to each type of these particles; however, for simplicity in this study, both are allowed to have the same lower bound on their masses. In practice, very few models are obtained with electroweak singlet masses near this lower limit, rendering this distinction insignificant for the purposes of our study.}.  We take all Yukawa couplings to be real and allow both positive and negative signs. Their magnitudes lie between $10^{-10}$ and $3$, except for the couplings $y_L^0$ and $y_E^0$, which are restricted to $[10^{-12},\,0.03]$ to avoid the regime where the SM leptons' mixing with the BSM particles through the SM higgs become too large to destroy perturbativity. To keep the likelihood evaluation computationally manageable, we allow at most six additional doublet and six additional singlet fermion multiplets, corresponding to a maximum of twelve multiplets. Within these bounds, we impose no further restriction to the number of particles the model is allowed to add. Instead, the complexity term $kn_{\mathrm{particles}}$ favors smaller particle content through the score used for model evaluation and terminal-state eligibility. These penalties express a preference for compact models while allowing the agent to introduce further multiplets when doing so improves the expected cumulative reward. In particular, the incremental cost of adding a particle can be outweighed by the reward for reaching a successful terminal state, provided that the resulting model satisfies the penalized score threshold and the other terminal requirements.

\section{\label{sec:level4}Results and Discussion}
As in the previous study, to perform the analysis, we use a python based learning environment using PyTorch Geometric, built upon PyTorch~\cite{2019arXiv190302428F}. Each agent is trained using 32 parallel environments, initialized with models sampled from the parameter space in Table~\ref{tab:parameter_bounds} using a uniform prior over the initialization variables. The agent follows its policy for 40 steps in each environment before updating its parameters using H-PPO. We repeat this procedure for 1000 training rounds, yielding a total of $32\times40\times1000=1{,}280{,}000$ models that the agent can sample per run. Episodes terminate upon reaching a terminal state and are otherwise truncated after 250 steps. We record all terminal models encountered during training. To assess variability arising from the initial model states, initialization, and stochastic action selection, we repeat each experiment ten times with independent random initializations. Depending upon the computational infrastructure, each individual run may take about $8-15$ hours to finish, excluding any further analysis. 

In our runs, we compare results by studying the effects of the following on the RL agent's performance:
\begin{enumerate}
  \item \textbf{Graph Representation: }We retain the two different graph representations from the previous analysis, described in section \ref{sec:level1c}: Grammar A which encodes particles and couplings using two general node types, with their distinctions stored as node features, and Grammar B which uses five specialized node types to distinguish singlet and doublet fermions and three coupling classes.
  \item \textbf{Training Epochs: }We consider 5, 10, and 15 optimization epochs per H-PPO update. Each epoch performs a pass over the collected rollout data, controlling how extensively the agent reuses its experience before collecting additional transitions. While this may improve sample efficiency, excessive reuse can cause the policy to overfit the current rollout batch, which may suffer from statistical fluctuations in the algorithm's estimation of expected reward.
  \item \textbf{Complexity Penalty: }We consider complexity coefficients $k\in\{0.1,\,0.5\}$, which determine the penalty per additional fermion multiplet in the score $K(s)$. Larger values require a greater likelihood improvement to compensate for additional particle content. 
  \item \textbf{Entropy Regularization: }The entropy coefficient $\beta$ controls the weight of the entropy bonus in the policy objective. Larger coefficients favor broader action distributions and encourage exploration, while smaller coefficients allow the policy to concentrate more strongly on actions with higher estimated returns. We consider $\beta\in\{0.01,\,0.1,\,0.25,\,0.5,\,0.7\}$ to investigate the effect of this exploration incentive on the models found by the agent.
  \item \textbf{Terminal-score threshold: } We consider thresholds $K_{\mathrm{cut}}\in\{-0.05, 0.0, \,0.5,\,1\}$, with terminal eligibility requiring $K(s)>K_{\mathrm{cut}}$. A higher threshold requires a greater improvement in the log-likelihood difference to compensate for the complexity penalty, while a lower threshold is more permissive.
\end{enumerate}
As our baseline, we skip layers for all experiments, i.e. we append the each node's original feature vectors to the existing neural network architecture, first, immediately after the neural network's shared message-passing layers, and second, onto the final node feature vectors before the final node level multilayer perceptron (MLP) so decisions such as which particle to delete or which parameter to modify can directly use that node's original properties. Moreover, following the previous study's finding that the benefits of the combined normalization procedure depended on the configuration and performance metric \cite{Wojcik:2024lfy,Wojcik:2024azu}, we omit both adaptive reward normalization and advantage standardization in our study for simplicity, though we note that these techniques may be beneficial in certain configurations and for certain performance metrics.

\subsection{\label{sec:level5}Model Classification}
A model is counted as a separate terminal state if either of the following conditions is satisfied: (1) it contains a different particle content, or (2) it contains the same particle content but different masses and Yukawa couplings. Even if (2) were discounted as a separate terminal state, the agent still finds a large number of distinct models with different particle content. Thus, we need a classification scheme to organize the models found by the agent. We classify the models according to the $U(1)_D$ charges of their new particles, as follows:
\begin{itemize}
  \item \textbf{Portal Matter:} Models containing only vectorlike electroweak doublet and/or singlet fermions with a dark charge $Q_D=\pm1$.
  \item \textbf{Vectorlike Leptons: }Models containing only vectorlike electroweak doublet and/or singlet fermions with dark charge $Q_D=0$.
  \item \textbf{Both: }Models containing both portal matter and standard ($Q_D=0$) vectorlike leptons.
\end{itemize}
Within each class, we further categorize models according to the connectivity of its physical Yukawa interaction graph:
\begin{itemize}
    \item \textbf{Single-particle (zero-edge) models:} Models containing exactly one new particle with no physical Yukawa interaction edge.
    \item \textbf{Connected models:} Models containing two or more new particles, all belonging to the same connected interaction component. Note that in the prior study \cite{Wojcik:2024lfy,Wojcik:2024azu}, all models found were of this type because this connected interaction component among the BSM fields was needed to achieve the chiral enhancement needed to boost the value of $\Delta a_\mu$. 
    \item \textbf{Disconnected models:} Models containing two or more new particles distributed across multiple interaction components. These may include isolated particles, separate interacting groups, or a combination of both.
\end{itemize}
Connectivity is determined using only the doublet--singlet, doublet--doublet, and singlet--singlet Yukawa interactions. Consequently, `disconnected' refers specifically to this interaction graph and does not imply the absence of other physical interactions. It should be noted that the connectivity of the graph is determined by the physics, not by arbitrarily turning on or off certain Yukawa interactions. For instance, if the agent adds two particles, which are different under the SM representation but same under $U(1)_D$, they will be connected through the SM Higgs yukawa interaction, and thus the model will be classified as connected. Similarly, if the agent adds two particles that are same under the SM representation but one carries a dark charge and the other does not, they will be connected through the dark Higgs interaction. Conversely, if the agent adds two particles that are same under the SM but carry a different dark charge, they will not be connected through any physical interaction and thus the model will be classified as disconnected. 

Occasionally, we further distinguish the models found by the $SU(2)_L$ representations of their new particles, distinguishing models containing only singlets, only doublets, or both, though we usually suppress this distinction for simplicity.

\subsection{\label{sec:level6}Results}
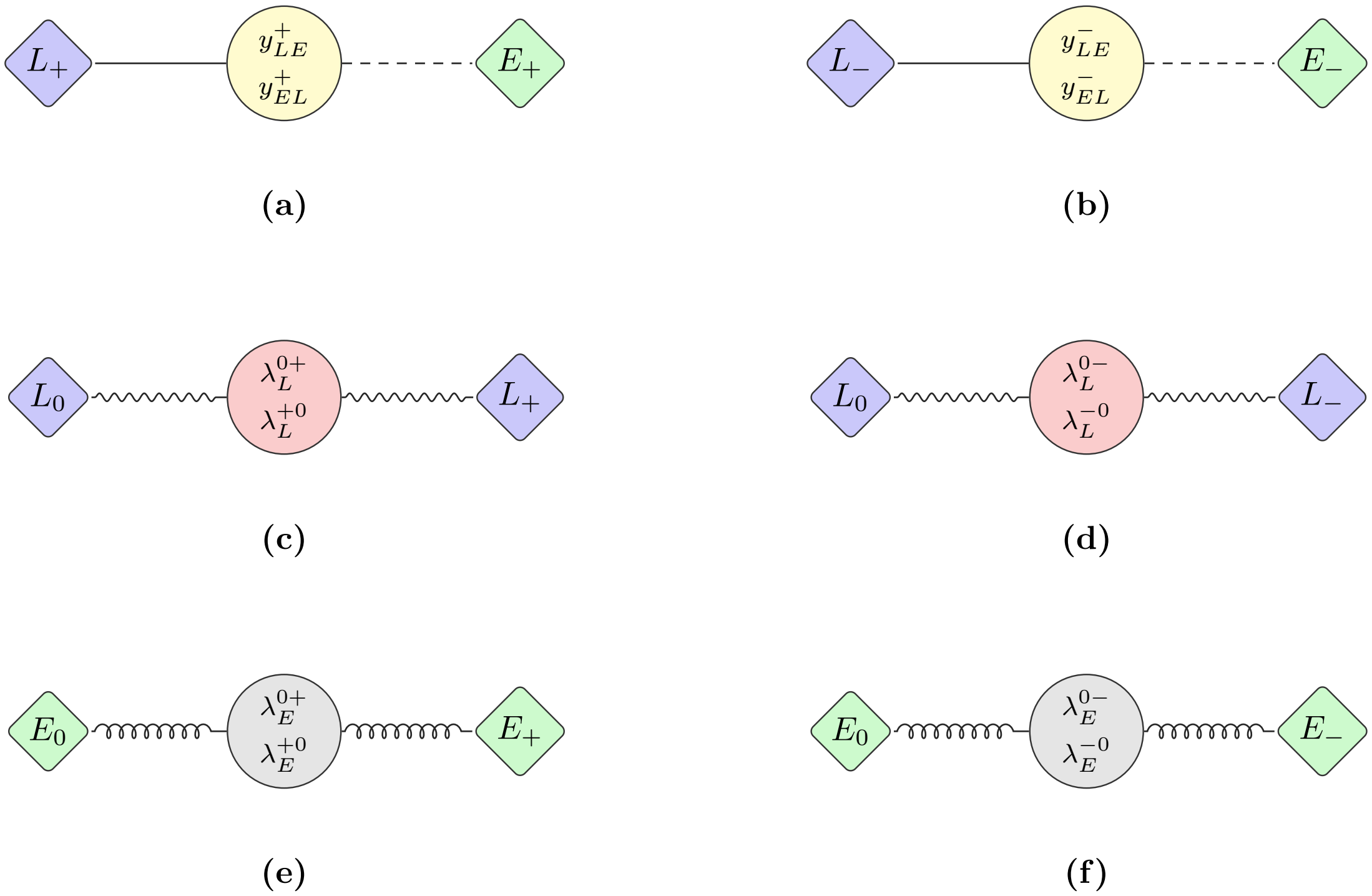
\begin{figure}[!ht]
\centering
\definecolor{doubletblue}{RGB}{202,200,250}
\definecolor{singletgreen}{RGB}{205,250,205}
\definecolor{higgsyellow}{RGB}{255,251,207}
\definecolor{darkred}{RGB}{250,204,204}
\definecolor{darkgray}{RGB}{229,229,229}
\tikzset{
 particle/.style={diamond,aspect=1,draw=black!80,line width=.45pt,
   rounded corners=2pt,minimum size=9mm,inner sep=1.3pt,font=\small},
 doublet/.style={particle,fill=doubletblue},
 singlet/.style={particle,fill=singletgreen},
 yukawa/.style={circle,draw=black!80,line width=.45pt,
   minimum size=12mm,inner sep=2pt,font=\scriptsize},
 hY/.style={yukawa,fill=higgsyellow},
 ddY/.style={yukawa,fill=darkred},
 ssY/.style={yukawa,fill=darkgray},
 eD/.style={draw=black!85,line width=.5pt},
 eS/.style={eD,dashed,dash pattern=on 3pt off 2.5pt},
 eDD/.style={eD,decorate,decoration={snake,amplitude=1.2pt,
   segment length=4.5pt,pre length=1pt,post length=1pt}},
 eSS/.style={eD,decorate,decoration={coil,aspect=.65,amplitude=2.1pt,
   segment length=3.8pt,pre length=1pt,post length=1pt}}
}
\def\Higgs#1#2#3#4{\node[hY] (#1) at (#2,#3)
 {$\begin{gathered}y_{LE}^{#4}\\y_{EL}^{#4}\end{gathered}$};}
\def\DarkL#1#2#3#4#5{\node[ddY] (#1) at (#2,#3)
 {$\begin{gathered}\lambda_L^{#4}\\\lambda_L^{#5}\end{gathered}$};}
\def\DarkE#1#2#3#4#5{\node[ssY] (#1) at (#2,#3)
 {$\begin{gathered}\lambda_E^{#4}\\\lambda_E^{#5}\end{gathered}$};}
\begin{subfigure}[t]{0.485\textwidth}
\centering
\begin{tikzpicture}
\path[use as bounding box] (-3.6,-1.1) rectangle (3.6,1.2);
\node[doublet] (L) at (-2.5,0) {$L_{+}$};
\node[singlet] (E) at (2.5,0) {$E_{+}$};
\Higgs{Y}{0}{0}{+}
\draw[eD] (L) -- (Y);
\draw[eS] (Y) -- (E);
\end{tikzpicture}
\caption{}\label{fig:grammar-b-two-particle-a}
\end{subfigure}
\hfill
\begin{subfigure}[t]{0.485\textwidth}
\centering
\begin{tikzpicture}
\path[use as bounding box] (-3.6,-1.1) rectangle (3.6,1.2);
\node[doublet] (L) at (-2.5,0) {$L_{-}$};
\node[singlet] (E) at (2.5,0) {$E_{-}$};
\Higgs{Y}{0}{0}{-}
\draw[eD] (L) -- (Y);
\draw[eS] (Y) -- (E);
\end{tikzpicture}
\caption{}\label{fig:grammar-b-two-particle-b}
\end{subfigure}
\par\vspace{5mm}
\begin{subfigure}[t]{0.485\textwidth}
\centering
\begin{tikzpicture}
\path[use as bounding box] (-3.6,-1.1) rectangle (3.6,1.2);
\node[doublet] (L0) at (-2.5,0) {$L_0$};
\node[doublet] (Lp) at (2.5,0) {$L_{+}$};
\DarkL{Y}{0}{0}{0+}{+0}
\draw[eDD] (L0) -- (Y);
\draw[eDD] (Y) -- (Lp);
\end{tikzpicture}
\caption{}\label{fig:grammar-b-two-particle-c}
\end{subfigure}
\hfill
\begin{subfigure}[t]{0.485\textwidth}
\centering
\begin{tikzpicture}
\path[use as bounding box] (-3.6,-1.1) rectangle (3.6,1.2);
\node[doublet] (L0) at (-2.5,0) {$L_0$};
\node[doublet] (Lm) at (2.5,0) {$L_{-}$};
\DarkL{Y}{0}{0}{0-}{-0}
\draw[eDD] (L0) -- (Y);
\draw[eDD] (Y) -- (Lm);
\end{tikzpicture}
\caption{}\label{fig:grammar-b-two-particle-d}
\end{subfigure}
\par\vspace{5mm}
\begin{subfigure}[t]{0.485\textwidth}
\centering
\begin{tikzpicture}
\path[use as bounding box] (-3.6,-1.1) rectangle (3.6,1.2);
\node[singlet] (E0) at (-2.5,0) {$E_0$};
\node[singlet] (Ep) at (2.5,0) {$E_{+}$};
\DarkE{Y}{0}{0}{0+}{+0}
\draw[eSS] (E0) -- (Y);
\draw[eSS] (Y) -- (Ep);
\end{tikzpicture}
\caption{}\label{fig:grammar-b-two-particle-e}
\end{subfigure}
\hfill
\begin{subfigure}[t]{0.485\textwidth}
\centering
\begin{tikzpicture}
\path[use as bounding box] (-3.6,-1.1) rectangle (3.6,1.2);
\node[singlet] (E0) at (-2.5,0) {$E_0$};
\node[singlet] (Em) at (2.5,0) {$E_{-}$};
\DarkE{Y}{0}{0}{0-}{-0}
\draw[eSS] (E0) -- (Y);
\draw[eSS] (Y) -- (Em);
\end{tikzpicture}
\caption{}\label{fig:grammar-b-two-particle-f}
\end{subfigure}
\caption{\label{fig:previous_study_model}The distinct models found in the previous study \cite{Wojcik:2024lfy,Wojcik:2024azu}. All are connected and contain two new BSM particles (the combination of $L_0$ and $E_0$ was not allowed due to precision electroweak constraints).}
\end{figure}

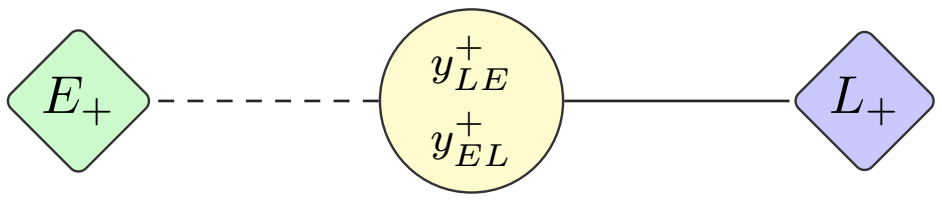
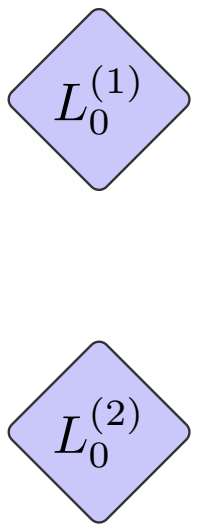
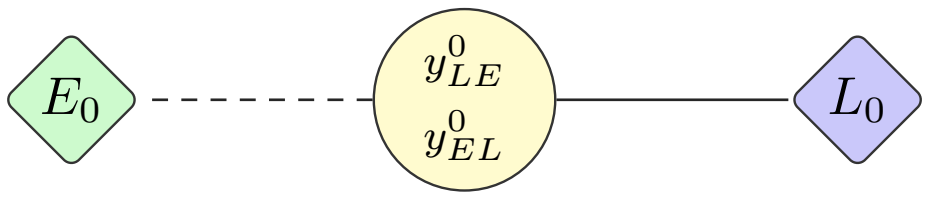
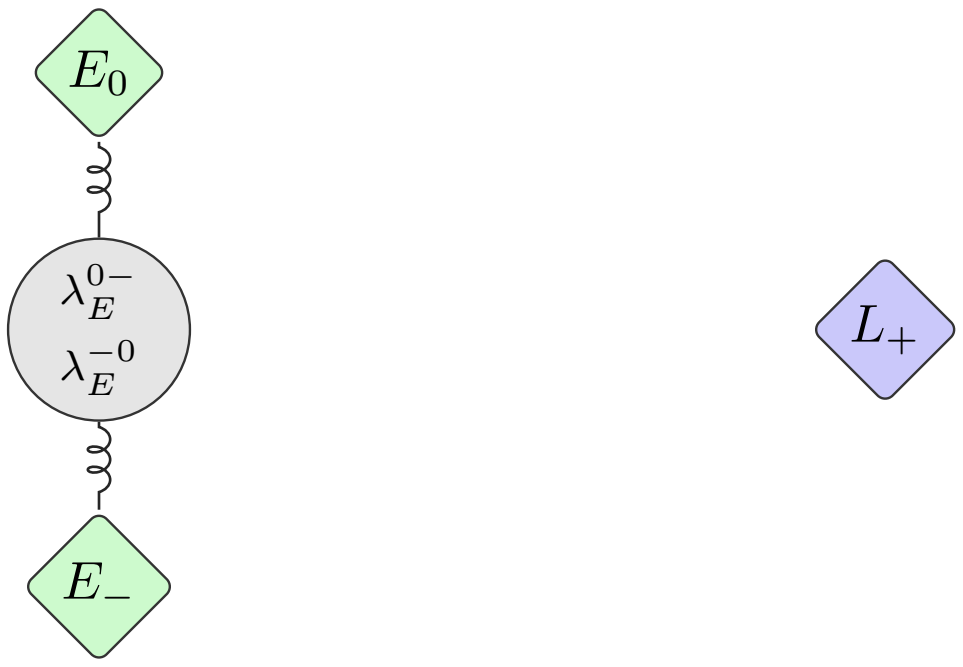
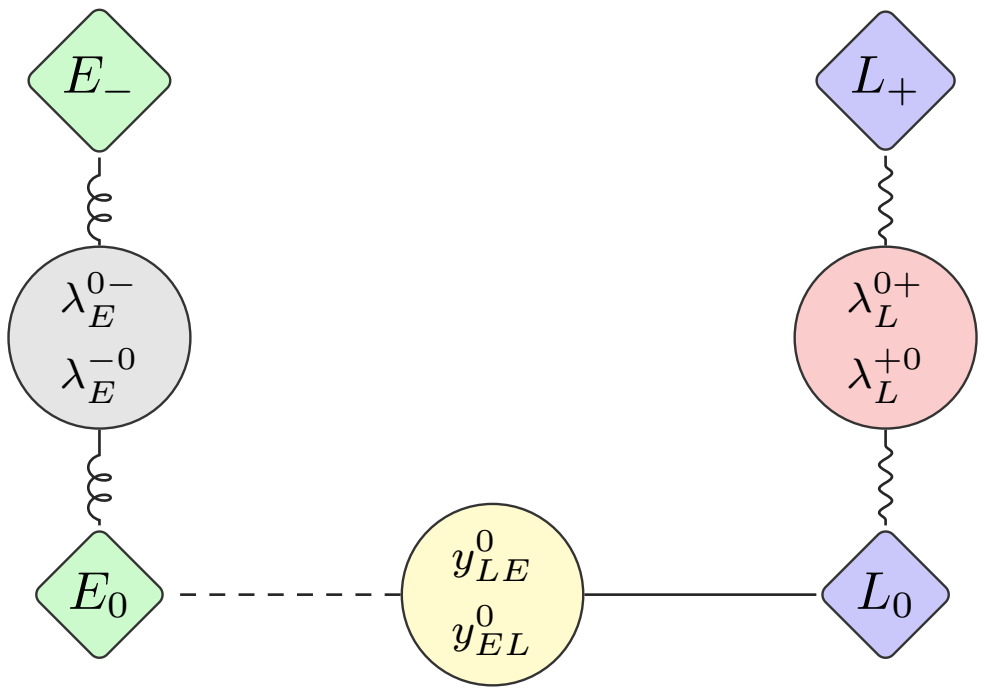
\begin{figure}[p]
\definecolor{doubletblue}{RGB}{202,200,250}
\definecolor{singletgreen}{RGB}{205,250,205}
\definecolor{higgsyellow}{RGB}{255,251,207}
\definecolor{darkred}{RGB}{250,204,204}
\definecolor{darkgray}{RGB}{229,229,229}
\tikzset{
 particle/.style={diamond,aspect=1,draw=black!80,line width=.45pt,
   rounded corners=2pt,minimum size=9mm,inner sep=1.3pt,font=\small},
 doublet/.style={particle,fill=doubletblue},
 singlet/.style={particle,fill=singletgreen},
 yukawa/.style={circle,draw=black!80,line width=.45pt,
   minimum size=12mm,inner sep=2pt,font=\scriptsize},
 hY/.style={yukawa,fill=higgsyellow},
 ddY/.style={yukawa,fill=darkred},
 ssY/.style={yukawa,fill=darkgray},
 eD/.style={draw=black!85,line width=.5pt},
 eS/.style={eD,dashed,dash pattern=on 3pt off 2.5pt},
 eDD/.style={eD,decorate,decoration={snake,amplitude=1.2pt,
   segment length=4.5pt,pre length=1pt,post length=1pt}},
 eSS/.style={eD,decorate,decoration={coil,aspect=.65,amplitude=2.1pt,
   segment length=3.8pt,pre length=1pt,post length=1pt}}
}
\def\Higgs#1#2#3#4{\node[hY] (#1) at (#2,#3)
 {$\begin{gathered}y_{LE}^{#4}\\y_{EL}^{#4}\end{gathered}$};}
\def\DarkL#1#2#3#4#5{\node[ddY] (#1) at (#2,#3)
 {$\begin{gathered}\lambda_L^{#4}\\\lambda_L^{#5}\end{gathered}$};}
\def\DarkE#1#2#3#4#5{\node[ssY] (#1) at (#2,#3)
 {$\begin{gathered}\lambda_E^{#4}\\\lambda_E^{#5}\end{gathered}$};}
\centering
\begin{adjustbox}{max totalsize={\textwidth}{0.85\textheight},center}
\begin{minipage}{\textwidth}
\centering
\begin{subfigure}[t]{0.485\textwidth}
\centering
\begin{tikzpicture}
\path[use as bounding box] (-4.3,-2.5) rectangle (4.3,2.5);
\node[doublet] (D0) at (2.6,1.35) {$L_{+}$};
\node[doublet] (D1) at (2.6,-0.8) {$L_{-}$};
\node[singlet] (S0) at (-2.6,-0.8) {$E_{-}$};
\Higgs{Y0}{0}{-0.8}{-}
\draw[eD] (D1) -- (Y0);
\draw[eS] (Y0) -- (S0);
\end{tikzpicture}
\caption{PM: disconnected.}
\label{fig:grammar-b-pm-disconnected}
\end{subfigure}
\hfill
\begin{subfigure}[t]{0.485\textwidth}
\centering
\begin{tikzpicture}
\path[use as bounding box] (-4.3,-2.5) rectangle (4.3,2.5);
\node[doublet] (D0) at (2.6,0) {$L_{+}$};
\node[singlet] (S0) at (-2.6,0) {$E_{+}$};
\Higgs{Y0}{0}{0}{+}
\draw[eD] (D0) -- (Y0);
\draw[eS] (Y0) -- (S0);
\end{tikzpicture}
\caption{PM: connected.}
\label{fig:grammar-b-pm-connected}
\end{subfigure}
\par\vspace{3mm}
\begin{subfigure}[t]{0.485\textwidth}
\centering
\begin{tikzpicture}
\path[use as bounding box] (-4.3,-2.5) rectangle (4.3,2.5);
\node[doublet] (D0) at (0,1.1) {$L_0^{(1)}$};
\node[doublet] (D1) at (0,-1.1) {$L_0^{(2)}$};
\end{tikzpicture}
\caption{VLLs: disconnected.}
\label{fig:grammar-b-vll-disconnected}
\end{subfigure}
\hfill
\begin{subfigure}[t]{0.485\textwidth}
\centering
\begin{tikzpicture}
\path[use as bounding box] (-4.3,-2.5) rectangle (4.3,2.5);
\node[doublet] (D0) at (2.6,0) {$L_0$};
\node[singlet] (S0) at (-2.6,0) {$E_0$};
\Higgs{Y0}{0}{0}{0}
\draw[eD] (D0) -- (Y0);
\draw[eS] (Y0) -- (S0);
\end{tikzpicture}
\caption{VLLs: connected.}
\label{fig:grammar-b-vll-connected}
\end{subfigure}
\par\vspace{3mm}
\begin{subfigure}[t]{0.485\textwidth}
\centering
\begin{tikzpicture}
\path[use as bounding box] (-4.3,-2.5) rectangle (4.3,2.5);
\node[doublet] (D0) at (2.6,0) {$L_{+}$};
\node[singlet] (S0) at (-2.6,1.7) {$E_0$};
\node[singlet] (S1) at (-2.6,-1.7) {$E_{-}$};
\DarkE{Y0}{-2.6}{0}{0-}{-0}
\draw[eSS] (S0) -- (Y0);
\draw[eSS] (Y0) -- (S1);
\end{tikzpicture}
\caption{Both: disconnected.}
\label{fig:grammar-b-both-disconnected}
\end{subfigure}
\hfill
\begin{subfigure}[t]{0.485\textwidth}
\centering
\begin{tikzpicture}
\path[use as bounding box] (-4.3,-2.5) rectangle (4.3,2.5);
\node[doublet] (D0) at (2.6,1.7) {$L_{+}$};
\node[doublet] (D1) at (2.6,-1.7) {$L_0$};
\node[singlet] (S0) at (-2.6,1.7) {$E_{-}$};
\node[singlet] (S1) at (-2.6,-1.7) {$E_0$};
\Higgs{Y0}{0}{-1.7}{0}
\DarkL{Y1}{2.6}{0}{0+}{+0}
\DarkE{Y2}{-2.6}{0}{0-}{-0}
\draw[eD] (D1) -- (Y0);
\draw[eS] (Y0) -- (S1);
\draw[eDD] (D1) -- (Y1);
\draw[eDD] (Y1) -- (D0);
\draw[eSS] (S1) -- (Y2);
\draw[eSS] (Y2) -- (S0);
\end{tikzpicture}
\caption{Both: connected.}
\label{fig:grammar-b-both-connected}
\end{subfigure}
\end{minipage}
\end{adjustbox}
\caption{Representative examples of disconnected (left column) and connected (right column) models selected from the ten Grammar~B runs used in the tables, with reward $24$, $k=0.1$, entropy coefficient $\beta=0.01$, and $5$ training epochs. The rows show PM-only, VLL-only, and mixed (Both) models, and doublet and singlet particle nodes are distinguished. The SM-Higgs Yukawa nodes join doublets through $e_D$ edges and singlets through $e_S$ edges, and the dark-Higgs Yukawa nodes join two doublets through $e_{DD}$ edges or two singlets through $e_{SS}$ edges. The particle superscripts distinguish repeated representations.}
\label{fig:grammar-b-six-models}
\end{figure}

We now present the results. Before considering the effects of the various hyperparameters on the agent's performance, we first present the results of a specific scan with the following configuration: Grammar B, Reward $R_\mathrm{IIIa}$, $5$ training epochs, complexity penalty $k=0.1$, entropy coefficient $\beta=0.01$, and terminal-score threshold $K_{\mathrm{cut}}=-0.5$. The performance of the RL agent is tabulated in Table~\ref{tab:terminal_states_B}, which shows the number of terminal states found in each of the ten independent trials for reference. The results indicate that, for this particular hyperparameter configuration (we will explore the effects of varying these parameters later in this section), the agent consistently finds terminal states across all three model classes, with the highest average found in the Portal Matter class. While the number of states found may seem small, we remind the reader that the parameter space is fairly complex and the terminal states found represents an achievement, especially since the agent does not have a muon $g-2$ anomaly to guide it toward models with a larger log-likelihood difference anymore. In Table \ref{tab:terminal_states_A_classified}, we classify the terminal states found in the same scan according to the model classification scheme described in section~\ref{sec:level5}, which demonstrates that the agent finds a diverse set of models across all three classes, with a significant number of single-particle and disconnected models, as well as a substantial number of connected models. In the previous study \cite{Wojcik:2024lfy,Wojcik:2024azu}, the only models that solved the muon $g-2$ anomaly were connected models with two new BSM particles: the grammar representation of the distinct chiral models found in \cite{Wojcik:2024lfy,Wojcik:2024azu} is shown in Fig.~\ref{fig:previous_study_model}. In the current study, however, the agent finds a much more diverse set of models, as shown in Table~\ref{tab:distinct_states}, where we summarize the number of distinct particle-content states found in each model class for the configuration under discussion. The agent finds a total of $166$ distinct particle-content states, with the majority being mixed models containing both portal matter and vectorlike leptons. Pooling over the entropy coefficients and training epochs will increase the number of distinct particle-content states found; thus, explicitly drawing the grammar of all the distinct models found is not feasible. Instead, we provide a representative sample of the grammar of some of the models found in each category in Fig.~\ref{fig:grammar-b-six-models}. The left column shows disconnected models, while the right column shows connected models; the top row shows portal-matter-only models, the middle row shows dark-neutral vectorlike-lepton only models, and the bottom row shows mixed models containing both portal matter and VLLs. The particle superscripts distinguish repeated representations, while numerical coupling subscripts label distinct coupling nodes. Because the single particle models contain only one particle, we leave these to the imagination of the reader. 

\begin{table}[htbp]
\caption{\label{tab:terminal_states_B}
Number of terminal states found using Grammar B with $5$ training epochs, complexity penalty $k=0.1$, and entropy coefficient $\beta=0.01$. PM and VLLs denote models containing only portal matter and only dark-neutral vectorlike leptons, respectively; Both denotes models containing both.}
\begin{ruledtabular}
\begin{tabular}{lccc}
\textrm{} &
\textrm{PM} &
\textrm{VLLs} &
\textrm{Both} \\
\colrule
Trial 1  & 40 & 17 & 36 \\
Trial 2  & 31 & 24 & 25 \\
Trial 3  & 48 & 17 & 19 \\
Trial 4  & 43 & 19 & 35 \\
Trial 5  & 32 & 22 & 27 \\
Trial 6  & 36 & 24 & 40 \\
Trial 7  & 43 & 11 & 43 \\
Trial 8  & 29 & 27 & 29 \\
Trial 9  & 40 & 13 & 35 \\
Trial 10 & 47 & 15 & 34 \\
\colrule
Mean & $39 \pm 7$ & $19 \pm 5$ & $32 \pm 7$ \\
\end{tabular}
\end{ruledtabular}
\end{table}

\begin{table}[htbp]
\caption{\label{tab:terminal_states_A_classified}
The number of terminal states found using Grammar B with $5$ training epochs, complexity penalty $k=0.1$, and entropy coefficient $\beta=0.01$, classified by model type (Portal Matter, VLLs, Both, as well as electroweak representations) and averaged over ten identical independent runs. }
\begin{ruledtabular}
\begin{tabular}{llccc}
\textrm{} &
\textrm{} &
\textrm{Single Particle} &
\textrm{Disconnected} &
\textrm{Connected}\\
\colrule
Portal matter & Singlets & 9 & 7 & 0\\
 & Doublets & 11 & 6 & 0\\
 & Singlets + doublets & 0 & 4 & 1\\
\noalign{\vskip 3pt}
VLLs & Singlets & 6 & 2 & 0\\
 & Doublets & 6 & 3 & 0\\
 & Singlets + doublets & 0 & 0 & 2\\
\noalign{\vskip 3pt}
Both & Singlets & 0 & 0 & 8\\
 & Doublets & 0 & 0 & 5\\
 & Singlets + doublets & 0 & 13 & 5\\
\colrule
Total & & 33 & 35 & 22\\
\end{tabular}
\end{ruledtabular}
\end{table}

\begin{table}[htbp]
    \centering
    \caption{Number of distinct particle-content states found in each model class for Grammar~B with a complexity penalty of $k=0.1$, an entropy coefficient of $0.01$, and $5$ training epochs. Here, the results are \emph{not} averaged over the ten independent runs, but rather represent the total number of distinct particle-content states found across all runs.}
    \label{tab:distinct_states}
    \begin{ruledtabular}
        \begin{tabular}{lc}
            Class & Distinct States \\
            \hline
            Portal Matter Only & 47 \\
            VLLs Only           & 12 \\
            Both (PM + VLLs)    & 107 \\
            \hline
            Total              & 166 \\
        \end{tabular}
    \end{ruledtabular}
\end{table}

The results above characterize the terminal states obtained for one reference configuration. We now examine how these results depend on the choices made in constructing and training the agent. Given that the scans have a lot of moving parts, to truly understand the effects of different variables, we must ensure that the remaining settings are either held fixed or pooled over a common set of configurations with consistent weighting. Keeping this in mind, we first compare the performance of the RL scans with different complexity penalties $k\in \{0.1, 0.5\}$, which should serve as a consistency check for the scans, for we already know what the result should be: increasing $k$ lowers the score of a fixed model and makes the terminal-state criterion more restrictive, so we generally expect fewer terminal states, as discussed in Section~\ref{sec:level2}. Table~\ref{tab:grammar_b_pooled_k_mean} shows the terminal-state counts for Grammar~B for two reward functions---$R_{\mathrm{I}}$ and $R_{\mathrm{IIIa}}$---summed over all epoch settings, entropy coefficients, and model classes, and averaged over ten identical independent trials (unless stated otherwise, moving forward reported counts are obtained by averaging over ten independent trials with identical hyperparameter settings). The results indicate that smaller values of $k$ lead to a larger number of terminal states found, while larger values of $k$ result in fewer terminal states, exactly as expected, though the decrease is not strictly monotonic. Of course, the diversity of models found at various $k$ values may differ. Increasing the complexity penalty does not necessarily favor the discovery of simpler models. For both reward functions, increasing $k$ from $0.1$ to $0.5$ results in a substantial increase in the relative abundance of connected models, accompanied by a suppression of disconnected configurations. In particular, the fraction of connected models increases from approximately $57\%$ to $88\%$ for $R_{\mathrm{I}}$, and from approximately $9\%$ to $52\%$ for $R_{\mathrm{IIIa}}$. Similarly, mixed models containing both portal matter and vectorlike leptons become more prevalent as $k$ increases, while the fraction of models containing only portal matter decreases. Such a behavior may be explained by the definition of the score function: the higher the complexity penalty, the more difficult it is for a model to achieve a positive score, and thus the agent is incentivized to find models that improve the fit quality while minimizing the number of new particles. Consequently, at larger \(k\), simply introducing additional particles is increasingly disfavored unless they provide sufficiently large phenomenological improvements. For the rest of the study, we will focus on the results for $k=0.1$ to understand the agent's behavior in a more permissive setting, which allows for a larger number of terminal states and thus more robust statistical comparisons between model classes and scan settings.

\begin{table}
\caption{\label{tab:grammar_b_pooled_k_mean}
The number of terminal states found for Grammar~B for reward functions $R_{\mathrm{I}}$ and $R_{\mathrm{IIIa}}$ for $K(s)>0.0$. For each reward function and complexity penalty $k$, counts are summed over all epoch settings, entropy coefficients, and model classes, then averaged over ten independent trials. The first table shows the counts grouped by model connectivity, while the second table shows the counts grouped by model class.}
\begin{ruledtabular}
\begin{tabular}{ccrrrcrrrr}
 &  & \multicolumn{3}{c}{By Connectivity} &  & \multicolumn{3}{c}{By $U(1)_D$ Representation} &  \\
\cline{3-5}\cline{7-9}
Reward & $k$ & Single-particle & Disconnected & Connected & & PM only & VLLs only & Both & Total \\
\colrule
\multirow{2}{*}{$R_{\mathrm{I}}$}
& 0.1 & 97 & 133 & 303 & & 17 & 196 & 320 & 533 \\
& 0.5 &  5 &   5 &  71 & &  4 &  10 &  66 &  81 \\
\hline
\multirow{2}{*}{$R_{\mathrm{IIIa}}$}
& 0.1 & 124 & 222 & 34 & & 5 & 251 & 124 & 380 \\
& 0.5 &   6 &   2 &  8 & & 1 &   6 &   8 &  16 \\
\end{tabular}
\end{ruledtabular}
\end{table}

The second hyperparameter of immediate interest is the score function cutoff, which determines both the threshold for a model to be considered a terminal state and the reward for improving the fit quality. Figure~\ref{fig:Score_function_B_Grammar_Histogram} shows the composition of the terminal states found for Grammar~B using reward function $R_\mathrm{IIIa}$, with complexity penalty $k=0.1$ and $15$ training epochs, for four score function cutoffs: $K(s)\in \{-0.5, -0.05, 0.0, 0.5\}$. As the score function cutoff increases, the composition of the models found changes, with the agent preferring to add both PMs and VLLs over models containing only PMs, and the fraction of connected models increasing. For concreteness, we focus on the results for $K(s)>0.0$ and $K(s)>-0.5$, which correspond to the Standard Model prediction and a more permissive threshold, respectively, hoping that the comparison between the two will provide deeper insight into the agent's behavior. 
\begin{figure}[htbp]
  \centering
  \includegraphics[width=0.9\textwidth]{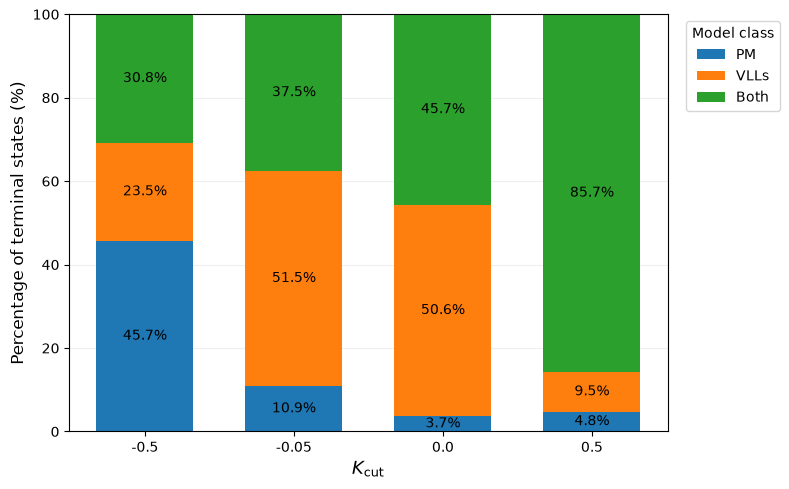}
  \caption{\label{fig:Score_function_B_Grammar_Histogram} The composition of terminal states found by the RL scan for Grammar~B for reward function $R_{\mathrm{IIIa}}$, with complexity penalty $k=0.1$ and $15$ training epochs. The histogram shows the percentage of the terminal states that were found for each score function cutoff $K(s)$, colored by model class.}
\end{figure}
\begin{table}
\caption{\label{tab:Score_function_term_states}
Number of terminal states found by the RL scan for Grammar~B for reward functions $R_{\mathrm{I}}$ and $R_{\mathrm{IIIa}}$, for $K(s)>-0.5$ and $K(s)>0.0$. For each reward function and complexity penalty $k$, counts are summed over all epoch settings, entropy coefficients, and model classes, then averaged over ten independent trials. Within each threshold, we classify states by connectivity and model class, respectively.}
\begin{ruledtabular}
\begin{tabular}{ccrrrcrrrr}
 &  & \multicolumn{3}{c}{By Connectivity} &  & \multicolumn{3}{c}{By $U(1)_D$ Representation} &  \\
\cline{3-5}\cline{7-9}
Reward & $K(s)$ & Single-particle & Disconnected & Connected & & PM only & VLLs only & Both & Total \\
\colrule
\multirow{2}{*}{$R_{\mathrm{I}}$}
& $>-0.5$ & 1108 & 1030 & 454 & & 1198 & 598 & 795 & 2591 \\
& $>0.0$  &   97 &  133 & 303 & &   17 & 196 & 320 &  533 \\
\hline
\multirow{2}{*}{$R_{\mathrm{IIIa}}$}
& $>-0.5$ & 987 & 913 & 440 & & 1052 & 551 & 737 & 2340 \\
& $>0.0$  & 124 & 222 &  34 & &    5 & 251 & 124 &  380 \\
\end{tabular}
\end{ruledtabular}
\end{table}

Table~\ref{tab:Score_function_term_states} shows the number of terminal states found for Grammar~B under the reward functions $R_{\mathrm{I}}$ and $R_{\mathrm{IIIa}}$, with complexity penalty $k=0.1$ our chosen cutoff scores. As a reminder, $K(s)=0.0$ corresponds to the Standard Model prediction, and $K(s)>0.0$ means that improvements in fit relative to the SM outweighs the particle-count penalty. The results indicate that the number of terminal states found decreases as the score function cutoff increases, as expected. For $K(s)>0.0$, the number of terminal states found is significantly smaller than for $K(s)>-0.5$, indicating that the agent is still able to find models even when the score function cutoff is quite restrictive, though these models are relatively rare. As the score function cutoff increases, not only does the number of terminal states decrease rapidly, but the composition of the types of models found also changes, and we plot the percentage of terminal states found for each score function cutoff in Figure~\ref{fig:Score_function_B_Grammar_Histogram}. For $R_{\mathrm{I}}$, the majority of terminal states found are disconnected for the lower cutoff, while for $K(s)>0.0$, the majority of terminal states found are connected. Similarly, for $K(s)>-0.5$, the majority of terminal states found contain both PMs and VLLs, while for $K(s)>0.0$, the majority of terminal states found contain only VLLs. For $R_{\mathrm{IIIa}}$, the story is somewhat different: for $K(s)>-0.5$, the majority of terminal states found are disconnected, but they remain disconnected for $K(s)>0.0$, and as the cutoff score is increased, the agent prefers to find models containing only VLLs, with the fraction of terminal states containing only PMs decreasing significantly. Thus, the reward function has a significant effect on the types of models found for various score function cutoffs. The complexity of the models found depends on the combination of the score function cutoff, the reward function, and the complexity penalty; for instance, in our analysis, the most complex models are found for $R_{\mathrm{I}}$ with $K(s)>0.0$ and $k=0.5$. 

\begin{figure}[htbp]
  \centering
  \includegraphics[width=0.9\textwidth]{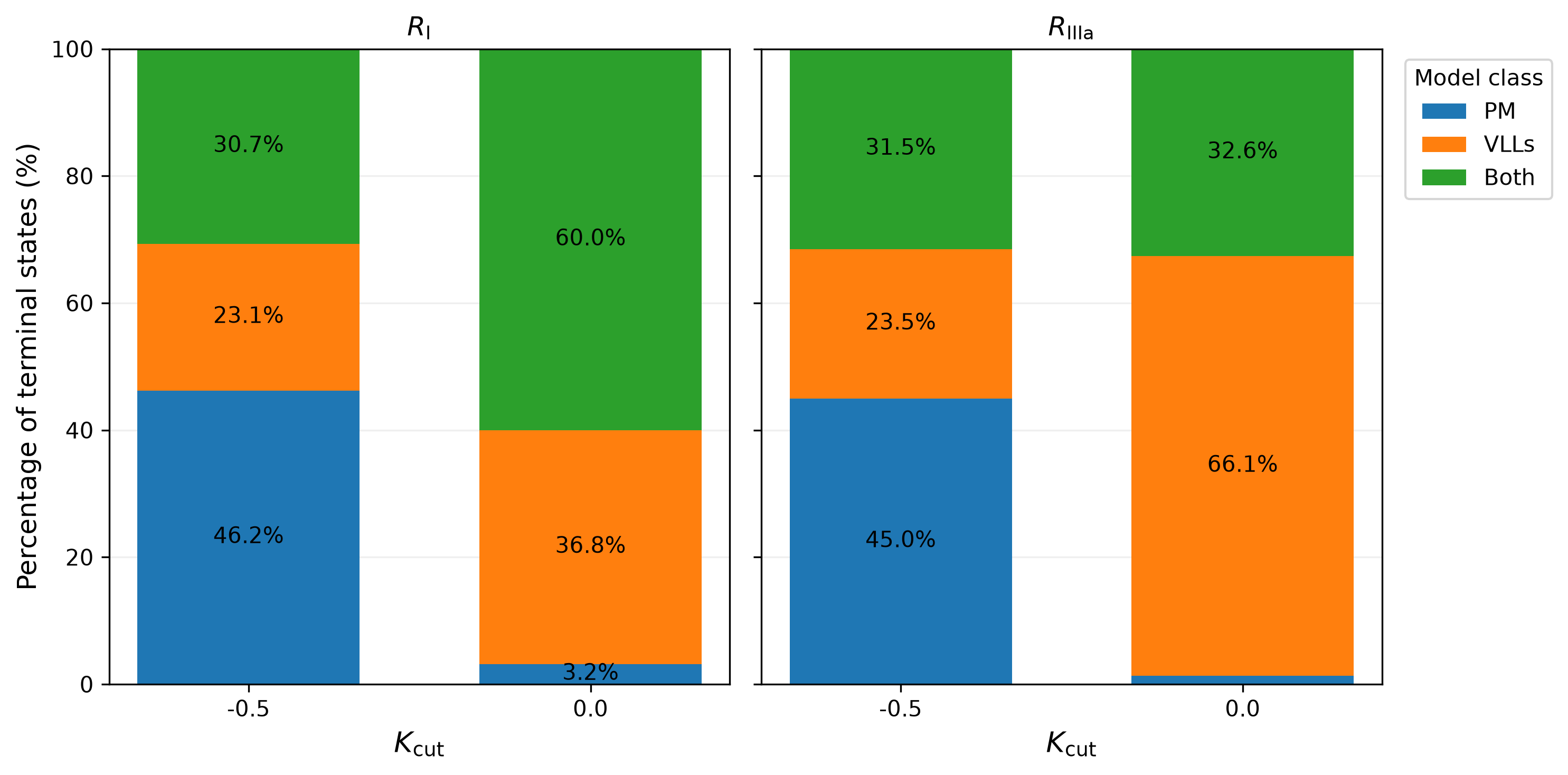}
  \includegraphics[width=0.9\textwidth]{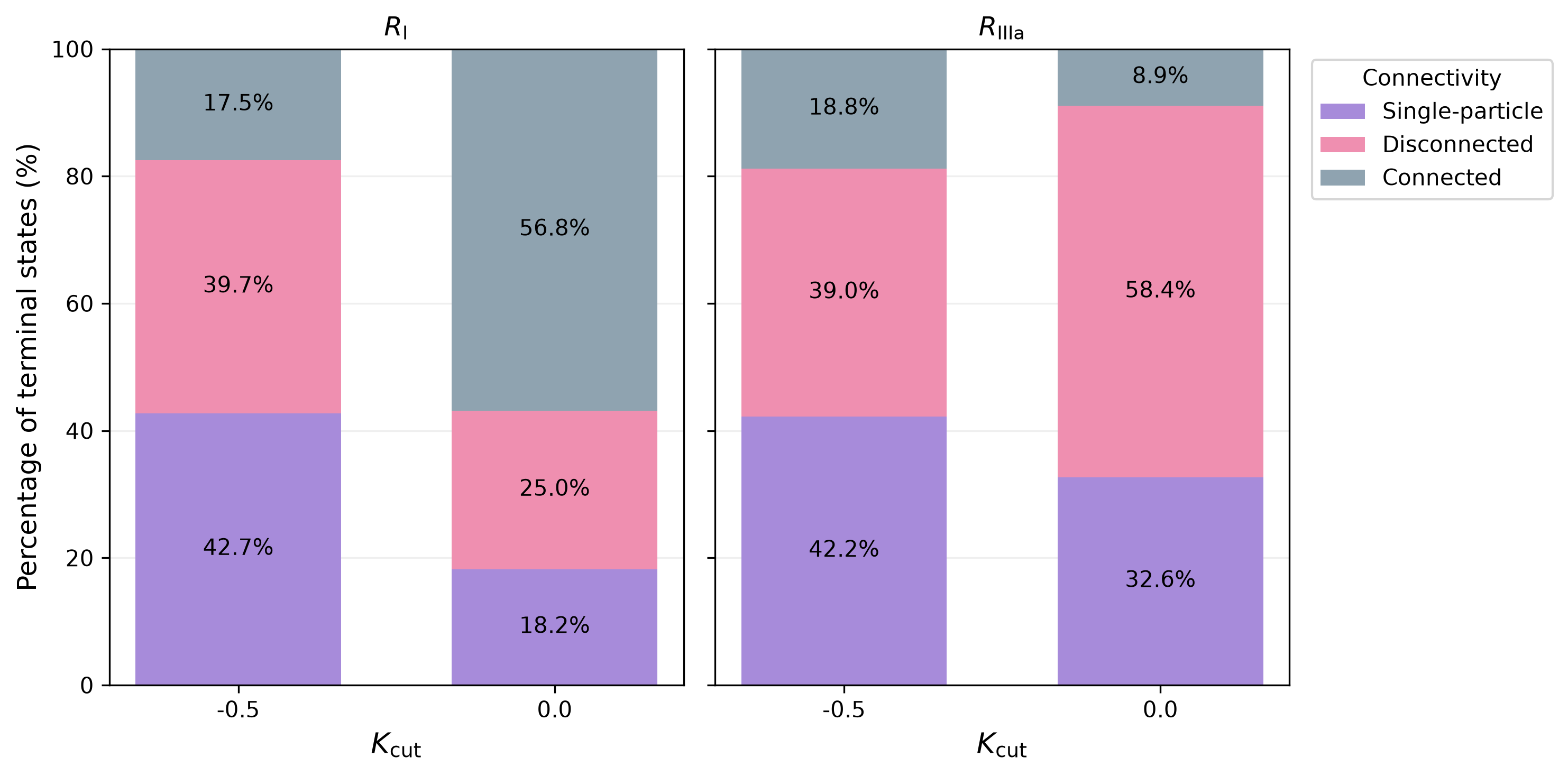}
  \caption{\label{fig:Score_function_B_Grammar_Histogram} The composition of terminal states found by the RL scan for Grammar~B for reward function $R_{\mathrm{IIIa}}$, with complexity penalty $k=0.1$. The histogram shows the percentage of terminal states found for each score function cutoff $K(s)$, colored by model class or connectivity.}
\end{figure}

\begin{figure}[htbp]
  \centering
  \includegraphics[width=1.0\textwidth]{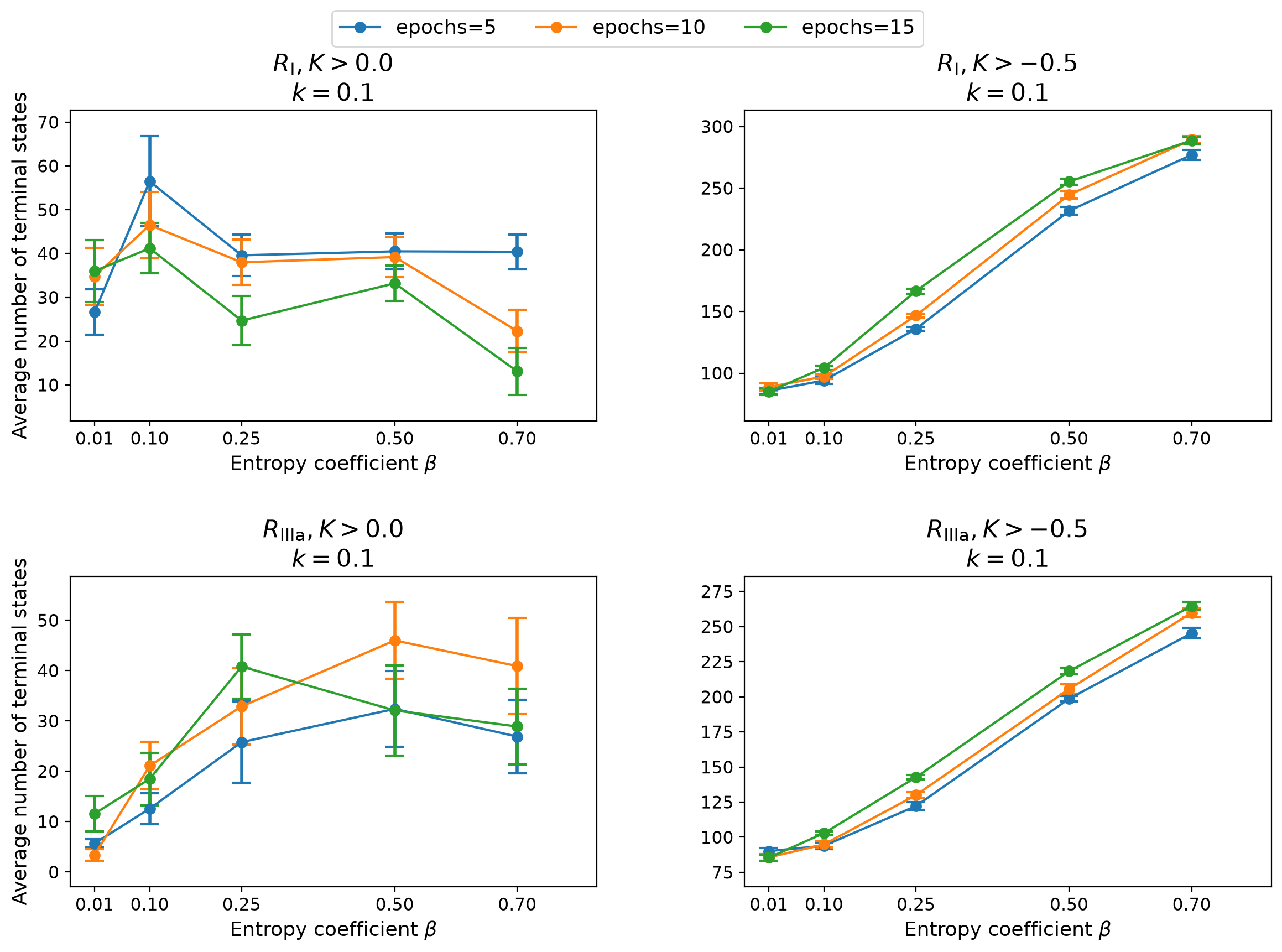}
  \caption{\label{fig:comparison_two_rewards_B} Comparison of average number of terminal states found for the two reward functions plotted against the entropy coefficients using $K(s)> -0.5$ and $K(s)> 0.0$ for Grammar~B.}
\end{figure}

The last two parameters of interest are the epoch settings and the entropy coefficients. As mentioned before, increasing the epochs may result in better learned rewards, followed by a plateau. Fig.~\ref{fig:comparison_two_rewards_B} shows the average number of terminal states found for $R_{\mathrm{I}}$ and $R_{\mathrm{IIIa}}$ and the two score function cutoffs, where each data point represents the average number of terminal states found for the respective $(\text{epoch}, \beta)$. As the plots show, the training epochs do not appear to have any strong effect on the agent's performance; across the epoch settings considered, the broad classification pattern remains similar, although the counts within individual categories vary. The results do not establish a consistent benefit from increasing the number of optimization epochs. Quantifying the significance of these differences requires accounting for variability across the independent trials.

\begin{figure}[htbp]
  \centering
  \includegraphics[width=1.0\textwidth]{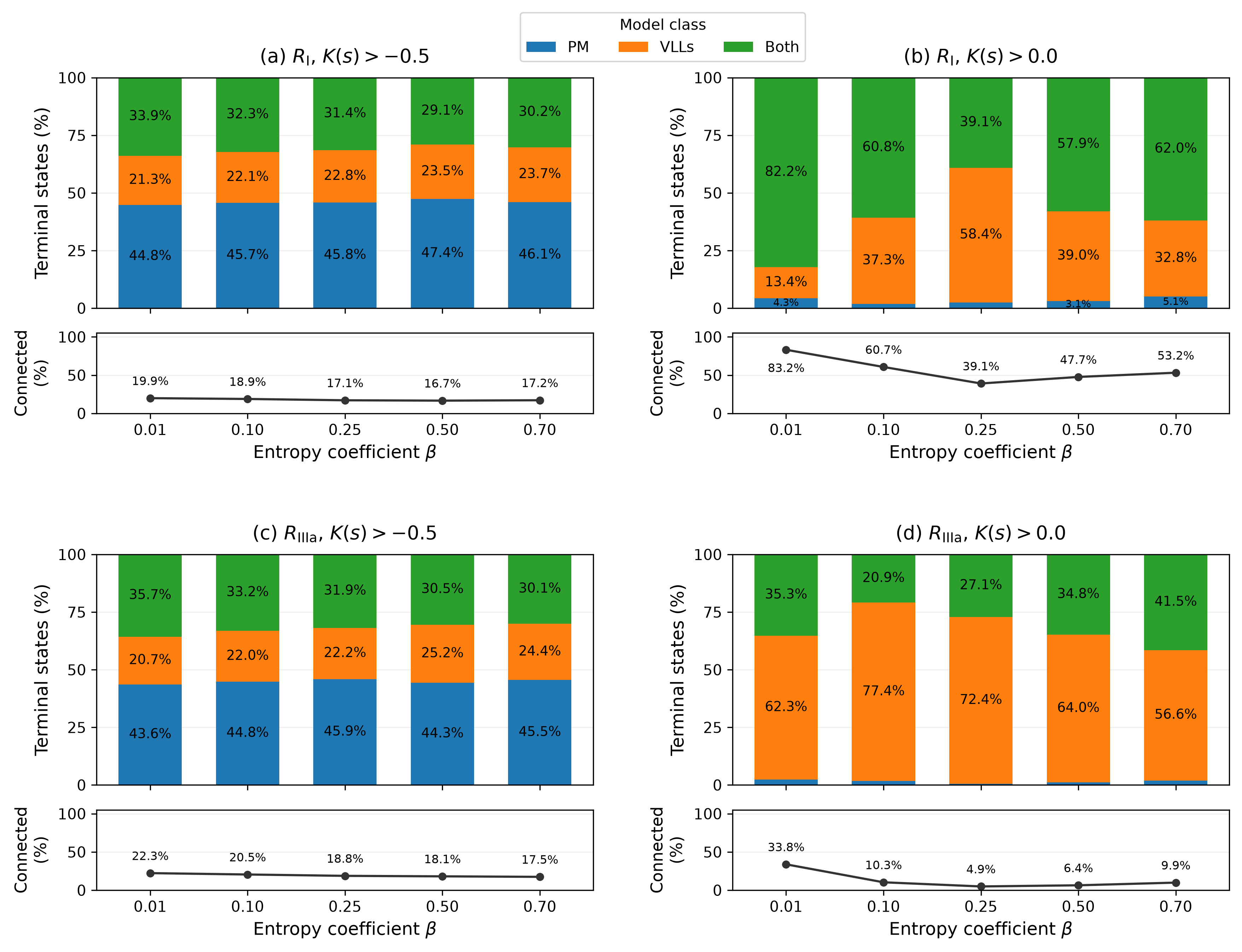}
  \caption{\label{fig:grammar_b_entropy_percent} Comparison of average number of terminal states found for the two reward functions plotted against the entropy coefficients using $K(s)> -0.5$ and $K(s)> 0.0$ for Grammar~B.}
\end{figure}

With respect to $\beta$, na\"ively, we expect that for a low entropy coefficient, the RL agent has a strong incentive to exploit its current knowledge of the environment and output probability distributions that have already yielded a high reward, producing a large number of terminal states as long as it has already found at least one terminal state; conversely, for high entropy scans, the agent is incentivized to explore different probability distributions even if it has already found a terminal state, which may lead to a smaller number of terminal states found but may result in a greater diversity of terminal states. A more detailed breakdown of the data plotted in fig.~\ref{fig:comparison_two_rewards_B} is tabulated in Appendix~\ref{Appendix}. Interestingly, as both the figure and the tables in the appendix show, the number of terminal states found increases with increasing $\beta$ for $K(s)>-0.5$ for both reward functions consistently, which is an unexpected behavior. For $K(s)>0.0$, however, the agent's behavior for the reward functions diverges: for $R_{\mathrm{I}}$, the number of terminal states found peaks around $\beta=0.10$ and then decreases, while for $R_{\mathrm{IIIa}}$, the number of terminal states found increases with increasing $\beta$, peaking around $\beta=0.5$ and then plateauing. One plausible explanation for this divergent behavior at different score function cutoffs is that for lower cutoffs the agent has a large set of models that satisfy the constraints, spanning a large range of the parameter space, and thus when the agent is incentivized to explore, it is able to find a larger number of terminal states; the opposite is true for the more restrictive score function cutoff, where the agent has a smaller set of models that satisfy the constraints, and thus when the agent is incentivized to explore, it is less likely to find new terminal states. Fig.~\ref{fig:grammar_b_entropy_percent} shows the percentage of terminal states found for each entropy coefficient, along with the corresponding percentage of connected models found for each entropy coefficient. Similar to the immediately previous result, the diversity of models found, both in terms of their classification according to the dark charge and connectivity, does not appear to be strongly correlated with the entropy coefficient for $K(s)>-0.5$, while for $K(s)>0.0$, a much lower fraction of connected models is found for higher entropy coefficients, with the largest fraction of connected models found for $\beta=0.01$ for both reward functions. The important point is that the hyperparameter settings, including the score function cutoff, reward function, and entropy coefficient, have a significant effect on the number and diversity of terminal states found by the agent, and the results indicate that the agent's behavior is not always intuitive. For the remainder of this paper, we choose the following hyperparameter settings: $k=0.1, K(s)>-0.5, 0.0, \text{epoch} = 5$ and pool over all the entropy coefficients, which allows for a more permissive search of the parameter space.

\begin{figure}
\centering
\begin{adjustbox}{max totalsize={\textwidth}{0.85\textheight},center}
\begin{minipage}{\textwidth}
\centering
\begin{subfigure}[t]{0.485\textwidth}
\centering
\begin{tikzpicture}
\path[use as bounding box] (-4.3,-3.2) rectangle (4.3,3.2);
\node[particle] (D0) at (2.6,1.9) {$L_{-}^{(1)}$};
\node[particle] (D1) at (2.6,0) {$L_{-}^{(2)}$};
\node[particle] (D2) at (2.6,-1.9) {$L_{+}$};
\node[particle] (S0) at (-2.6,-1.9) {$E_{+}$};
\node[particle] (S1) at (-2.6,0.95) {$E_{-}$};
\node[yukawa] (Y0) at (0,1.9) {$y_{LE,1}^{-},\,y_{EL,1}^{-}$};
\draw[e1] (D0) -- (Y0);
\draw[e2] (Y0) -- (S1);
\node[yukawa] (Y1) at (0,0) {$y_{LE,2}^{-},\,y_{EL,2}^{-}$};
\draw[e1] (D1) -- (Y1);
\draw[e2] (Y1) -- (S1);
\node[yukawa] (Y2) at (0,-1.9) {$y_{LE,3}^{+},\,y_{EL,3}^{+}$};
\draw[e1] (D2) -- (Y2);
\draw[e2] (Y2) -- (S0);
\end{tikzpicture}
\caption{PM: disconnected.}
\label{fig:grammar-a-pm-disconnected}
\end{subfigure}
\hfill
\begin{subfigure}[t]{0.485\textwidth}
\centering
\begin{tikzpicture}
\path[use as bounding box] (-4.3,-3.2) rectangle (4.3,3.2);
\node[particle] (D0) at (2.6,0) {$L_{+}$};
\node[particle] (S0) at (-2.6,0) {$E_{+}$};
\node[yukawa] (Y0) at (0,0) {$y_{LE}^{+},\,y_{EL}^{+}$};
\draw[e1] (D0) -- (Y0);
\draw[e2] (Y0) -- (S0);
\end{tikzpicture}
\caption{PM: connected. A doublet--singlet pair.}
\label{fig:grammar-a-pm-connected}
\end{subfigure}
\par\vspace{5mm}
\begin{subfigure}[t]{0.485\textwidth}
\centering
\begin{tikzpicture}
\path[use as bounding box] (-4.3,-3.2) rectangle (4.3,3.2);
\node[particle] (D0) at (-0.1,1.3) {$L_{0}^{(1)}$};
\node[particle] (D1) at (-0.1,-1.3) {$L_{0}^{(2)}$};
\end{tikzpicture}
\caption{VLLs: disconnected.}
\label{fig:grammar-a-vll-disconnected}
\end{subfigure}
\hfill
\begin{subfigure}[t]{0.485\textwidth}
\centering
\begin{tikzpicture}[crossing gap/.style={preaction={draw=white,solid,line width=3pt}}]
\path[use as bounding box] (-4.3,-3.2) rectangle (4.3,3.2);
\node[particle] (S0) at (-3.3, 2.1) {$E_{0}^{(1)}$};
\node[particle] (S1) at (-3.3,-2.1) {$E_{0}^{(2)}$};
\node[particle] (D0) at ( 3.3, 2.1) {$L_{0}^{(1)}$};
\node[particle] (D1) at ( 3.3,-2.1) {$L_{0}^{(2)}$};
\node[yukawa] (Y0) at (0,2.1){$y_{LE,1}^{0},\,y_{EL,1}^{0}$};
\node[yukawa] (Y3) at (0,-2.1){$y_{LE,4}^{0},\,y_{EL,4}^{0}$};
\node[yukawa] (Y1) at (-1.65,1.05){$y_{LE,2}^{0},\,y_{EL,2}^{0}$};
\node[yukawa] (Y2) at (-1.65,-1.05){$y_{LE,3}^{0},\,y_{EL,3}^{0}$};
\draw[e2] (S0) -- (Y0);
\draw[e1] (Y0) -- (D0);
\draw[e2] (S1) -- (Y3);
\draw[e1] (Y3) -- (D1);
\draw[e2] (S0) -- (Y1);
\draw[e1] (Y1) -- (D1);
\draw[e2] (S1) -- (Y2);
\draw[e1,crossing gap] (Y2) -- (D0);
\end{tikzpicture}\caption{VLLs: connected.}
\label{fig:grammar-a-vll-connected}
\end{subfigure}
\par\vspace{5mm}
\begin{subfigure}[t]{0.485\textwidth}
\centering
\begin{tikzpicture}
\path[use as bounding box] (-4.3,-3.2) rectangle (4.3,3.2);
\node[particle] (D0) at (2.2,0) {$L_{-}$};
\node[particle] (S0) at (-2.2,0) {$E_{0}$};
\node[particle] (S1) at (-2.2,2.2) {$E_{+}^{(1)}$};
\node[particle] (S2) at (-2.2,-2.2) {$E_{+}^{(2)}$};
\node[yukawa] (Y0) at (-3.3,1.1) {$\lambda_{E,1}^{0+},\,\lambda_{E,1}^{+0}$};
\draw[e1] (S0) -- (Y0);
\draw[e2] (Y0) -- (S1);
\node[yukawa] (Y1) at (-3.3,-1.1) {$\lambda_{E,2}^{0+},\,\lambda_{E,2}^{+0}$};
\draw[e1] (S0) -- (Y1);
\draw[e2] (Y1) -- (S2);
\end{tikzpicture}
\caption{Both: disconnected.}
\label{fig:grammar-a-both-disconnected}
\end{subfigure}
\hfill
\begin{subfigure}[t]{0.485\textwidth}
\centering
\begin{tikzpicture}
\path[use as bounding box] (-4.3,-3.2) rectangle (4.3,3.2);
\node[particle] (D0) at (2.2,2.2) {$L_{+}^{(1)}$};
\node[particle] (D1) at (2.2,-2.2) {$L_{+}^{(2)}$};
\node[particle] (D2) at (2.2,0) {$L_{0}$};
\node[particle] (S0) at (-2.2,0) {$E_{0}$};
\node[particle] (S1) at (-2.2,-2.2) {$E_{-}$};
\node[yukawa] (Y0) at (0,0) {$y_{LE,1}^{0},\,y_{EL,1}^{0}$};
\draw[e1] (D2) -- (Y0);
\draw[e2] (Y0) -- (S0);
\node[yukawa] (Y1) at (3.3,1.1) {$\lambda_{L,2}^{0+},\,\lambda_{L,2}^{+0}$};
\draw[e1] (D2) -- (Y1);
\draw[e2] (Y1) -- (D0);
\node[yukawa] (Y2) at (3.3,-1.1) {$\lambda_{L,3}^{0+},\,\lambda_{L,3}^{+0}$};
\draw[e1] (D2) -- (Y2);
\draw[e2] (Y2) -- (D1);
\node[yukawa] (Y3) at (-3.3,-1.1) {$\lambda_{E,4}^{0-},\,\lambda_{E,4}^{-0}$};
\draw[e1] (S0) -- (Y3);
\draw[e2] (Y3) -- (S1);
\end{tikzpicture}
\caption{Both: connected.}
\label{fig:grammar-a-both-connected}
\end{subfigure}
\end{minipage}
\end{adjustbox}
\caption{Representative disconnected (left column) and connected (right column) models for Grammar~A for $k=0.1$, entropy coefficient $\beta=0.01$, and $5$ training epochs. The rows show PM-only, VLL-only, and mixed (Both) models. Particle superscripts distinguish repeated representations and numerical coupling subscripts label distinct coupling nodes. Edge crossings without a circle are not coupling nodes. }
\label{fig:grammar-a-six-models}
\end{figure}
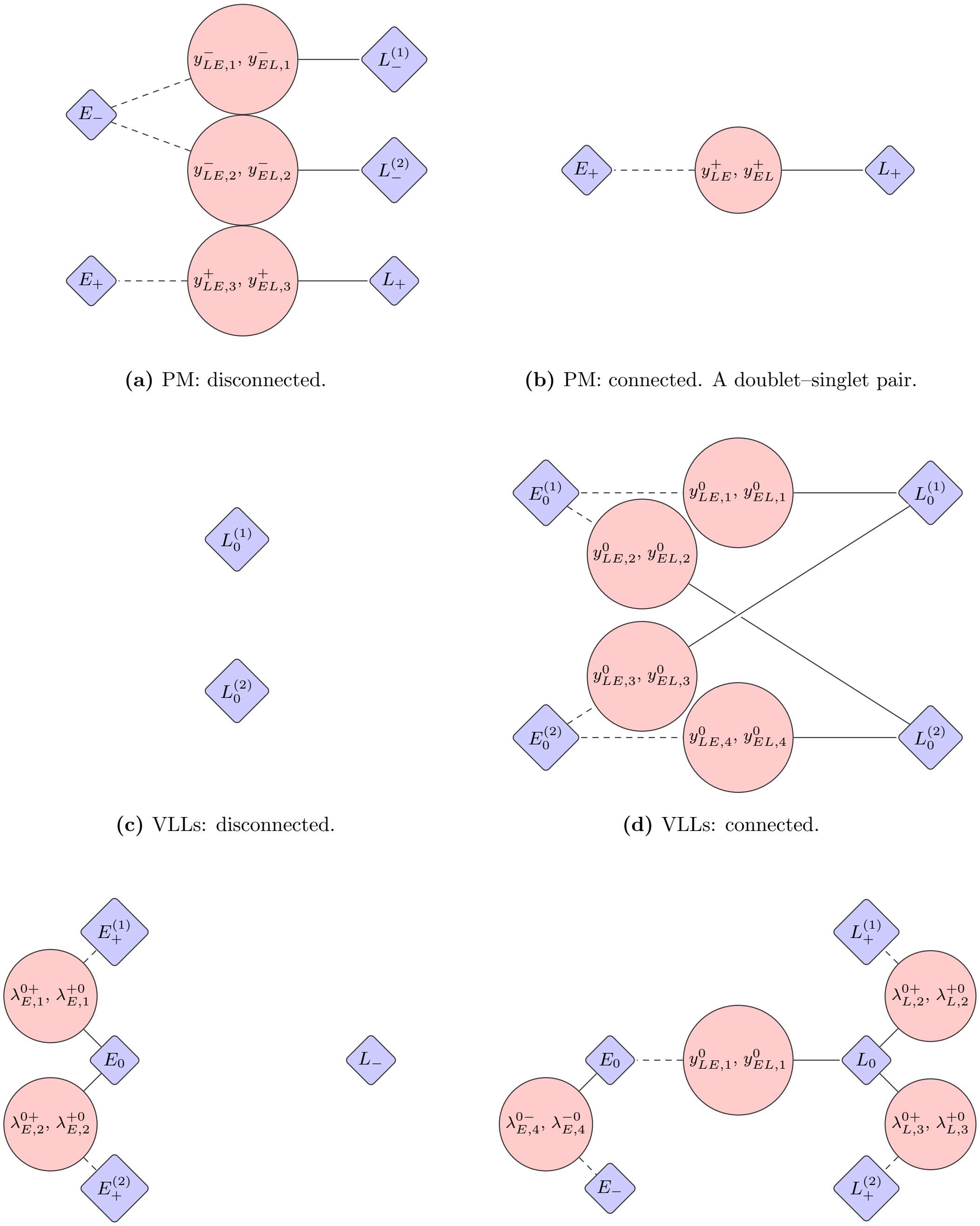

We now implement the comparison between the two graph representations, Grammars~A and B. In Table~\ref{tab:terminal_states_A}, we present a table analagous to that Table~\ref{tab:terminal_states_B} to show that Grammar~A also finds viable models with the same hyperparameter settings. Because the the two representations are not equivalent, we draw representative graphs for models found in Grammar~A in Fig.~\ref{fig:grammar-a-six-models}, which are not necessarily the same as those found in Grammar~B. Because Grammar~B stores the doublet and singlet information in the node type and the charge information in the edge type, it is a more complicated representation than Grammar~A, which stores the doublet and singlet information in the node type and the charge information in the node label, and because of its complexity, Grammar~B's performance should trail Grammar~A's under most hyperparameter settings. The aforementioned behavior is exactly what was found in the previous study: Grammar~A consistently found many more terminal states than Grammar~B. One aspect of this investigation is to see whether this behavior persists in the current study, or if it was related to the specific (restricted) class of models that were targeted in the previous study due to the $\Delta a_\mu$ constraint, which did not strongly depend on the electroweak representations of the new BSM particles \cite{Wojcik:2024lfy,Wojcik:2024azu}.

\begin{table}
\caption{\label{tab:terminal_states_A}
Number of terminal states found using graph representation A with $5$ training epochs, complexity penalty $k=0.1$, and entropy coefficient $\beta=0.01$. PM and VLLs denote models containing only portal matter and only dark-neutral vectorlike leptons, respectively; Both denotes models containing both.}
\begin{ruledtabular}
\begin{tabular}{lccc}
\textrm{} &
\textrm{PM} &
\textrm{VLLs} &
\textrm{Both} \\
\colrule
Trial 1  & 21 & 14 & 19 \\
Trial 2  & 31 & 11 & 16 \\
Trial 3  & 26 & 13 & 11 \\
Trial 4  & 26 & 8  & 11 \\
Trial 5  & 34 & 11 & 14 \\
Trial 6  & 36 & 10 & 14 \\
Trial 7  & 29 & 12 & 16 \\
Trial 8  & 31 & 13 & 12 \\
Trial 9  & 25 & 14 & 30 \\
Trial 10 & 22 & 17 & 16 \\
\colrule
Mean & $28.10 \pm 4.95$ & $12.30 \pm 2.50$ & $15.90 \pm 5.57$ \\
\end{tabular}
\end{ruledtabular}
\end{table}

A detailed histogram of the terminal states separated by model class (PM, VLLs, or Both), connectivity, and the $SU(2)_L$ representation of the new particles for Grammar~A and ~B for $K(s)>0.0, -0.5$ is shown in fig.~\ref{fig:detailed_results_grammar_b_a_SM_K} and fig.~\ref{fig:detailed_results_grammar_b_a_low_K} in appendix~\ref{Appendix}. For efficient comparison, we summarize that result in table~\ref{tab:grammar_ab_topology_comparison}, which shows the number of terminal states found for Grammars~A and~B under reward function $R_{\mathrm{IIIa}}$, with complexity penalty $k=0.1$ and $5$ training epochs, for two terminal-score thresholds $K(s)$. Interestingly, the total number of terminal states found for Grammar~B is larger than that found for Grammar~A for $K(s)>-0.5$, a marked departure from the previous study. However, a more complex graph representation does not necessarily lead to a larger number of terminal states, as the agent's performance also depends on the reward function, the score function cutoff, and other hyperparameters. The majority of this increase is due to the larger number of disconnected and connected models found for Grammar~B, while the number of single-particle models found is similar for both grammars; almost $89\%$ of the increase in the total number of terminal states found for Grammar~B is due to the larger number of multi-particle models. Grammar~B also adds models with more particles. The  largest number of particles in a terminal model is $8$ for Grammar~B, compared to $5$ for Grammar~A. For this configuration, Grammar~B produces more terminal states in each connectivity class, with the largest increases occurring among multi-particle models. Grammar~A nevertheless produces a larger proportion of single-particle models. The results for $K(s)>-0.05$, however, indicate the opposite: Grammar~A produces a larger number of terminal states than Grammar~B, with the majority of the increase coming from the larger number of multi-particle models found for Grammar~A, a reversal of the trend observed for $K_\text{cut}=-0.5$. Thus, the optimal grammar representation choice depends on the score function cutoff, and the optimal choice for one configuration may not be optimal for another.

We summarize the results for two different reward functions in Table~\ref{tab:grammar_reward_cutoff_comparison}, which shows the total number of terminal states found for Grammars~A and~B with different score function cutoffs and $R_\mathrm{I}$ and $R_\mathrm{IIIa}$, along with the fraction of connected models found. The arrows indicate the change in the connected fraction when the cutoff $\xi$ increases from $-0.5$ to $0.0$. For $R_{\mathrm{IIIa}}$, Grammar~B produces more terminal states than Grammar~A at $\xi=-0.5$ (2340 versus 1749), whereas Grammar~A produces more at $\xi=0.0$ (65 versus 380). The stricter cutoff also affects the connected fraction differently: it increases from $13.1\%$ to $38.1\%$ for Grammar~A but decreases from $18.8\%$ to $9.0\%$ for Grammar~B. For Grammar~B with $R_{\mathrm{I}}$, the connected fraction instead increases from $17.5\%$ to $56.8\%$. Moreover, $R_{\mathrm{I}}$ yields more terminal states than $R_{\mathrm{IIIa}}$ for Grammar~B at both cutoffs, with a particularly pronounced difference in connected-state yields at $\xi=0.0$ (303 versus 34 per trial). These results demonstrate that the relative yields and topology distributions depend on the grammar, reward function, and cutoff. The single-particle composition likewise shows no universal trend toward singlets: for Grammar~B, singlets constitute approximately $98$--$99\%$ of single-particle discoveries at $\xi=0.0$ under the two rewards, compared with approximately $48\%$ at $\xi=-0.5$. For Grammar~A with $R_{\mathrm{IIIa}}$, however, the singlet fraction decreases from $49.5\%$ to $43.8\%$.  

Thus, the results indicate that the optimal grammar representation choice depends on the score function cutoff and what the aim of the scan is. While the scans here have been done for two grammars constructed for a different purpose, namely anomaly hunting, for comparison with the previous study, an entirely different grammar may be more suitable for the purpose of this study. Such a study is beyond the scope of this work, but we note that the grammar representation choice is an important consideration for future studies.

\begin{table}[htbp]
\caption{\label{tab:grammar_ab_topology_comparison}
Number of terminal states for Grammars~A and~B for reward function $R_{\mathrm{IIIa}}$, with complexity penalty $k=0.1$ and $5$ training epochs, for two terminal-score thresholds $K(s)$. For each grammar and trial, counts are summed over all entropy coefficients, then averaged over ten independent trials.}
\centering
\begin{ruledtabular}
\begin{tabular}{llrr}
Threshold & Model class & Grammar A & Grammar B \\
\colrule
$K(s)>-0.5$ & Single-particle & 954  & 987  \\
            & Disconnected    & 565.9  & 913  \\
            & Connected       & 229  & 440  \\
\colrule
            & Total           & 1749 & 2340 \\
\colrule
$K(s)>0.0$  & Single-particle & 319  & 124  \\
            & Disconnected    & 84   & 222  \\
            & Connected       & 248  & 34   \\
\colrule
            & Total           & 651  & 380  \\
\end{tabular}
\end{ruledtabular}
\end{table}

\begin{table*}[htbp]
\caption{\label{tab:grammar_reward_cutoff_comparison}
Comparison of terminal-state yields and connected-model fractions for Grammars~A and~B at complexity penalty $k=0.1$ and $5$ training epochs. Counts are summed over all entropy coefficients, and model classes within each trial. The arrows indicate the change when $K_{\mathrm{cut}}$ increases from $-0.5$ to $0.0$.}
\centering
\begin{ruledtabular}
\begin{tabular}{ccrrc}
Grammar & Reward
& \shortstack{$K_{\mathrm{cut}}=-0.5$}
& \shortstack{$K_{\mathrm{cut}}=0.0$}
& \shortstack{Connected fraction (\%)\\$-0.5\rightarrow0.0$} \\
\colrule
\multirow{2}{*}{A}
& $R_{\mathrm{I}}$    & 1095 & 332 & $12.4\rightarrow64.9$ \\
& $R_{\mathrm{IIIa}}$ & 1749 & 651 & $13.1\rightarrow38.1$ \\
\hline
\multirow{2}{*}{B}
& $R_{\mathrm{I}}$ & 2591 & 533 & $17.5\rightarrow56.8$ \\
& $R_{\mathrm{IIIa}}$ & 2340 & 380 & $18.8\rightarrow9.0$  \\
\end{tabular}
\end{ruledtabular}
\end{table*}

\begin{figure}[htbp]
  \centering
  \includegraphics[width=1.0\textwidth]{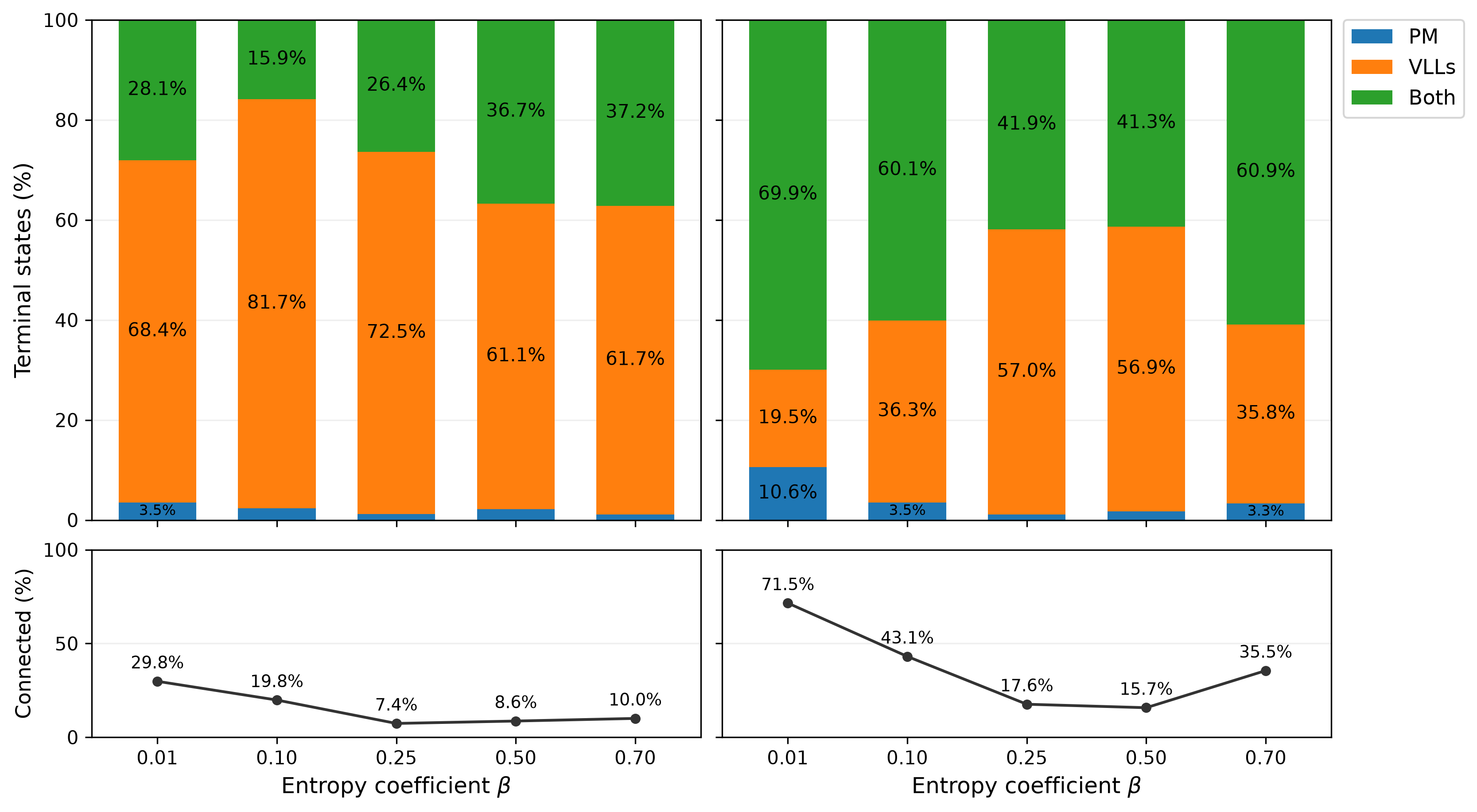}
  \caption{\label{fig:comparison_two_rewards_A} Comparison of the percentage of model classes in the terminal states found for $R_{\mathrm{IIIa}}$ and $R_{\mathrm{IIIb}}$ functions plotted against the entropy coefficients using the same hyperparameter confiuration as Table~\ref{tab:R_IIIa_vs_R_IIIb}.}
\end{figure}

We now compare the performance of the two reward functions $R_{\mathrm{IIIa}}$ and $R_{\mathrm{IIIb}}$ for Grammar~B, with complexity penalty $k=0.1$, score function cutoff $K(s)>0.0$, and $5$ training epochs. We expect $R_{\mathrm{IIIb}}$ to facilitate termination as quickly as possible; moreover, it lacks the phenomenological improvement term, which may lead to a different distribution of terminal states found. As Table~\ref{tab:R_IIIa_vs_R_IIIb} shows, the number of terminal states found for $R_{\mathrm{IIIb}}$ is significantly larger than for $R_{\mathrm{IIIa}}$, with a total of $1{,}663$ terminal states found for $R_{\mathrm{IIIb}}$ compared to $1{,}034$ for $R_{\mathrm{IIIa}}$, which can be explained by the different terminal reward designs: it is in the best interest of the agent to find terminal states as quickly as possible for $R_{IIIb}$. The composition of the models found is also different, with $R_{\mathrm{IIIb}}$ yielding a larger fraction of connected models and a smaller fraction of disconnected models compared to $R_{\mathrm{IIIa}}$. In fact, the vast majority of the increase for $R_{\mathrm{IIIb}}$ is due to the larger number of connected models found by the agent. The distribution of model classes is also different, with $R_{\mathrm{IIIb}}$ yielding a larger fraction of models containing both PMs and VLLs and a smaller fraction of models containing only PMs or only VLLs compared to $R_{\mathrm{IIIa}}$. Fig.~\ref{fig:comparison_two_rewards_A} shows the percentage of terminal states found for each reward function, classified by model class and connectivity, plotted against the entropy coefficients. The plot for $R_{\mathrm{IIIb}}$ is remarkably similar to that of $R_{\mathrm{I}}$ in Fig.\ref{fig:grammar_b_entropy_percent} for $K(s)>0.0$, with the agent adding significantly more connected models and more mixed models containing both PMs and VLLs at lower entropy coefficients compared to $R_{\mathrm{IIIa}}$. Both $R_{\mathrm{I}}$ and $R_{\mathrm{IIIb}}$ lack the phenomenological guidance term, which may explain the similarity in the results: when using $R_{\mathrm{IIIa}}$, the agent is incentivized to find terminal states with $BR(\mu \to e \gamma)$ closer to the experimental limit, which may explain why the agent finds more disconnected models and more models containing only VLLs. 

\begin{table}
\caption{\label{tab:R_IIIa_vs_R_IIIb}
Number of terminal states found by the RL scan for Grammar~B for reward functions $R_{\mathrm{IIIa}}$ and $R_{\mathrm{IIIb}}$, for $k=0.1, K(s)>0.0$, and $5$ training epochs. For each reward function and complexity penalty $k$, counts are summed over entropy coefficients, then averaged over ten independent trials.}
\begin{ruledtabular}
\begin{tabular}{ccrrrcrrrr}
Metric & $R_{\mathrm{IIIa}}$ & $R_{\mathrm{IIIb}}$ \\
\midrule
PM only    & 18  & 49  \\
VLLs only  & 693 & 760 \\
Both       & 323 & 854 \\
\midrule
Total terminal states & 1{,}034 & 1{,}663 \\
\midrule
Connected fraction & 11.2\% & 29.7\% \\
\end{tabular}
\end{ruledtabular}
\end{table}

\begin{figure}[htbp]
  \centering
  \begin{subfigure}[t]{0.48\textwidth}
    \centering
    \includegraphics[width=\linewidth]{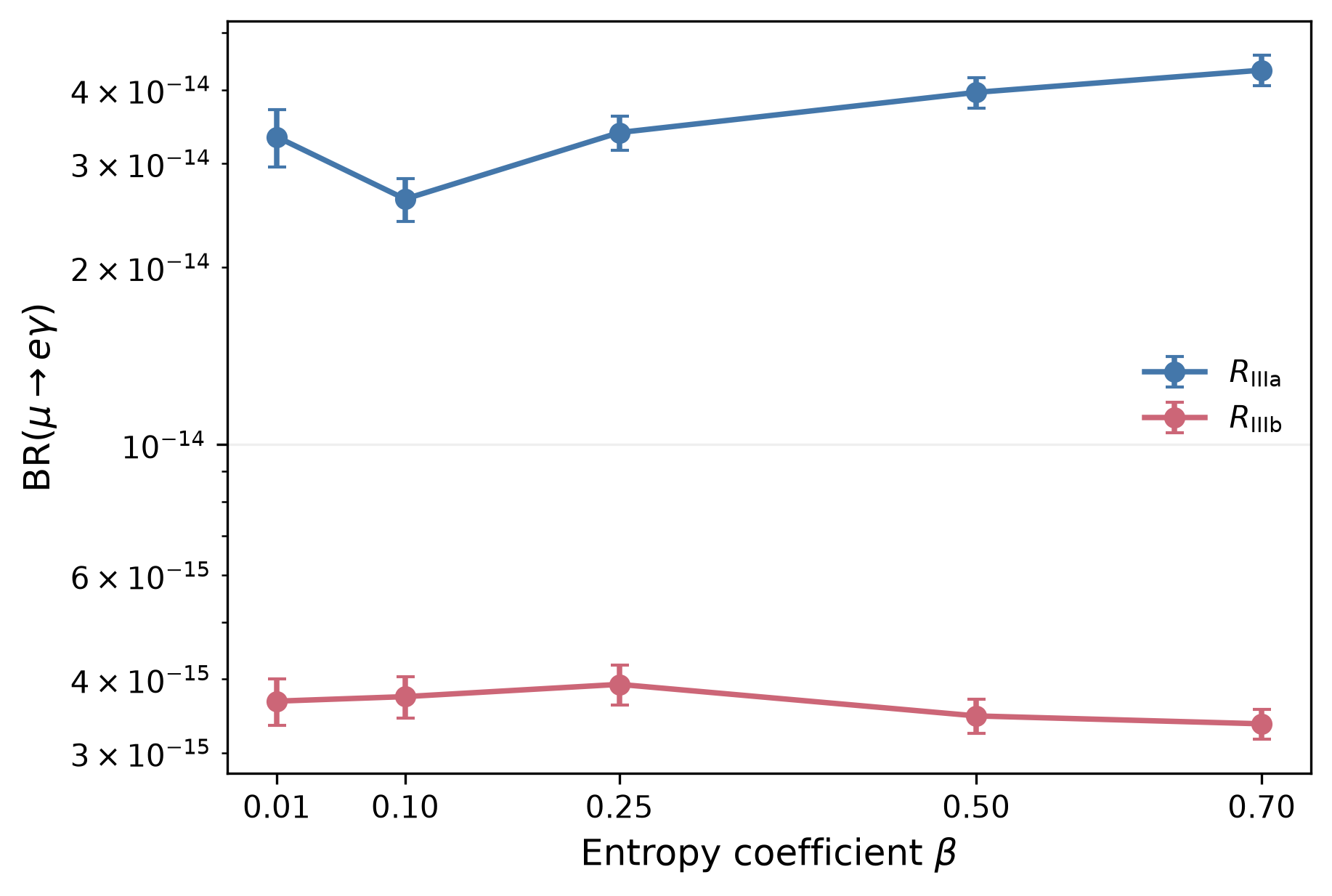}
    \caption{$K(s)>-0.5$}
    \label{fig:BR_IIIa}
  \end{subfigure}
  \hfill
  \begin{subfigure}[t]{0.48\textwidth}
    \centering
    \includegraphics[width=\linewidth]{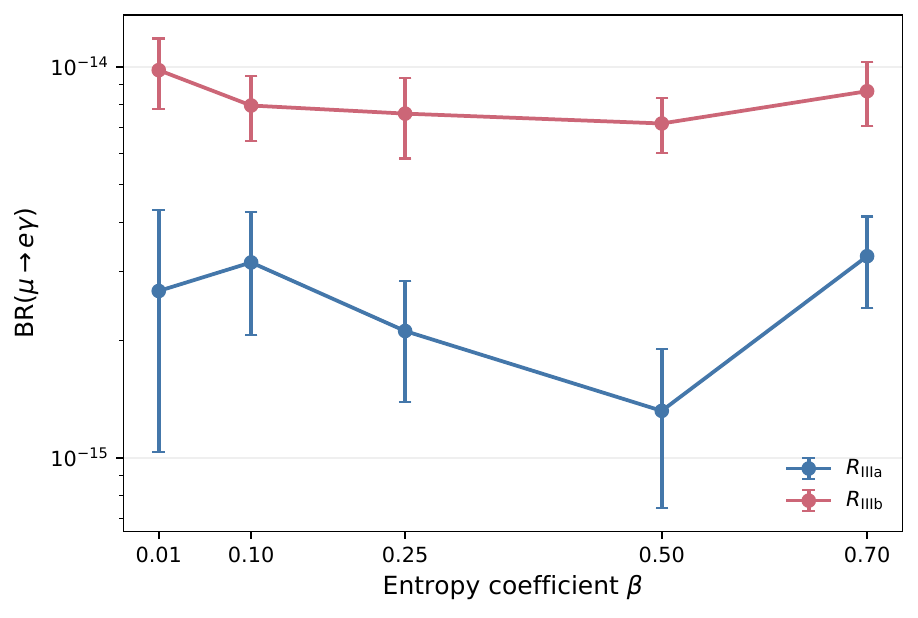}
    \caption{$K(s)>0.0$}
    \label{fig:BR_IIIb}
  \end{subfigure}
  \caption{\label{fig:comparison_two_rewards_A_BR} Comparison of the average branching ratio $BR(\mu \to e \gamma)$ in the terminal states found for the $R_{\mathrm{IIIa}}$ and $R_{\mathrm{IIIb}}$ reward functions, plotted against the entropy coefficients.}
\end{figure}

Moreover, because $R_{\mathrm{IIIa}}$ incentivized the agent to find models with $BR(\mu \to e \gamma)$ closer to the experimental limit, we expect that the terminal states found for $R_{\mathrm{IIIa}}$ will have a larger average branching ratio than those found for $R_{\mathrm{IIIb}}$, though we remind the reader that the incentive is minimal, and we do not expect any significant difference in the branching ratios for the two reward functions. Moreover, for $K(s)>0.0$, we expect the BR to be closer to the experimental limit than to the SM prediction anyway because that will provide a better fit, increasing the score marginally. The difference should be more prominent in $K(s)>-0.5$ case. In Fig.~\ref{fig:BR_IIIa}, we plot the average branching ratio $BR(\mu \to e \gamma)$ in the terminal states found for $R_{\mathrm{IIIa}}$ and $R_{\mathrm{IIIb}}$ functions against the entropy coefficients for $K(s)>-0.5$. The plot shows that the average branching ratio is indeed an order of magnitude larger for $R_{\mathrm{IIIa}}$ than for $R_{\mathrm{IIIb}}$. Thus, we may conclude the phenomenological guidance term in $R_{\mathrm{IIIa}}$ is effective in incentivizing the agent to find models with larger branching ratios, though the incentive is small and the difference is not as pronounced. If a larger incentive were provided, we would expect the difference to be more pronounced. Moreover, the entropy coefficient does not seem to play much of a role in the average branching ratio, which is consistent with the expectation that the incentive provided by $R_{\mathrm{IIIa}}$ will be effective regardless of the entropy coefficient. In Fig.~\ref{fig:BR_IIIb}, on the other hand, we plot the average branching ratio $BR(\mu \to e \gamma)$ in the terminal states found for $R_{\mathrm{IIIa}}$ and $R_{\mathrm{IIIb}}$ functions against the entropy coefficients for $K(s)>0.0$. Here, the phenomenological guidance term in $R_{\mathrm{IIIa}}$ is not as effective. In fact, the average BR is larger for $R_{\mathrm{IIIb}}$ than for $R_{\mathrm{IIIa}}$, though the difference is not significant. When the score function cutoff is more stringent, the agent needs to a find a terminal state first before it can be properly rewarded for finding a model with a larger branching ratio, and so the incentive provided by $R_{\mathrm{IIIa}}$ is not as effective. Moreover, the rush to terminate quickly incentivized by $R_{\mathrm{IIIb}}$ may lead the agent to find models with larger branching ratios, because as the cutoff becomes more stringent, a larger BR would be needed to be deemed a terminal state. Regardless, we deem this difference to be insignificant, and we conclude that the phenomenological guidance term in $R_{\mathrm{IIIa}}$ is an effective way of incentivizing the agent to find models that may be more interesting phenomenologically. 

\begin{figure}[htbp]
  \centering
  \includegraphics[width=1.0\textwidth]{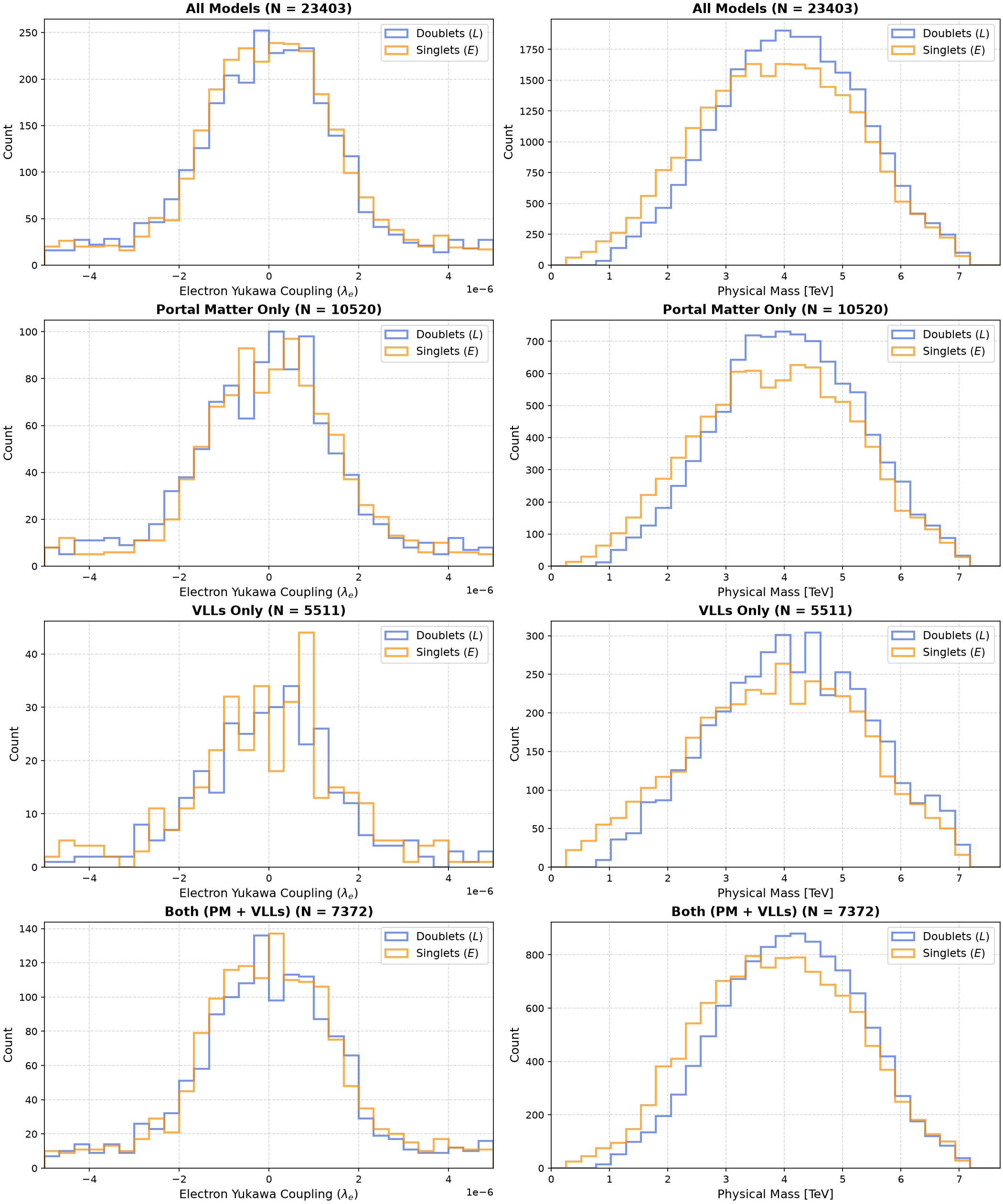}
  \caption{\label{fig:histogram_mass_yukawa} Histogram of masses and electron Yukawa couplings of the new BSM particles added by the agent in a scan using $R_{\mathrm{IIIa}}, K(s)>-0.5$ in Grammar B, separated by model class (PM, VLLs, Both).}
\end{figure}

So far we have presented the results of the scans and explored the effects of different hyperparameter settings on the performance of the agent, and while this is an important aspect of the study, we also want to share more details about the models the agent is finding. Fig.~\ref{fig:histogram_mass_yukawa} shows histograms of the masses and electron Yukawa couplings of the new BSM particles added by the agent in a scan using $R_{\mathrm{IIIa}}, K(s)>-0.5$ in the B Grammar representation, separated by Model Class (PM, VLLs, Both). The histogram shows that the agent is finding models with a wide range of masses and Yukawa couplings, with some preference for lower Yukawa couplings. The distribution of masses and Yukawa couplings is nearly identical for each model class. None of this is surprising: the limits on the masses and Yukawa couplings are hard coded into the environment, and the agent randomly samples the parameter space, so we expect the agent to find models with a wide range of masses and Yukawa couplings, as long as they pass the phenomenological constraints. The agent is not incentivized to find models with any particular mass or Yukawa coupling, so such a distribution is expected. Making the definition of terminal states more stringent, for example by making the score function cutoff more strict, does change the distribution of masses and Yukawa couplings, though not in any unexpected way, and so we do not explore that further, particularly because the goal of the study is to demonstrate the agent's ability to find viable models, not to explore the parameter space of the models found. 

\section{\label{sec:level11}Conclusions}
In this paper, we extended the prior study  \cite{Wojcik:2024lfy,Wojcik:2024azu} of graph reinforcement learning 
for new physics model building, which was based on the novel approach that graphs present a natural way to represent the structure of BSM theories, from a study that focused on anomaly-hunting to a more general study of model building subject to precision constraints. As in  \cite{Wojcik:2024lfy,Wojcik:2024azu}, we chose to study a comparatively simple BSM scenario that extends the SM with new vectorlike leptons that may or may not be charged under a new dark $U(1)$ gauge symmetry. Within this scenario, we explored the effect of the reward function design and hyperparameter choices on the performance of the RL agent, and we demonstrated that the agent is able to find a wide range of viable models that satisfy the phenomenological constraints. We further showed how the reward function design can be used to incentivize the agent to find specific classes of models by incentivizing the agent to find models with larger branching ratios for the lepton-flavor-violating decay $\mu \to e \gamma$, which we chose as a benchmark observable to emphasize in guiding the RL agent. The generalization of this approach to emphasize other observables is straightforward, and we expect that this approach will be useful for exploring the space of viable BSM models in a wide range of scenarios. 

We also explored the effect of the two graph grammar representations that were proposed in \cite{Wojcik:2024lfy,Wojcik:2024azu} on the performance of the RL agent for this general study. We found that the optimal grammar representation choice depends on the score function cutoff and what the aim of the scan is, in contrast to the previous study in which one of the graph grammar constructions performed better. Desiging an optimally suitable graph grammar for the study at hand is a non-trivial task, and the choice of graph grammar can significantly impact the agent's performance. An entirely different graph grammar may be more suitable for the purpose of this study, such as a construction that distinguishes between the different $U_D(1)$ charges of the new particles at the node level. There are other ways of extending this approach to more complex BSM scenarios, for instance, by training the agent to find suitable graph grammars for a given BSM scenario. We might also train the agent to build the action space given a particular new physics extension of the Standard Model. We leave such considerations for future studies. 

We also demonstrated the construction of a score function that can be used to quantify the viability of a given new physics model, and we showed how this score function provides an interesting measure of the complexity of the model space found by the RL agent. The score function, along with the complexity coefficient,  provides a controlled study for understanding the mechanics of the RL agent's learning process. Because changing the score function cutoff and the complexity coefficient dramatically changes the number of terminal states and the composition of the states found, these hyperparameters can be used to understand how the agent learns to navigate the model space and how it balances exploration and exploitation. We leave a more detailed study of the agent's learning process within graph reinforcement learning for a future work.

\section*{Acknowledgements}
S.T.~Eu is supported by Xiamen University Malaysia Research Fund (Grant no: XMUMRF/2026-C18/IPHY/0009).
L.L.~Everett. and S.K.~Tripathi are supported by the U.S. Department of Energy under the contract number DE-SC0017647. A.B.~Rock is supported by HART funding through the Office of the Dean of Faculty at Hamilton College.

\newpage
\bibliography{references}

@misc{collaboration2025measurementpositivemuonanomalous,
      title={Measurement of the Positive Muon Anomalous Magnetic Moment to 127 ppb}, 
      author={The Muon $g-2$ Collaboration},
      year={2025},
      eprint={2506.03069},
      archivePrefix={arXiv},
      primaryClass={hep-ex},
      url={https://arxiv.org/abs/2506.03069}, 
}

@article{MEGII:2025gzr,
    author = "Afanaciev, K. and others",
    collaboration = "MEG II",
    title = "{New limit on the ${\mu ^+ \rightarrow e^+ \gamma }$ decay with the MEG II experiment}",
    eprint = "2504.15711",
    archivePrefix = "arXiv",
    primaryClass = "hep-ex",
    doi = "10.1140/epjc/s10052-025-14906-3",
    journal = "Eur. Phys. J. C",
    volume = "85",
    number = "10",
    pages = "1177",
    year = "2025",
    note = "[Erratum: Eur.Phys.J.C 85, 1317 (2025)]"
}

@article{Boccaletti:2024guq,
    author = "Boccaletti, A. and others",
    title = "{Hybrid calculation of hadronic vacuum polarization in muon g {\ensuremath{-}} 2 to 0.48{\%}}",
    eprint = "2407.10913",
    archivePrefix = "arXiv",
    primaryClass = "hep-lat",
    doi = "10.1038/s41586-026-10449-z",
    journal = "Nature",
    volume = "653",
    number = "8114",
    pages = "373--377",
    year = "2026"
}

@article{Wojcik:2024lfy,
    author = "Wojcik, George N. and Eu, Shu Tian and Everett, Lisa L.",
    title = "{Graph reinforcement learning for exploring model spaces beyond the standard model}",
    eprint = "2407.07203",
    archivePrefix = "arXiv",
    primaryClass = "hep-ph",
    doi = "10.1103/PhysRevD.111.035007",
    journal = "Phys. Rev. D",
    volume = "111",
    number = "3",
    pages = "035007",
    year = "2025"
}

@misc{Wojcik:2024azu,
    author = "Wojcik, George N. and Eu, Shu Tian and Everett, Lisa L.",
    title = "{Towards Beyond Standard Model Model-Building with Reinforcement Learning on Graphs}",
    eprint = "2407.07184",
    archivePrefix = "arXiv",
    primaryClass = "hep-ph",
    month = "7",
    year = "2024"
}

@article{Rizzo:2018vlb,
    author = "Rizzo, Thomas G.",
    title = "{Kinetic Mixing and Portal Matter Phenomenology}",
    eprint = "1810.07531",
    archivePrefix = "arXiv",
    primaryClass = "hep-ph",
    reportNumber = "SLAC-PUB-17326",
    doi = "10.1103/PhysRevD.99.115024",
    journal = "Phys. Rev. D",
    volume = "99",
    number = "11",
    pages = "115024",
    year = "2019"
}

@article{Rizzo:2022lpm,
    author = "Rizzo, Thomas G.",
    title = "{Toward a UV model of kinetic mixing and portal matter. II. Exploring unification in an SU(N) group}",
    eprint = "2209.00688",
    archivePrefix = "arXiv",
    primaryClass = "hep-ph",
    reportNumber = "SLAC-PUB-17628",
    doi = "10.1103/PhysRevD.106.095024",
    journal = "Phys. Rev. D",
    volume = "106",
    number = "9",
    pages = "095024",
    year = "2022"
}

@article{Holdom:1985ag,
    author = "Holdom, Bob",
    title = "{Two U(1)'s and Epsilon Charge Shifts}",
    reportNumber = "UTPT-85-30",
    doi = "10.1016/0370-2693(86)91377-8",
    journal = "Phys. Lett. B",
    volume = "166",
    pages = "196--198",
    year = "1986"
}

@article{Holdom:1986eq,
    author = "Holdom, Bob",
    title = "{Searching for $\epsilon$ Charges and a New U(1)}",
    reportNumber = "UTPT-86-03",
    doi = "10.1016/0370-2693(86)90470-3",
    journal = "Phys. Lett. B",
    volume = "178",
    pages = "65--70",
    year = "1986"
}

@article{Wojcik:2022woa,
    author = "Wojcik, George N. and Everett, Lisa L. and Eu, Shu Tian and Ximenes, Ricardo",
    title = "{Portal matter, kinetic mixing, and muon g\ensuremath{-}2}",
    eprint = "2211.09918",
    archivePrefix = "arXiv",
    primaryClass = "hep-ph",
    doi = "10.1016/j.physletb.2023.137931",
    journal = "Phys. Lett. B",
    volume = "841",
    pages = "137931",
    year = "2023"
}

@article{Wojcik:2023ggt,
    author = "Wojcik, George N. and Everett, Lisa L. and Eu, Shu Tian and Ximenes, Ricardo",
    title = "{Lepton flavor portal matter}",
    eprint = "2303.12983",
    archivePrefix = "arXiv",
    primaryClass = "hep-ph",
    doi = "10.1103/PhysRevD.108.055033",
    journal = "Phys. Rev. D",
    volume = "108",
    number = "5",
    pages = "055033",
    year = "2023"
}

@article{Aliberti:2025beg,
    author = "Aliberti, R. and others",
    title = "{The anomalous magnetic moment of the muon in the Standard Model: an update}",
    eprint = "2505.21476",
    archivePrefix = "arXiv",
    primaryClass = "hep-ph",
    reportNumber = "CERN-TH-2025-101, FERMILAB-PUB-25-0344-T, INT-PUB-25-015, IPARCOS-UCM-25-029, KEK Preprint 2025-22, LTH 1403, MITP-25-037, UWThPh 2025-15, UWThPh
  2025-15, ZU-TH 37/al25, IPARCOS-UCM-25-029",
    doi = "10.1016/j.physrep.2025.08.002",
    journal = "Phys. Rept.",
    volume = "1143",
    pages = "1--158",
    year = "2025"
}

@article{Workman:2022ynf,
    author = "Workman, R. L. and Others",
    collaboration = "Particle Data Group",
    title = "{Review of Particle Physics}",
    doi = "10.1093/ptep/ptac097",
    journal = "PTEP",
    volume = "2022",
    pages = "083C01",
    year = "2022"
}

@article{Baretz:2025zsv,
    author = "Baretz, Jason Benjamin and Fieg, Max and Ganesh, Vijay and Ghosh, Aishik and Knapp-Perez, V. and Rudolph, Jake and Whiteson, Daniel",
    title = "{Towards AI-assisted neutrino flavor theory design}",
    eprint = "2506.08080",
    archivePrefix = "arXiv",
    primaryClass = "hep-ph",
    reportNumber = "UCI-TR-2025-05",
    doi = "10.1038/s42005-026-02627-2",
    journal = "Commun. Phys.",
    volume = "9",
    number = "1",
    pages = "227",
    year = "2026"
}

@article{CMS:2022dwd,
    author = "Tumasyan, Armen and others",
    collaboration = "CMS",
    title = "{A portrait of the Higgs boson by the CMS experiment ten years after the discovery.}",
    eprint = "2207.00043",
    archivePrefix = "arXiv",
    primaryClass = "hep-ex",
    reportNumber = "CMS-HIG-22-001, CERN-EP-2022-039",
    doi = "10.1038/s41586-022-04892-x",
    journal = "Nature",
    volume = "607",
    number = "7917",
    pages = "60--68",
    year = "2022",
    note = "[Erratum: Nature 623, (2023)]"
}

@article{Aoyama:2020ynm,
    author = "Aoyama, T. and others",
    title = "{The anomalous magnetic moment of the muon in the Standard Model}",
    eprint = "2006.04822",
    archivePrefix = "arXiv",
    primaryClass = "hep-ph",
    reportNumber = "FERMILAB-PUB-20-207-T, INT-PUB-20-021, KEK Preprint 2020-5,
  MITP/20-028, KEK Preprint 2020-5, MITP/20-028, CERN-TH-2020-075, IFT-UAM/CSIC-20-74, LMU-ASC 18/20, LTH 1234,
  LU TP 20-20, LTH 1234, LU TP 20-20, MAN/HEP/2020/003, PSI-PR-20-06, UWThPh 2020-14, ZU-TH 18/20",
    doi = "10.1016/j.physrep.2020.07.006",
    journal = "Phys. Rept.",
    volume = "887",
    pages = "1--166",
    year = "2020"
}

@article{BaBar:2009hkt,
    author = "Aubert, Bernard and others",
    collaboration = "BaBar",
    title = "{Searches for Lepton Flavor Violation in the Decays tau+- ---\ensuremath{>} e+- gamma and tau+- ---\ensuremath{>} mu+- gamma}",
    eprint = "0908.2381",
    archivePrefix = "arXiv",
    primaryClass = "hep-ex",
    reportNumber = "SLAC-PUB-13753, BABAR-PUB-09-026",
    doi = "10.1103/PhysRevLett.104.021802",
    journal = "Phys. Rev. Lett.",
    volume = "104",
    pages = "021802",
    year = "2010"
}

@article{Belle:2021ysv,
    author = "Abdesselam, A. and others",
    collaboration = "Belle",
    title = "{Search for lepton-flavor-violating tau-lepton decays to $\ell\gamma$ at Belle}",
    eprint = "2103.12994",
    archivePrefix = "arXiv",
    primaryClass = "hep-ex",
    doi = "10.1007/JHEP10(2021)019",
    journal = "JHEP",
    volume = "2021",
    number = "10",
    pages = "19",
    year = "2021"
}

@article{SINDRUMII:2006dvw,
    author = "Bertl, Wilhelm H. and others",
    collaboration = "SINDRUM II",
    title = "{A Search for muon to electron conversion in muonic gold}",
    doi = "10.1140/epjc/s2006-02582-x",
    journal = "Eur. Phys. J. C",
    volume = "47",
    pages = "337--346",
    year = "2006"
}

@article{LHCb:2021bjt,
    author = "Aaij, Roel and others",
    collaboration = "LHCb",
    title = "{Measurement of the W boson mass}",
    eprint = "2109.01113",
    archivePrefix = "arXiv",
    primaryClass = "hep-ex",
    reportNumber = "LHCb-PAPER-2021-024, CERN-EP-2021-170",
    doi = "10.1007/JHEP01(2022)036",
    journal = jhep,
    volume = "2022",
    number = "01",
    pages = "036",
    year = "2022"
}

@article{CDF:2022hxs,
    author = "Aaltonen, T. and others",
    collaboration = "CDF",
    title = "{High-precision measurement of the $W$          boson mass with the CDF II detector}",
    reportNumber = "FERMILAB-PUB-22-254-PPD",
    doi = "10.1126/science.abk1781",
    journal = "Science",
    volume = "376",
    number = "6589",
    pages = "170--176",
    year = "2022"
}

@article{ATLAS:2017rzl,
    author = "Aaboud, Morad and others",
    collaboration = "ATLAS",
    title = "{Measurement of the $W$-boson mass in pp collisions at $\sqrt{s}=7$ TeV with the ATLAS detector}",
    eprint = "1701.07240",
    archivePrefix = "arXiv",
    primaryClass = "hep-ex",
    reportNumber = "CERN-EP-2016-305",
    doi = "10.1140/epjc/s10052-017-5475-4",
    journal = "Eur. Phys. J. C",
    volume = "78",
    number = "2",
    pages = "110",
    year = "2018",
    note = "[Erratum: Eur.Phys.J.C 78, 898 (2018)]"
}

@article{CDF:2012gpf,
    author = "Aaltonen, T. and others",
    collaboration = "CDF",
    title = "{Precise measurement of the $W$-boson mass with the CDF II detector}",
    eprint = "1203.0275",
    archivePrefix = "arXiv",
    primaryClass = "hep-ex",
    reportNumber = "FERMILAB-PUB-12-061-E",
    doi = "10.1103/PhysRevLett.108.151803",
    journal = "Phys. Rev. Lett.",
    volume = "108",
    pages = "151803",
    year = "2012"
}

@article{D0:2012kms,
    author = "Abazov, Victor Mukhamedovich and others",
    collaboration = "D0",
    title = "{Measurement of the W Boson Mass with the D0 Detector}",
    eprint = "1203.0293",
    archivePrefix = "arXiv",
    primaryClass = "hep-ex",
    reportNumber = "FERMILAB-PUB-12-056-PPD",
    doi = "10.1103/PhysRevLett.108.151804",
    journal = "Phys. Rev. Lett.",
    volume = "108",
    pages = "151804",
    year = "2012"
}

@article{DELPHI:2008avl,
    author = "Abdallah, J. and others",
    collaboration = "DELPHI",
    title = "{Measurement of the Mass and Width of the $W$ Boson in $e^{+} e^{-}$ Collisions at $\sqrt{s}$ = 161-GeV - 209-GeV}",
    eprint = "0803.2534",
    archivePrefix = "arXiv",
    primaryClass = "hep-ex",
    reportNumber = "CERN-PH-EP-2007-026",
    doi = "10.1140/epjc/s10052-008-0585-7",
    journal = "Eur. Phys. J. C",
    volume = "55",
    pages = "1--38",
    year = "2008"
}

@article{OPAL:2005rdt,
    author = "Abbiendi, G. and others",
    collaboration = "OPAL",
    title = "{Measurement of the mass and width of the $W$ boson}",
    eprint = "hep-ex/0508060",
    archivePrefix = "arXiv",
    reportNumber = "OPAL-PR-410, CERN-PH-EP-2005-038",
    doi = "10.1140/epjc/s2005-02440-5",
    journal = "Eur. Phys. J. C",
    volume = "45",
    pages = "307--335",
    year = "2006"
}

@article{L3:2005fft,
    author = "Achard, P. and others",
    collaboration = "L3",
    title = "{Measurement of the mass and the width of the $W$ boson at LEP}",
    eprint = "hep-ex/0511049",
    archivePrefix = "arXiv",
    reportNumber = "CERN-PH-EP-2005-043",
    doi = "10.1140/epjc/s2005-02459-6",
    journal = "Eur. Phys. J. C",
    volume = "45",
    pages = "569--587",
    year = "2006"
}

@article{ALEPH:2006cdc,
    author = "Schael, S. and others",
    collaboration = "ALEPH",
    title = "{Measurement of the $W$ boson mass and width in $e^{+} e^{-}$ collisions at LEP}",
    eprint = "hep-ex/0605011",
    archivePrefix = "arXiv",
    reportNumber = "CERN-PH-EP-2006-004",
    doi = "10.1140/epjc/s2006-02576-8",
    journal = "Eur. Phys. J. C",
    volume = "47",
    pages = "309--335",
    year = "2006"
}

@article{D0:2002fhu,
    author = "Abazov, V. M. and others",
    collaboration = "D0",
    title = "{Improved $W$ Boson Mass Measurement with the D0 Detector}",
    eprint = "hep-ex/0204014",
    archivePrefix = "arXiv",
    reportNumber = "FERMILAB-PUB-02-055-E",
    doi = "10.1103/PhysRevD.66.012001",
    journal = "Phys. Rev. D",
    volume = "66",
    pages = "012001",
    year = "2002"
}

@article{CDF:2000gwd,
    author = "Affolder, T. and others",
    collaboration = "CDF",
    title = "{Measurement of the $W$ boson mass with the Collider Detector at Fermilab}",
    eprint = "hep-ex/0007044",
    archivePrefix = "arXiv",
    reportNumber = "FERMILAB-PUB-00-158-E",
    doi = "10.1103/PhysRevD.64.052001",
    journal = "Phys. Rev. D",
    volume = "64",
    pages = "052001",
    year = "2001"
}

@article{CMS:2022mhs,
    author = "Tumasyan, Armen and others",
    collaboration = "CMS",
    title = "{Precision measurement of the W boson decay branching fractions in proton-proton collisions at $\sqrt{s}$ = 13 TeV}",
    eprint = "2201.07861",
    archivePrefix = "arXiv",
    primaryClass = "hep-ex",
    reportNumber = "CMS-SMP-18-011, CERN-EP-2021-240",
    doi = "10.1103/PhysRevD.105.072008",
    journal = "Phys. Rev. D",
    volume = "105",
    number = "7",
    pages = "072008",
    year = "2022"
}

@article{OPAL:2007ytu,
    author = "Abbiendi, G. and others",
    collaboration = "OPAL",
    title = "{Measurement of the e+ e- ---\ensuremath{>} W+ W- cross section and W decay branching fractions at LEP}",
    eprint = "0708.1311",
    archivePrefix = "arXiv",
    primaryClass = "hep-ex",
    reportNumber = "CERN-PH-EP-2007-027, OPAL-PR-424",
    doi = "10.1140/epjc/s10052-007-0442-0",
    journal = "Eur. Phys. J. C",
    volume = "52",
    pages = "767--785",
    year = "2007"
}

@article{DELPHI:2003ftu,
    author = "Abdallah, J. and others",
    collaboration = "DELPHI",
    title = "{Measurement of the W pair production cross-section and W branching ratios in e+ e- collisions at s**(1/2) = 161-GeV to 209-GeV}",
    eprint = "hep-ex/0403042",
    archivePrefix = "arXiv",
    reportNumber = "CERN-EP-2003-071",
    doi = "10.1140/epjc/s2004-01709-5",
    journal = "Eur. Phys. J. C",
    volume = "34",
    pages = "127--144",
    year = "2004"
}

@article{L3:2004lwm,
    author = "Achard, P. and others",
    collaboration = "L3",
    title = "{Measurement of the cross section of W-boson pair production at LEP}",
    eprint = "hep-ex/0409016",
    archivePrefix = "arXiv",
    reportNumber = "CERN-PH-EP-2004-026",
    doi = "10.1016/j.physletb.2004.08.060",
    journal = "Phys. Lett. B",
    volume = "600",
    pages = "22--40",
    year = "2004"
}

@article{ALEPH:2004dmh,
    author = "Heister, A. and others",
    collaboration = "ALEPH",
    title = "{Measurement of W-pair production in e+ e- collisions at centre-of-mass energies from 183-GeV to 209-GeV}",
    reportNumber = "CERN-PH-EP-2004-012",
    doi = "10.1140/epjc/s2004-02048-3",
    journal = "Eur. Phys. J. C",
    volume = "38",
    pages = "147--160",
    year = "2004"
}

@article{OPAL:2000ufp,
    author = "Abbiendi, G. and others",
    collaboration = "OPAL",
    title = "{Precise determination of the Z resonance parameters at LEP: 'Zedometry'}",
    eprint = "hep-ex/0012018",
    archivePrefix = "arXiv",
    reportNumber = "CERN-EP-2000-148, OPAL-PR-328",
    doi = "10.1007/s100520100627",
    journal = "Eur. Phys. J. C",
    volume = "19",
    pages = "587--651",
    year = "2001"
}

@article{DELPHI:2000wje,
    author = "Abreu, P. and others",
    collaboration = "DELPHI",
    title = "{Cross-sections and leptonic forward backward asymmetries from the Z0 running of LEP}",
    reportNumber = "CERN-EP-2000-037",
    doi = "10.1007/s100520000392",
    journal = "Eur. Phys. J. C",
    volume = "16",
    pages = "371--405",
    year = "2000"
}

@article{L3:2000vgx,
    author = "Acciarri, M. and others",
    collaboration = "L3",
    title = "{Measurements of cross-sections and forward backward asymmetries at the $Z$ resonance and determination of electroweak parameters}",
    eprint = "hep-ex/0002046",
    archivePrefix = "arXiv",
    reportNumber = "CERN-EP-2000-022",
    doi = "10.1007/s100520050001",
    journal = "Eur. Phys. J. C",
    volume = "16",
    pages = "1--40",
    year = "2000"
}

@article{ALEPH:1999smx,
    author = "Barate, R. and others",
    collaboration = "ALEPH",
    title = "{Measurement of the Z resonance parameters at LEP}",
    reportNumber = "CERN-EP-99-104",
    doi = "10.1007/s100520000319",
    journal = "Eur. Phys. J. C",
    volume = "14",
    pages = "1--50",
    year = "2000"
}

@article{OPAL:2001brm,
    author = "Abbiendi, G. and others",
    collaboration = "OPAL",
    title = "{Precision neutral current asymmetry parameter measurements from the tau polarization at LEP}",
    eprint = "hep-ex/0103045",
    archivePrefix = "arXiv",
    reportNumber = "CERN-EP-2001-023",
    doi = "10.1007/s100520100714",
    journal = "Eur. Phys. J. C",
    volume = "21",
    pages = "1--21",
    year = "2001"
}

@article{SLD:2000ujp,
    author = "Abe, Koya and others",
    collaboration = "SLD",
    title = "{An Improved direct measurement of leptonic coupling asymmetries with polarized Z bosons}",
    eprint = "hep-ex/0010015",
    archivePrefix = "arXiv",
    reportNumber = "SLAC-PUB-8618",
    doi = "10.1103/PhysRevLett.86.1162",
    journal = "Phys. Rev. Lett.",
    volume = "86",
    pages = "1162--1166",
    year = "2001"
}

@article{ALEPH:2001uca,
    author = "Heister, A. and others",
    collaboration = "ALEPH",
    title = "{Measurement of the tau polarization at LEP}",
    eprint = "hep-ex/0104038",
    archivePrefix = "arXiv",
    reportNumber = "CERN-EP-2001-027",
    doi = "10.1007/s100520100689",
    journal = "Eur. Phys. J. C",
    volume = "20",
    pages = "401--430",
    year = "2001"
}

@article{DELPHI:1999yne,
    author = "Abreu, P. and others",
    collaboration = "DELPHI",
    title = "{A Precise measurement of the tau polarization at LEP-1}",
    reportNumber = "CERN-EP-99-161",
    doi = "10.1007/s100520000363",
    journal = "Eur. Phys. J. C",
    volume = "14",
    pages = "585--611",
    year = "2000"
}

@article{L3:1998oan,
    author = "Acciarri, M. and others",
    collaboration = "L3",
    title = "{Measurement of tau polarization at LEP}",
    reportNumber = "CERN-EP-98-026, CERN-EP-98-26",
    doi = "10.1016/S0370-2693(98)00406-7",
    journal = "Phys. Lett. B",
    volume = "429",
    pages = "387--398",
    year = "1998"
}

@article{SLD:1996gjt,
    author = "Abe, K. and others",
    collaboration = "SLD",
    title = "{First measurement of the left-right charge asymmetry in hadronic Z boson decays and a new determination of sin**2 theta(W)(eff)}",
    eprint = "hep-ex/9609019",
    archivePrefix = "arXiv",
    reportNumber = "SLAC-PUB-7069, SLAC-PUB-96-7069, COLO-HEP-367",
    doi = "10.1103/PhysRevLett.78.17",
    journal = "Phys. Rev. Lett.",
    volume = "78",
    pages = "17--21",
    year = "1997"
}

@article{SLD:1994kvj,
    author = "Abe, K. and others",
    collaboration = "SLD",
    title = "{Polarized Bhabha scattering a precision measurement of the electron neutral current couplings}",
    eprint = "hep-ex/9410009",
    archivePrefix = "arXiv",
    reportNumber = "SLAC-PUB-6605",
    doi = "10.1103/PhysRevLett.74.2880",
    journal = "Phys. Rev. Lett.",
    volume = "74",
    pages = "2880--2884",
    year = "1995"
}

@article{ATLAS:2022vkf,
    author = "Aad, Georges and others",
    collaboration = "ATLAS",
    title = "{A detailed map of Higgs boson interactions by the ATLAS experiment ten years after the discovery}",
    eprint = "2207.00092",
    archivePrefix = "arXiv",
    primaryClass = "hep-ex",
    reportNumber = "CERN-EP-2022-057",
    doi = "10.1038/s41586-022-04893-w",
    journal = "Nature",
    volume = "607",
    number = "7917",
    pages = "52--59",
    year = "2022",
    note = "[Erratum: Nature 612, E24 (2022)]"
}

@article{Harvey:2021oue,
    author = "Harvey, T. R. and Lukas, A.",
    title = "{Quark Mass Models and Reinforcement Learning}",
    eprint = "2103.04759",
    archivePrefix = "arXiv",
    primaryClass = "hep-th",
    doi = "10.1007/JHEP08(2021)161",
    journal = jhep,
    volume = "2021",
    number = "08",
    pages = "161",
    year = "2021"
}

@article{Nishimura:2020nre,
    author = "Nishimura, Satsuki and Miyao, Coh and Otsuka, Hajime",
    title = "{Exploring the flavor structure of quarks and leptons with reinforcement learning}",
    eprint = "2304.14176",
    archivePrefix = "arXiv",
    primaryClass = "hep-ph",
    reportNumber = "KYUSHU-HET-257",
    doi = "10.1007/JHEP12(2023)021",
    journal = jhep,
    volume = "2023",
    number = "12",
    pages = "021",
    year = "2023"
}

@article{Halverson:2019tkf,
    author = "Halverson, James and Nelson, Brent and Ruehle, Fabian",
    title = "{Branes with Brains: Exploring String Vacua with Deep Reinforcement Learning}",
    eprint = "1903.11616",
    archivePrefix = "arXiv",
    primaryClass = "hep-th",
    doi = "10.1007/JHEP06(2019)003",
    journal = "JHEP",
    volume = "2019",
    number = "06",
    pages = "003",
    year = "2019"
}

@ARTICLE{2019arXiv190302428F,
       author = {{Fey}, Matthias and {Lenssen}, Jan Eric},
        title = "{Fast Graph Representation Learning with PyTorch Geometric}",
      journal = {arXiv e-prints},
         year = 2019,
        month = mar,
          eid = {arXiv:1903.02428},
        pages = {arXiv:1903.02428},
          doi = {10.48550/arXiv.1903.02428},
archivePrefix = {arXiv},
       eprint = {1903.02428},
 primaryClass = {cs.LG},
       adsurl = {https://ui.adsabs.harvard.edu/abs/2019arXiv190302428F}
}

@inproceedings{Cole:2021nnt,
    author = "Cole, Alex and Krippendorf, Sven and Schachner, Andreas and Shiu, Gary",
    title = "{Probing the Structure of String Theory Vacua with Genetic Algorithms and Reinforcement Learning}",
    booktitle = "{35th Conference on Neural Information Processing Systems}",
    eprint = "2111.11466",
    archivePrefix = "arXiv",
    primaryClass = "hep-th",
    month = "11",
    year = "2021"
}

@article{Pospelov:2007mp,
    author = "Pospelov, Maxim and Ritz, Adam and Voloshin, Mikhail B.",
    title = "{Secluded WIMP Dark Matter}",
    eprint = "0711.4866",
    archivePrefix = "arXiv",
    primaryClass = "hep-ph",
    doi = "10.1016/j.physletb.2008.02.052",
    journal = "Phys. Lett. B",
    volume = "662",
    pages = "53--61",
    year = "2008"
}

@article{Izaguirre:2015yja,
    author = "Izaguirre, Eder and Krnjaic, Gordan and Schuster, Philip and Toro, Natalia",
    title = "{Analyzing the Discovery Potential for Light Dark Matter}",
    eprint = "1505.00011",
    archivePrefix = "arXiv",
    primaryClass = "hep-ph",
    doi = "10.1103/PhysRevLett.115.251301",
    journal = "Phys. Rev. Lett.",
    volume = "115",
    number = "25",
    pages = "251301",
    year = "2015"
}

@inproceedings{Essig:2013lka,
    author = "Essig, Rouven and others",
    title = "{Working Group Report: New Light Weakly Coupled Particles}",
    booktitle = "{Community Summer Study 2013}: {Snowmass on the Mississippi}",
    eprint = "1311.0029",
    archivePrefix = "arXiv",
    primaryClass = "hep-ph",
    reportNumber = "YITP-SB-36, FERMILAB-CONF-13-653",
    month = "10",
    year = "2013"
}

@article{Curtin:2014cca,
    author = "Curtin, David and Essig, Rouven and Gori, Stefania and Shelton, Jessie",
    title = "{Illuminating Dark Photons with High-Energy Colliders}",
    eprint = "1412.0018",
    archivePrefix = "arXiv",
    primaryClass = "hep-ph",
    reportNumber = "YITP-SB-14-49",
    doi = "10.1007/JHEP02(2015)157",
    journal = jhep,
    volume = "2015",
    number = "02",
    pages = "157",
    year = "2015"
}

@article{Krippendorf:2021uxu,
    author = "Krippendorf, Sven and Kroepsch, Rene and Syvaeri, Marc",
    title = "{Revealing systematics in phenomenologically viable flux vacua with reinforcement learning}",
    eprint = "2107.04039",
    archivePrefix = "arXiv",
    primaryClass = "hep-th",
    reportNumber = "LMU-ASC 20/21, MPP-2021-108",
    month = "7",
    year = "2021",
    journal = "{}",
}

@article{Koay:2025bmu,
    author = "Koay, Yong Sheng and Enberg, Rikard and Moretti, Stefano and Camargo-Molina, Eliel",
    title = "{Generating particle physics Lagrangians with transformers}",
    eprint = "2501.09729",
    archivePrefix = "arXiv",
    primaryClass = "cs.LG",
    doi = "10.21468/scipostphys.21.1.024",
    journal = "SciPost Phys.",
    volume = "21",
    number = "1",
    pages = "024",
    year = "2026"
}

@misc{Jha:2026qhs,
    author = "Jha, Piyush and Rudolph, Jake and Knapp-P{\'e}rez, Victoria and Fieg, Max and Ghosh, Aishik and Ganesh, Vijay",
    title = "{CDRL: Certification-Driven Reinforcement Learning for Neutrino Flavor Model Discovery}",
    eprint = "2608.20686",
    archivePrefix = "arXiv",
    primaryClass = "cs.AI",
    reportNumber = "FERMILAB-PUB-26-0635-T",
    month = "8",
    year = "2026"
}

@misc{Alexander:2026lpw,
    author = "Alexander, Stephon and Bradley, Benjamin and Gouskos, Loukas and Niu, Cooper",
    title = "{Autonomous Discovery of Particle Physics Theories from Experimental Data}",
    eprint = "2603.28935",
    archivePrefix = "arXiv",
    primaryClass = "hep-ph",
    year = "2026"
}

@misc{Menzo:2025cim,
    author = {Menzo, Tony and Roman, Alexander and Gleyzer, Sergei and Matchev, Konstantin and Fleming, George T. and H{\"o}che, Stefan and Mrenna, Stephen and Shyamsundar, Prasanth},
    title = "{HEPTAPOD: Orchestrating High Energy Physics Workflows Towards Autonomous Agency}",
    eprint = "2512.15867",
    archivePrefix = "arXiv",
    primaryClass = "hep-ph",
    reportNumber = "FERMILAB-PUB-25-0923-CSAID-ETD-T",
    year = "2025"
}

@article{Giarnetti:2025mit,
    author = "Giarnetti, Alessio and Meloni, Davide",
    title = "{Reinforcement Learning Techniques for the Flavor Problem in Particle Physics}",
    eprint = "2510.25495",
    archivePrefix = "arXiv",
    primaryClass = "hep-ph",
    doi = "10.3390/sym18010131",
    journal = "Symmetry",
    volume = "18",
    number = "1",
    pages = "131",
    year = "2026"
}

\newpage
\appendix
\section{Supplementary Material}\label{Appendix}
\begin{figure}[htbp]
    \centering
    \begin{subfigure}{\textwidth}
        \centering
        \includegraphics[width=\linewidth]{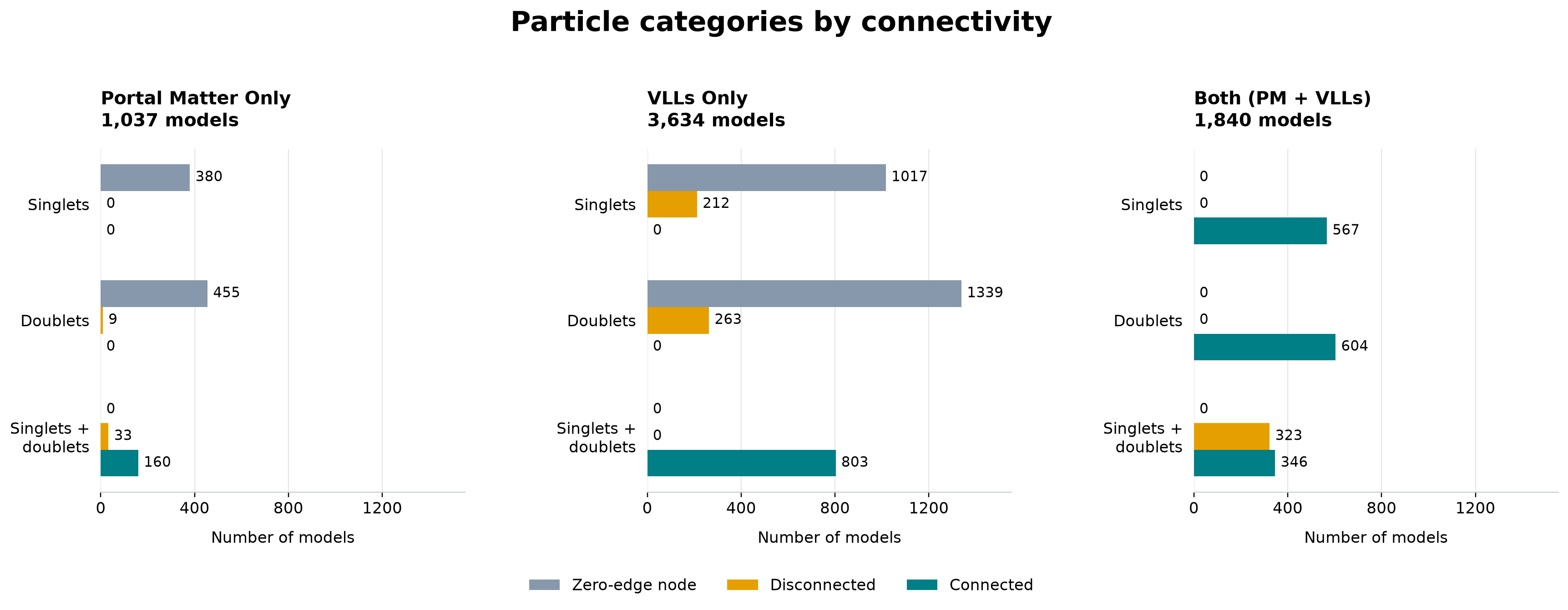}
        \caption{Grammar~A}
        \label{fig:grammar_a_SM_K}
    \end{subfigure}
    \par\medskip
    \begin{subfigure}{\textwidth}
        \centering
        \includegraphics[width=\linewidth]{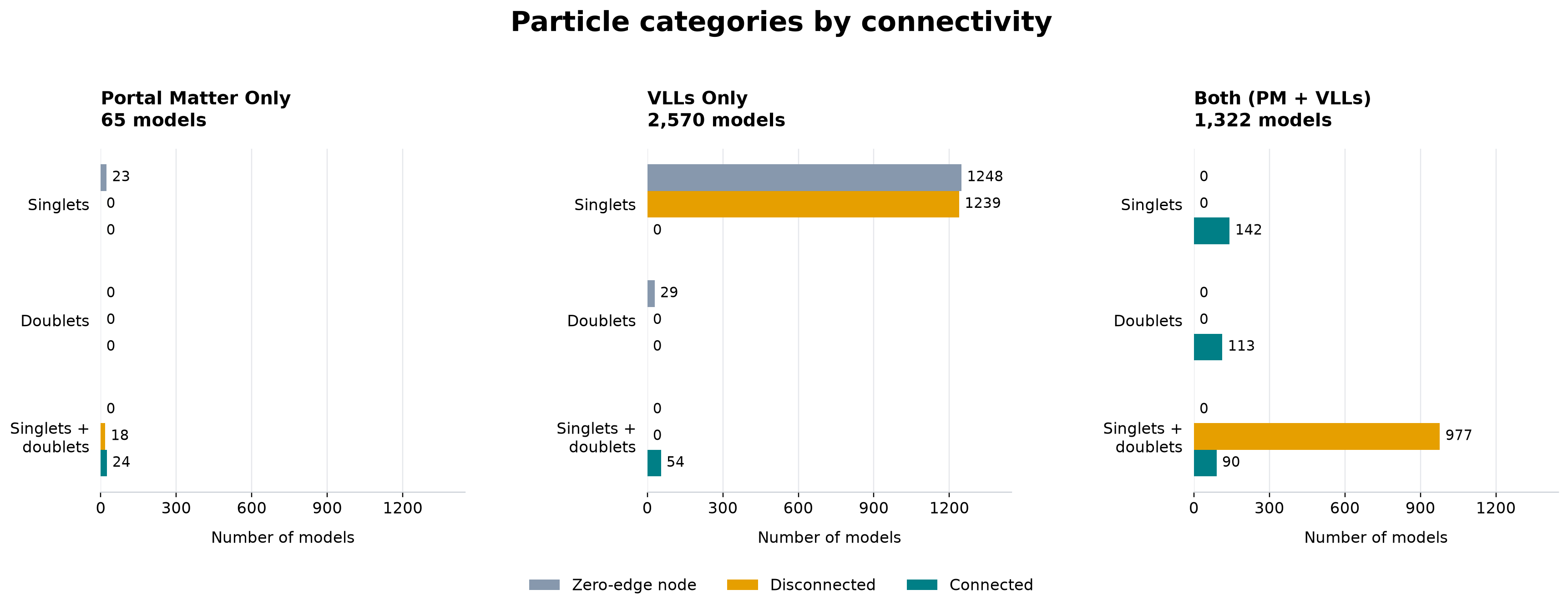}
        \caption{Grammar~B}
        \label{fig:grammar_b_SM_K}
    \end{subfigure}
    \caption{\label{fig:detailed_results_grammar_b_a_SM_K} Detailed results for Grammar~A and Grammar~B for complexity penalty $k=0.1$ and score function cutoff $K(s)>0.0$. The models are first classified by model class (PM, VLLs, Both), then by connectivity (single-particle, disconnected, connected), and then by their $SU(2)_L$ representation. The counts are summed over all entropy coefficients and training epochs, then averaged over ten independent trials.}
\end{figure}

\begin{figure}[htbp]
    \centering
    \begin{subfigure}{\textwidth}
        \centering
        \includegraphics[width=\linewidth]{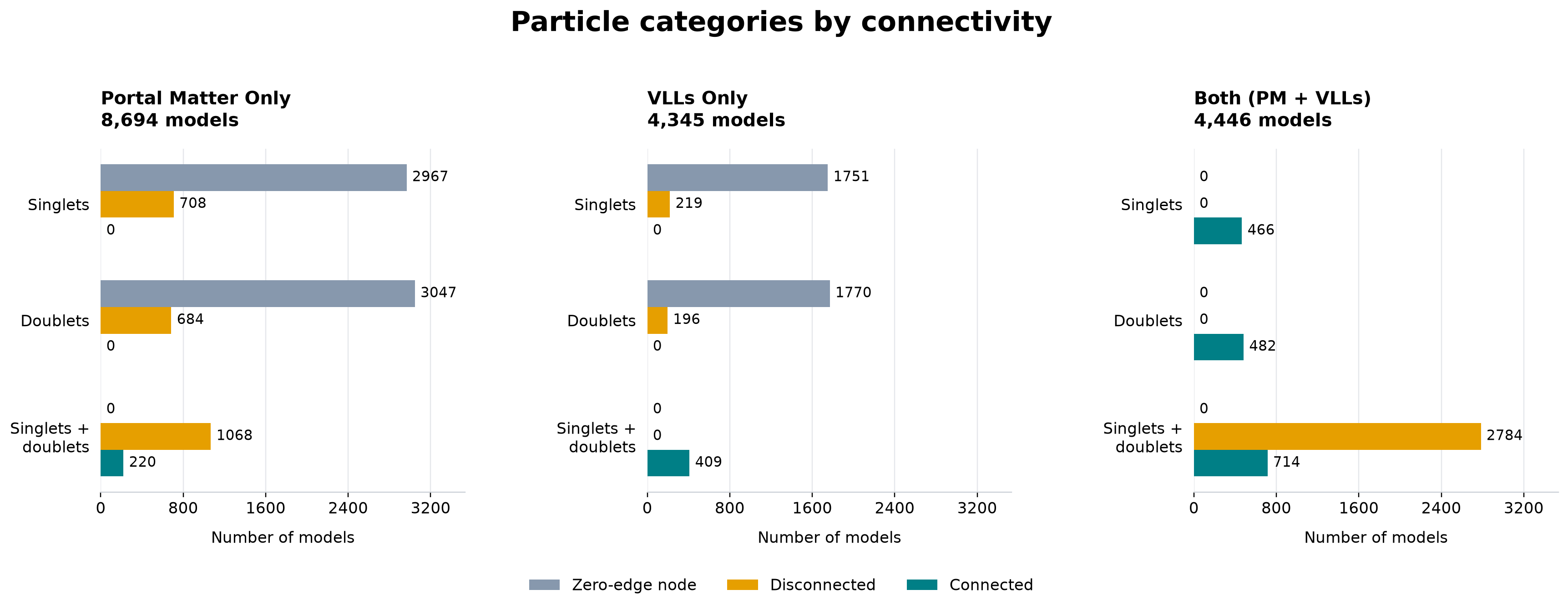}
        \caption{Grammar~A}
        \label{fig:grammar_a_low_K}
    \end{subfigure}
    \par\medskip
    \begin{subfigure}{\textwidth}
        \centering
        \includegraphics[width=\linewidth]{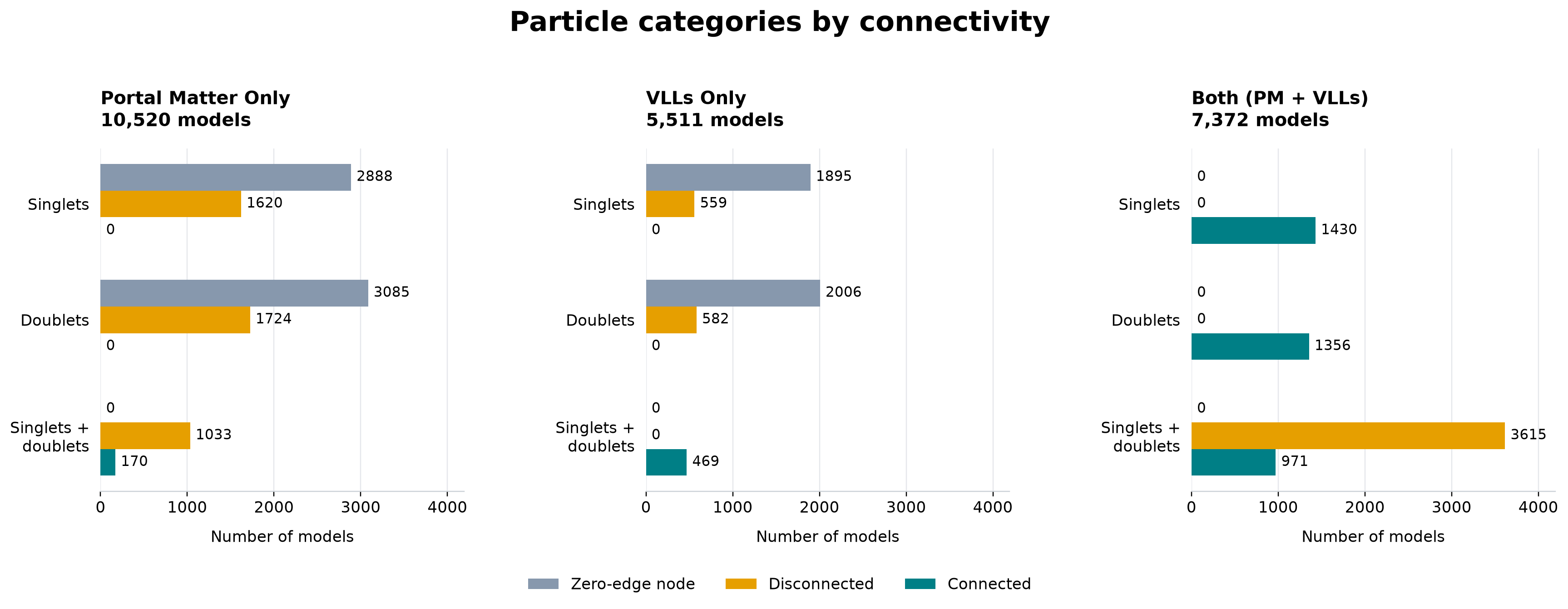}
        \caption{Grammar~B}
        \label{fig:grammar_b_low_K}
    \end{subfigure}
    \caption{\label{fig:detailed_results_grammar_b_a_low_K} Detailed results for Grammar~A and Grammar~B for complexity penalty $k=0.1$ and score function cutoff $K(s)>-0.5$. The models are first classified by model class (PM, VLLs, Both), then by connectivity (single-particle, disconnected, connected), and then by their $SU(2)_L$ representation. The counts are summed over all entropy coefficients, then averaged over ten independent trials.}
\end{figure}
\newpage

\vspace{-1.5em}
\begin{table}
\caption{\label{tab:grammar_b_entropy_reward6_k_mean}
Number of terminal states found by the RL scan for Grammar~B for reward function $R_{\mathrm{I}}$, with complexity penalty $k=0.1$. For each selection, entropy coefficient, model class, and trial, counts are summed over the $5$, $10$, and $15$ training-epoch settings, then averaged over ten independent trials.}
\begin{ruledtabular}
\begin{tabular}{cclrrrr}
$K(s)$ & $\beta$ & Model class & Single-particle & Disconnected & Connected & Total \\
\colrule
\multirow{20}{*}{$>-0.5$}
 & \multirow{4}{*}{0.01} & PM only & 59 & 56 & 2 & 116 \\
 & & VLLs only & 37 & 13 & 6 & 55 \\
 & & Both & 0 & 44 & 44 & 88 \\
\cline{3-7}
 & & Total & 96 & 112 & 52 & 260 \\
\cline{2-7}
 & \multirow{4}{*}{0.10} & PM only & 73 & 61 & 1 & 135 \\
 & & VLLs only & 46 & 13 & 7 & 65 \\
 & & Both & 0 & 48 & 48 & 95 \\
\cline{3-7}
 & & Total & 119 & 121 & 56 & 296 \\
\cline{2-7}
 & \multirow{4}{*}{0.25} & PM only & 120 & 83 & 2 & 206 \\
 & & VLLs only & 74 & 21 & 8 & 103 \\
 & & Both & 0 & 75 & 67 & 141 \\
\cline{3-7}
 & & Total & 194 & 178 & 77 & 449 \\
\cline{2-7}
 & \multirow{4}{*}{0.50} & PM only & 209 & 133 & 5 & 347 \\
 & & VLLs only & 127 & 33 & 12 & 172 \\
 & & Both & 0 & 108 & 105 & 213 \\
\cline{3-7}
 & & Total & 336 & 274 & 122 & 732 \\
\cline{2-7}
 & \multirow{4}{*}{0.70} & PM only & 219 & 170 & 5 & 394 \\
 & & VLLs only & 146 & 41 & 17 & 203 \\
 & & Both & 0 & 133 & 125 & 258 \\
\cline{3-7}
 & & Total & 364 & 344 & 147 & 855 \\
\hline
\multirow{20}{*}{$>0.0$}
 & \multirow{4}{*}{0.01} & PM only & 0 & 1 & 3 & 4 \\
 & & VLLs only & 9 & 3 & 1 & 13 \\
 & & Both & 0 & 4 & 77 & 80 \\
\cline{3-7}
 & & Total & 9 & 8 & 81 & 97 \\
\cline{2-7}
 & \multirow{4}{*}{0.10} & PM only & 1 & 1 & 1 & 3 \\
 & & VLLs only & 21 & 24 & 9 & 54 \\
 & & Both & 0 & 10 & 78 & 88 \\
\cline{3-7}
 & & Total & 22 & 35 & 88 & 144 \\
\cline{2-7}
 & \multirow{4}{*}{0.25} & PM only & 1 & 1 & 1 & 3 \\
 & & VLLs only & 27 & 25 & 8 & 60 \\
 & & Both & 0 & 9 & 31 & 40 \\
\cline{3-7}
 & & Total & 28 & 34 & 40 & 102 \\
\cline{2-7}
 & \multirow{4}{*}{0.50} & PM only & 1 & 2 & 1 & 4 \\
 & & VLLs only & 24 & 17 & 3 & 44 \\
 & & Both & 0 & 16 & 50 & 65 \\
\cline{3-7}
 & & Total & 24 & 35 & 54 & 113 \\
\cline{2-7}
 & \multirow{4}{*}{0.70} & PM only & 1 & 1 & 2 & 4 \\
 & & VLLs only & 12 & 11 & 2 & 25 \\
 & & Both & 0 & 10 & 37 & 47 \\
\cline{3-7}
 & & Total & 13 & 22 & 40 & 76 \\
\end{tabular}
\end{ruledtabular}
\end{table}

\begin{table}
\caption{\label{tab:grammar_b_entropy_reward24_k_mean}
Number of terminal states found by the RL scan for Grammar~B for reward function $R_{\mathrm{IIIa}}$, with complexity penalty $k=0.1$. For each selection, entropy coefficient, model class, and trial, counts are summed over the $5$, $10$, and $15$ training-epoch settings, then averaged over ten independent trials.}
\begin{ruledtabular}
\begin{tabular}{cclrrrr}
$K(s)$ & $\beta$ & Model class & Single-particle & Disconnected & Connected & Total \\
\colrule
\multirow{20}{*}{$>-0.5$} & \multirow{4}{*}{0.01} & PM only & 57 & 55 & 2 & 114 \\
 &  & VLLs only & 34 & 14 & 6 & 54 \\
 &  & Both & 0 & 43 & 50 & 93 \\
\cline{3-7}
 &  & Total & 90 & 113 & 58 & 261 \\
\cline{2-7}
 & \multirow{4}{*}{0.10} & PM only & 69 & 60 & 2 & 131 \\
 &  & VLLs only & 43 & 14 & 7 & 64 \\
 &  & Both & 0 & 45 & 52 & 97 \\
\cline{3-7}
 &  & Total & 113 & 119 & 60 & 292 \\
\cline{2-7}
 & \multirow{4}{*}{0.25} & PM only & 100 & 78 & 3 & 181 \\
 &  & VLLs only & 64 & 18 & 6 & 88 \\
 &  & Both & 0 & 61 & 65 & 126 \\
\cline{3-7}
 &  & Total & 164 & 157 & 74 & 395 \\
\cline{2-7}
 & \multirow{4}{*}{0.50} & PM only & 160 & 111 & 5 & 276 \\
 &  & VLLs only & 113 & 32 & 12 & 157 \\
 &  & Both & 0 & 94 & 96 & 190 \\
\cline{3-7}
 &  & Total & 273 & 236 & 113 & 623 \\
\cline{2-7}
 & \multirow{4}{*}{0.70} & PM only & 211 & 134 & 6 & 350 \\
 &  & VLLs only & 137 & 36 & 16 & 188 \\
 &  & Both & 0 & 119 & 113 & 232 \\
\cline{3-7}
 &  & Total & 348 & 288 & 135 & 770 \\
\hline
\multirow{20}{*}{$>0.0$} & \multirow{4}{*}{0.01} & PM only & 0 & 0 & 0 & 1 \\
 &  & VLLs only & 10 & 2 & 1 & 13 \\
 &  & Both & 0 & 1 & 6 & 7 \\
\cline{3-7}
 &  & Total & 10 & 4 & 7 & 21 \\
\cline{2-7}
 & \multirow{4}{*}{0.10} & PM only & 0 & 0 & 0 & 1 \\
 &  & VLLs only & 20 & 19 & 2 & 40 \\
 &  & Both & 0 & 8 & 3 & 11 \\
\cline{3-7}
 &  & Total & 20 & 27 & 5 & 52 \\
\cline{2-7}
 & \multirow{4}{*}{0.25} & PM only & 0 & 0 & 0 & 1 \\
 &  & VLLs only & 33 & 38 & 1 & 72 \\
 &  & Both & 0 & 23 & 4 & 27 \\
\cline{3-7}
 &  & Total & 33 & 62 & 5 & 100 \\
\cline{2-7}
 & \multirow{4}{*}{0.50} & PM only & 1 & 0 & 0 & 1 \\
 &  & VLLs only & 33 & 37 & 1 & 71 \\
 &  & Both & 0 & 33 & 6 & 39 \\
\cline{3-7}
 &  & Total & 33 & 70 & 7 & 111 \\
\cline{2-7}
 & \multirow{4}{*}{0.70} & PM only & 1 & 0 & 1 & 2 \\
 &  & VLLs only & 26 & 28 & 1 & 55 \\
 &  & Both & 0 & 32 & 9 & 40 \\
\cline{3-7}
 &  & Total & 27 & 60 & 10 & 97 \\
\end{tabular}
\end{ruledtabular}
\end{table}

\end{document}